\documentclass[letterpaper,11pt]{article}
\pdfoutput=1
\usepackage{jheppub}
\usepackage[svgnames]{xcolor}
\usepackage{subcaption}
\usepackage{braket,slashed,changepage,placeins,multirow,colortbl,makecell,subcaption,mathtools,array,xspace,enumitem,float,url,todonotes}
\usepackage[T1]{fontenc}
\usepackage[utf8]{inputenc}
\usepackage{xspace}
\usepackage[normalem]{ulem}

\usepackage{graphicx}
\usepackage{bm}
\usepackage{dcolumn}

\newcommand{\kla}[1]{ {\textcolor{blue}{#1 }}}

\newcommand{\eT}{\mathcal{E}_T}

\newcommand{\ze}{\zeta}       
\newcommand{\EEC}{\mathrm{EEC}}

\newcommand{\ff}[2]{\frac{#1}{#2}}

\newcommand{\OmegaR}[1]{\Omega_{#1}^J}

\newcommand{\zetaFactor}[1]{\ff{1}{[(1-\ze_{#1})(\ze_{#1})]^{3/2}}}
\newcommand{\EECbb}{\textrm{EEC}_{n}}
\newcommand{\EECnbb}[1]{\textrm{EEC}_{#1}}
\newcommand{\LQCD}{\Lambda_\mathrm{QCD}}
\newcommand{\Pythia}{\textsc{Pythia}\xspace}
\newcommand{\Herwig}{\textsc{Herwig}\xspace}

\newcommand{\R}{\mathcal{R}}

\newcommand{\SCETII}{\mbox{${\rm SCET}_{\rm II}$}\xspace}

\preprint{\vbox{%
\hbox{MIT-CTP 6132}
}
}

\title{Multi-Point Probes of Hadronization with Energy Correlators}

\author[a]{Brian Jiang,} 
\affiliation[a]{Center for Theoretical Physics - a Leinweber Institute,\,Massachusetts Institute of Technology,\\ 
Cambridge,\,MA\,02139,\,USA} 
\emailAdd{brian137@mit.edu}

\author[b]{Kyle Lee,}
\affiliation[b]{High Energy Physics Division, Argonne National Laboratory, Lemont, IL 60439, USA}
\emailAdd{kyle@anl.gov}

\author[a]{Iain W.~Stewart}
\emailAdd{iains@mit.edu}

\abstract{%
We introduce a new family of observables, $\EECbb(z,\{\ze_a\})$,
formed by augmenting the back-to-back energy-energy correlator $\EECnbb{0}(z)$ with $n$ additional
 energy measurements 
at fixed angular variable $\ze_a$.
We demonstrate that $\EECbb$ obeys a \SCETII
factorization similar to that of the standard back-to-back EEC,
but with a generalized soft function containing 
additional measurements at $\ze_a$.
The observable $\EECbb$ is sensitive to universal nonperturbative 
field theory matrix elements
$\Omega_{n}(\ze_1,\ldots,\ze_n)$,
and exploiting the $z$ dependence of the ratio $\EECbb/\EECnbb{0}$ enables their extraction.
The $\Omega_{n}$ provide a detailed probe of the final-state hadronization process and serve as a basis for predicting many collider observables. 
We test this approach by extracting $\Omega_{1}$ and $\Omega_{2}$ from parton-shower simulations in \textsc{Pythia} and \textsc{Herwig}, and verifying their predicted boost symmetry properties. Measuring these matrix elements would enable direct tests of the field-theoretic structure of hadronization while providing new constraints on event-generator models.
}

\begin{document}
\maketitle


\section{Introduction}
\label{sec:intro}

Correlations among hadrons produced in a high-energy collision encode how QCD organizes its long-distance degrees of freedom. In recent years, formulating collider observables as correlations of energy flow and, more generally, detector operators~\cite{Sterman:1975xv,Sveshnikov:1995vi,Tkachov:1995kk,Korchemsky:1997sy,Hofman:2008ar,Kravchuk:2018htv,Caron-Huot:2022eqs,Gonzalez:2026aha} 
has led to advances in both precision QCD and electroweak physics~\cite{Dixon:2018qgp,Moult:2018jzp,Dixon:2019uzg,Chen:2020vvp,Komiske:2022enw,Lee:2022uwt,Ricci:2022htc,Holguin:2024tkz,Moult:2025nhu,Gao:2026xuq,Lee:2026bcq}.
Resolving these correlations also provides a direct probe of confinement and hadronization~\cite{Lee:2024esz,Chen:2024nyc,Chang:2025zib,Lee:2025okn,Chang:2025kgq,Electron-PositronAlliance:2025fhk,Dempsey:2026wmg}.

The principal example of an asymptotic detector operator is the energy flow operator $\mathcal E(\vec n')$, which measures the energy arriving along the direction $\vec n'$ on the celestial sphere. For massive hadrons, the detector can also resolve the transverse velocity $r=p_T/m_T$, where $m_T=\sqrt{p_T^2+m^2}$ and $p_T$ is defined relative to a chosen reference axis $\vec n$, which is implicitly carried by $\mathcal{E}(\vec{n}')$.  With $\theta$ the angle between the detector direction $\vec n\,'$ and the reference axis, $\cos\theta=\vec n\cdot\vec n\,'$, the transverse-velocity-resolved detector can be expressed in terms of the QCD energy-momentum tensor as~\cite{Mateu:2012nk}
\begin{align}
  \mathcal E(\vec n\,',r)
  =\frac{r\sin^2\theta}{(\sin^2\theta+r^2\cos^2\theta)^2}
    \lim_{R\to\infty}R^3\vec n_k^{\,\prime}
      T^{0k}\!\left(R,Rv(r,\theta)\vec n^{\,\prime}\right).
  \label{eq:energy flow-stress}
\end{align}
Here $k$ is a spatial index and $v(r,\theta)=r/\sqrt{\sin^2\theta+r^2\cos^2\theta}$ is the particle speed. On asymptotic final states, this detector acts as follows:
\begin{align}
  \mathcal E(\vec n\,',r)\ket X
  =\sum_{h\in X}E_h\,\delta(r-r_h)\,\delta^{(2)}(\vec n\,'-\vec n_h)\ket X,
  \label{eq:mass-resolved-energy}
\end{align}
where $\delta^{(2)}$ is the delta function on the unit sphere.  Integrating Eq.~\eqref{eq:mass-resolved-energy} over $r$ removes $\delta(r-r_h)$, recovering a purely angular detector:
\begin{align}
  \mathcal E(\vec n\,')=\int_0^1dr\,\mathcal E(\vec n\,',r)
  =\lim_{R\to\infty}R^2\int_0^\infty dt\: \Theta(t-R)\,
    \vec n_k^{\,\prime}T^{0k}(t,R\vec n^{\,\prime})\,.
  \label{eq:angular-energy flow}
\end{align}
The time integral includes particles arriving at all speeds and is performed before the large-radius limit. Thus $\mathcal E(\vec n\,')$ measures energy from massive as well as massless particles. 
The $\Theta$ function, which restricts the integral to $t>R$, is the only difference from the more frequently quoted expression for $\mathcal E(\vec n\,')$ in terms of $T^{0k}$, derived assuming massless particles. It can be dropped assuming $T^{0k}$ only has support from particles traveling at or below the speed of light. The support of the transverse-velocity-resolved detector depends on $r$. At fixed $r<1$ it follows a ray of speed $v<1$ and sits at timelike infinity, which massive particles reach; its endpoint $r=1$ sits at null infinity, where massless particles arrive. The integral in Eq.~\eqref{eq:angular-energy flow} collects both.

Products of these detectors define energy correlators, $\bra\psi\mathcal E(\vec n_1,r_1)\cdots\mathcal E(\vec n_N,r_N)\ket\psi$, where $\ket\psi$ is the hadronic state being probed. The same detector framework applies to the state created by an electroweak current in $e^+e^-$ annihilation~\cite{Electron-PositronAlliance:2025fhk}, to hadrons within a selected jet in $pp$ collisions~\cite{Lee:2022uwt,Komiske:2022enw} or from the decay of a boosted vector boson~\cite{Gao:2026xuq,Holguin:2026vld,Gao:2026hoj}, and to the QCD radiation recoiling against a color-singlet particle~\cite{Generet:2026vto}. The detector coordinates resolve how energy is distributed and correlated across the measured hadronic system.

\begin{figure}[t]
 \centering
 \includegraphics[page=1,width=0.98\linewidth]{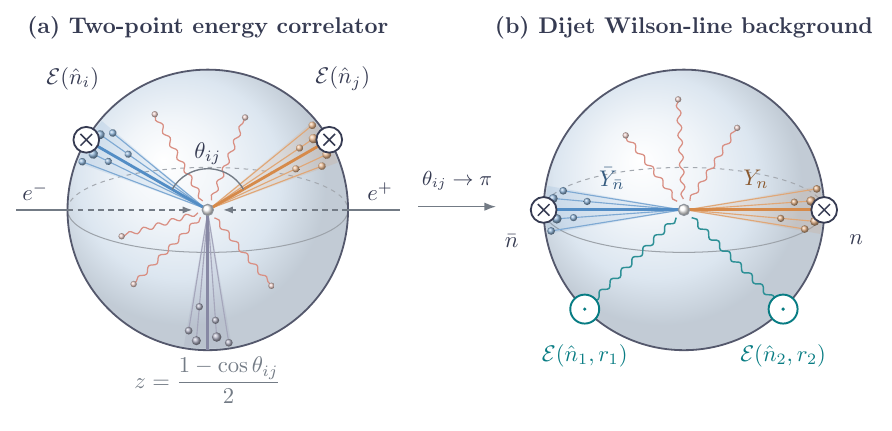}
 \caption{The two-point energy correlator and its back-to-back limit. (a) A three-jet event in $e^+e^-$ annihilation, with two energy detectors on the sphere separated by an angle $\theta_{ij}$. (b) A back-to-back dijet configuration. The interactions of the energetic jets with low-energy fields are encoded by the Wilson lines $Y_n$ and $Y_{\bar n}$. Additional energy flow detectors probe correlations in this background. The detectors resolve direction $\hat n_i$ and transverse velocity $r_i$.}
 \label{fig:pair-anchoredEC}\label{fig:b2bmatrixEle}
\end{figure}

In this paper, we use such measurements to access universal nonperturbative energy correlations in the presence of specified energetic color sources. Consider the energy-energy correlator (EEC)~\cite{Basham:1978zq,Basham:1978bw}, obtained by integrating over the transverse velocities and retaining only the angle between two detectors. In $e^+e^-$ annihilation at center-of-mass energy $Q$, we use the cross-section normalization
\begin{align} \label{eq:EEC_def}
  \EEC(z)&=\sum_X\int d\sigma_X
    \sum_{i,j\in X}\frac{E_iE_j}{Q^2}\,
    \delta\!\left(z-\frac{1-\vec n_i\cdot\vec n_j}{2}\right)
  \\
  & = \frac{4\pi \alpha^2}{2 Q^8} \!\!\int\!\! d^2\vec n_1\,d^2\vec n_2\,\delta\!\left(z-\frac{1\!-\!\vec n_1\cdot\vec n_2}{2}\right)
   \!\!\int\!\! d^4x\,e^{iq\cdot x}\,L_{\mu\nu}\bra0 J^{\nu\dagger}(x)
    \,\mathcal E(\vec n_1)\,\mathcal E(\vec n_2)\,J^\mu(0)\ket0 ,
\nonumber
\end{align}
where $d\sigma_X=d\sigma(e^+e^-\to X)$, the particle pairs are ordered, and $\alpha$ is the electromagnetic coupling. 
In the second form, the leptonic tensor $L_{\mu\nu}$ describes the annihilation of the $e^+e^-$ pair into a virtual photon or $Z$ boson, the electroweak current $J^\mu$ creates the hadronic state with total momentum $q$, $q^2=Q^2$, and the energy flow operators measure it.
The back-to-back region, $z\to1$, has a contribution from two energetic, nearly opposite jets. At leading order in the expansion about this dijet configuration, the interactions of the energetic particles with soft QCD fields are encoded by two semi-infinite lightlike Wilson lines, $Y_n^\kappa$ and $Y_{\bar n}^{\bar\kappa}$, extending from the hard interaction to future infinity~\cite{Korchemsky:1999kt,Lee:2006nr,Fleming:2007qr,Bauer:2008dt,Moult:2018jzp}. The labels $\kappa$ and $\bar\kappa$ specify the color representations of the sources, here fundamental and antifundamental. The emergence of these Wilson lines in the back-to-back limit also has a complementary correlator interpretation: sequential lightlike limits of correlation functions isolate singular contributions governed by Wilson lines~\cite{Alday:2010zy,Korchemsky:2019nzm,Chen:2025ffl}. Figure~\ref{fig:b2bmatrixEle} illustrates the two-point energy correlator and the dijet Wilson-line background in its back-to-back limit.  

From the perspective of the low-energy theory, these Wilson lines form \emph{defects}: they specify the energetic color sources in whose presence the soft fields evolve. The nonperturbative dynamics resides in the QCD fields interacting with this background. Correlators of energy flow in a fixed Wilson-line background therefore probe how hadronization distributes energy and correlates it between different directions. Changing the number, geometry, or color representation of the sources gives different backgrounds in which to study the same question. Here we use a back-to-back color dipole as a concrete example, with fundamental sources in $e^+e^-$ annihilation and adjoint sources in Higgs decay to gluons. The back-to-back limit of the two-point EEC thus provides access to this dipole defect background.

To probe the soft fields in this background, we keep the two EEC detectors as anchors for the energetic sources and place additional energy flow detectors at coordinates defined relative to the anchor pair. In the back-to-back limit of the anchor pair, the additional detectors at finite angles to the anchors measure soft radiation in the dipole defect background, as illustrated in Fig.~\ref{fig:b2bmatrixEle}(b). We call these observables \emph{pair-anchored energy correlators}. They give access to nonperturbative matrix elements of energy flow operators in the Wilson-line background of the two energetic jets.

As we will see, in the back-to-back limit the pair-anchored correlator with a single additional detector is sensitive to the familiar nonperturbative matrix element $\Omega_1$, defined as
\begin{align}
  \Omega_1^\kappa
  =\frac{1}{N_\kappa}\mathrm{Tr}\,
    \bra0  Y_{\bar n}^{\bar\kappa\dagger}Y_n^{\kappa\dagger}
    \,\eT(y = 0)\,
    Y_n^\kappa Y_{\bar n}^{\bar\kappa}\ket0
\,,
  \label{eq:Omega1_intro}
\end{align}
in the $\kappa$ color representation (where $\bar{\kappa}$ is the conjugate representation of $\kappa$) and the trace is over color, with $N_q=N_c$ and $N_g=N_c^2-1$. Here $\eT(y)$ is the transverse energy flow operator~\cite{Mateu:2012nk}, which weights hadrons at rapidity $y$ relative to the dipole axis by their transverse energy. A boost along the dipole axis by rapidity $a$ leaves the Wilson lines invariant and shifts the rapidity of every hadron by $a$ without changing its transverse energy, so it maps $\eT(y)$ to $\eT(y+a)$ with no other change.

With $n^\mu=(1,\vec n)$ and $\bar n^\mu=(1,-\vec n)$ the Wilson-line directions, normalized so that $n\cdot\bar n=2$, a massive hadron of momentum $p^\mu$ has azimuth $\phi$ about $\vec n$ and rapidity
\begin{align}
  y=\frac12\ln\frac{\bar n\cdot p}{n\cdot p},
  \label{eq:massive-kinematics}
\end{align}
so that $E=m_T\cosh y$. The transverse energy flow operator acts on a final state as
\begin{align}
  \eT(r,y,\phi)\ket{X}=\sum_{h\in X}m_{T,h}\,
    \delta(r-r_h)\,\delta(y-y_h)\,\delta(\phi-\phi_h)\ket{X}.
  \label{eq:transverse-energy-action}
\end{align}
It bins hadrons in rapidity and weights them by their transverse mass, and is related to the resolved detector of Eq.~\eqref{eq:energy flow-stress} by a Jacobian, as discussed in Sec.~\ref{subsec:massive-detectors}. Integrating over $r$ and $\phi$ gives
\begin{align}
  \eT(y,\phi)=\int_0^1dr\,\eT(r,y,\phi),\qquad
  \eT(y)=\int_0^{2\pi}d\phi\,\eT(y,\phi).
  \label{eq:transverse-energy-integrated}
\end{align}
The integral over $r$ retains contributions of massive hadrons. A longitudinal boost shifts $y$ and leaves the dipole sources invariant; thus, $\Omega_1^\kappa$ is independent of the detector rapidity~\cite{Lee:2006nr}, which is why we set $y=0$ in Eq.~\eqref{eq:Omega1_intro}. For this single measurement, all rapidity dependence of the corresponding energy distribution is fixed by kinematics. 

With more detectors, the pair-anchored correlators are sensitive to higher-point nonperturbative matrix elements
\begin{align}
  \Omega_n^\kappa(\{y_a\},\{\phi_a\})
  =\frac{1}{N_\kappa}\mathrm{Tr}\,
    \bra0   Y_{\bar n}^{\bar\kappa\dagger}Y_n^{\kappa\dagger}
     \eT(y_1,\phi_1)\eT(y_2,\phi_2)\cdots \eT(y_n,\phi_n)
    Y_n^\kappa Y_{\bar n}^{\bar\kappa}\ket0.
  \label{eq:OmegaN}
\end{align}
Unlike the one-point nonperturbative matrix element in Eq.~\eqref{eq:Omega1_intro}, these matrix elements retain nontrivial information about the detector coordinates: a common boost and a common rotation remove only one rapidity and one azimuth. In particular, the two-point correlation $\Omega_2$ depends on the separation of the detectors in rapidity and azimuth.

The matrix elements in Eq.~\eqref{eq:OmegaN} are universal for a fixed Wilson-line geometry and color representation, once a renormalization and subtraction prescription is specified. They provide field-theoretic quantities for organizing and comparing nonperturbative energy correlations among soft hadrons. Event-shape power corrections are one familiar application of these correlation functions~\cite{Korchemsky:1999kt,Lee:2006nr,Mateu:2012nk}: the one-point nonperturbative matrix element $\Omega_1^\kappa$ controls leading hadronization effects, while higher moments probe weighted integrals of multi-point nonperturbative matrix elements $\Omega_n^\kappa$. Our pair-anchored correlators access these matrix elements more directly, along with their generalizations differential in the transverse velocities.

The paper is organized as follows. In Sec.~\ref{sec:NPmatrix}, we define the nonperturbative matrix elements for massive hadrons, demonstrate their transformation properties, and show how they appear in event shapes. In Sec.~\ref{sec:NewObservable}, we construct the pair-anchored observables and derive their dijet factorization with additional soft measurements. In Sec.~\ref{sec:OPE}, we develop an operator expansion relating the measured pair-anchored correlator to these matrix elements. In Sec.~\ref{sec:PythiaComparison}, we illustrate the extraction of these matrix elements from the pair-anchored correlators in parton-shower simulations. In particular, we extract the one-point function and its transverse-velocity dependence and the rapidity and azimuthal structure of the two-point function in both \textsc{Pythia} and \textsc{Herwig}. These comparisons express differences between hadronization models in terms of specified nonperturbative correlations. Measurements in data would allow these correlators to test  hadronization models and constrain their parameters. Appendices~\ref{appen:hgg} and~\ref{appen:higher-weight} consider adjoint sources and higher energy weights. 
\section{Nonperturbative Energy Correlations in the Dipole Background}
\label{sec:NPmatrix}

In this section we define the nonperturbative matrix elements that are the main objects of this paper. We first relate the transverse energy flow detectors of Eq. \eqref{eq:transverse-energy-action} to the resolved detector of Eq.~\eqref{eq:energy flow-stress} and discuss their symmetries.  We then define the dipole matrix elements $\Omega_n$ as correlators of these detectors in the presence of the dipole defect, derive their transformation properties, and identify the projections that are accessible in different measurements. Finally, we show how traditional event shapes sample these correlations, which illustrates why $\Omega_1$ is well studied while its higher-point relatives are not, motivating the pair-anchored energy correlators introduced in Sec.~\ref{sec:NewObservable}.

\subsection{Transverse energy flow with massive hadrons}
\label{subsec:massive-detectors}

In terms of the rapidity of Eq.~\eqref{eq:massive-kinematics}, $n\cdot p=m_Te^{-y}$ and $\bar n\cdot p=m_Te^{y}$, and the transverse velocity satisfies $0\le r\le1$. The polar angle $\theta$ of the hadron with respect to $\vec n$ and its speed $v=|\vec p\,|/E$ are
\begin{align}
  \cos\theta=\frac{\sinh y}{\sqrt{r^2+\sinh^2y}},\qquad
  v=\frac{\sqrt{r^2+\sinh^2y}}{\cosh y}.
  \label{eq:angle-speed}
\end{align}
For a massless hadron $r=v=1$, and $y$ coincides with the pseudorapidity $\eta=-\ln\tan(\theta/2)$. For a massive hadron $\sinh y=r\sinh\eta$, so a measurement at fixed rapidity and a measurement at fixed polar angle select different hadrons.

At fixed $r$, Eq.~\eqref{eq:angle-speed} trades the detector direction for $(y,\phi)$, with solid angle $d\Omega|_r=r^2\cosh y\,(r^2+\sinh^2y)^{-3/2}\,dy\,d\phi$. The factor of $\cosh y$ in this Jacobian cancels against the one in $E_h=m_{T,h}\cosh y$ in Eq.~\eqref{eq:mass-resolved-energy}, so that
\begin{align}
  \eT(r,y,\phi)
  =\frac{r^2}{(r^2+\sinh^2y)^{3/2}}\,
   \mathcal E\big(\vec n\,'(r,y,\phi),r\big)
  \label{eq:massive-energy-jacobian}
\end{align}
has the action of Eq.~\eqref{eq:transverse-energy-action}. Conversely, the angular detector of Eq.~\eqref{eq:angular-energy flow} at pseudorapidity $\eta$ and azimuth $\phi$ collects hadrons of transverse velocity $r$ at rapidity $y_r(\eta)$, with $\sinh y_r(\eta)=r\sinh\eta$. On any final state,
\begin{align}
  \mathcal E(\vec n\,'(\eta,\phi))\ket{X}
  =\cosh^3\eta\int_0^1dr\,r\,\eT\big(r,y_r(\eta),\phi\big)\ket{X}.
  \label{eq:fixed-angle-energy flow}
\end{align}
For massive hadrons the factor of $r$ converts the transverse-mass weight into a transverse-momentum weight: a detector at fixed angle weights hadrons by $p_T$, while a detector at fixed rapidity weights them by $m_T$.

These detectors are singled out by their behavior under the symmetries of a back-to-back pair of sources. Let $U_B(a)$ be a boost along $\vec n$ by rapidity $a$ and $U_R(\beta)$ a rotation about $\vec n$ by angle $\beta$. Both leave $r$ and $m_T$ unchanged; the boost shifts $y\to y+a$ at fixed $\phi$, and the rotation shifts $\phi\to\phi+\beta$ at fixed $y$, so Eq.~\eqref{eq:transverse-energy-action} gives
\begin{align}
  U_B(a)\,\eT(r,y,\phi)\,U_B^\dagger(a)=\eT(r,y+a,\phi),\qquad
  U_R(\beta)\,\eT(r,y,\phi)\, U_R^\dagger(\beta)=\eT(r,y,\phi+\beta).
  \label{eq:detector-symmetries}
\end{align}
The transverse energy flow operator is thus simply translated in its coordinates, with no accompanying Jacobian. Inserting Eq.~\eqref{eq:energy flow-stress} gives the representation of the transverse energy flow operator in terms of the energy-momentum tensor~\cite{Sveshnikov:1995vi,Korchemsky:1997sy,Hofman:2008ar,Belitsky:2013ofa,Mateu:2012nk},
\begin{align}
  \eT(r,y,\phi)
  =\frac{r}{\cosh^4y\,\sqrt{r^2+\sinh^2y}}
   \lim_{R\to\infty}R^3\,\vec n_k^{\,\prime}\,
   T^{0k}\big(R,\,Rv\,\vec n^{\,\prime}\big),
  \label{eq:transverse-energy-stress}
\end{align}
with $v=v(r,y)$ from Eq.~\eqref{eq:angle-speed}. The operator is evaluated at time $R$ and radius $Rv$, so a hadron of speed $v$ is registered by a detector that expands with it. Massive hadrons reach timelike infinity, and the detector at fixed $r<1$ resolves them.

In addition to the integrated operators of Eq.~\eqref{eq:transverse-energy-integrated}, we use the azimuth-integrated $\eT(r,y)=\int_0^{2\pi}d\phi\,\eT(r,y,\phi) \,.$

\subsection{Dipole matrix elements and their symmetries}
\label{subsec:dipole-matrix-elements}

The most differential energy correlator matrix elements in the dipole background are built from products of the transverse energy flow operators of Eq.~\eqref{eq:massive-energy-jacobian},
\begin{align}
  \Omega_n^\kappa(\{r_a\},\{y_a\},\{\phi_a\})
  =\frac{1}{N_\kappa}\mathrm{Tr}\,
   \bra0  Y_{\bar n}^{\bar\kappa\dagger}Y_n^{\kappa\dagger}
   \prod_{a=1}^n\eT(r_a,y_a,\phi_a)\,
   Y_n^\kappa Y_{\bar n}^{\bar \kappa} \ket0,
  \label{eq:OmegaN_massive}
\end{align}
with the Wilson lines
\begin{align}
  Y_n^\kappa=\mathrm P\exp\Big[ig\int_0^\infty ds\,n\cdot A^\kappa(ns)\Big],
  \label{eq:Wilson-line}
\end{align}
in the $\kappa$ color representation. 
The color trace is normalized by $N_\kappa=N_c$ and $N_c^2-1$ for a quark/antiquark and a gluon dipole defect, respectively. Each detector supplies one power of energy, so $\Omega_n^\kappa$ has mass dimension $n$. The lightlike Wilson lines introduce no scale of their own, so the only scale available to these vacuum matrix elements is $\LQCD$; thus, $\Omega_n\sim\LQCD^{\,n}$ up to any anomalous scale dependence introduced by renormalization.

Rotations and boosts via Eq.~\eqref{eq:detector-symmetries} reduce the number of independent rapidities and azimuths in $\Omega_n$. Acting on the Wilson lines, the boost rescales $n\to e^{a}n$ and $\bar n\to e^{-a}\bar n$, which is undone by the change of integration variable 
$s\to e^{-a}s$ for $Y_n$ and $s\to e^{a}s$ for $Y_{\bar n}$ in Eq.~\eqref{eq:Wilson-line}. Additionally, a rotation about $\vec n$ leaves $n$ and $\bar n$ fixed. Hence~\cite{Lee:2006nr,Mateu:2012nk}
\begin{align}
  U_B(a)\,Y_n Y_{\bar n}\,U_B^\dagger(a)
  = U_R(\beta)\,Y_n  Y_{\bar n}\, U_R^\dagger(\beta)
  =Y_n  Y_{\bar n}.
  \label{eq:source-symmetries}
\end{align}
Inserting $U^\dagger_B(-y_n) U_B(-y_n)=1$ and $U^\dagger_R(-\phi_n) U_R(-\phi_n)=1$ in Eq.~\eqref{eq:OmegaN_massive} and using the invariance of the vacuum gives
\begin{align}
  \Omega_n^\kappa(\{r_a\},\{y_a\},\{\phi_a\})
  =\Omega_n^\kappa(\{r_a\},\{y_a-y_n\},\{\phi_a-\phi_n\}).
  \label{eq:OmegaN_symmetry}
\end{align}
Thus, the $n$-point function depends on $n$ transverse velocities but only on $n-1$ relative rapidities and $n-1$ relative azimuths. 

The dipole has another useful combined symmetry transformation. A reflection through a plane containing $\vec n$ and the vector along $\phi=0$ sends $\phi\to-\phi$. Then, a rotation by $\pi$ about a transverse axis exchanges $n$ and $\bar n$; combined with charge conjugation, which exchanges the $\kappa$ and $\bar\kappa$ (quark and antiquark) lines, this rotation maps the dipole to itself. This rotation sends $(y_a,\phi_a)\to(-y_a,-\phi_a)$.
Since QCD is invariant under both operations and energy flow is even under charge conjugation, $\Omega_n$ is even under a common reversal of all azimuths and, composing the two operations, under a common reversal of all rapidities. For the gluon dipole the same conclusion follows without charge conjugation. The dependence on the relative rapidities and on the relative azimuths is therefore even.

For one detector these symmetries remove all coordinate dependence except $r$,
\begin{align}
  \Omega_1^\kappa(r,y,\phi)=\frac{1}{2\pi}\,\Omega_1^\kappa(r)
   ,\qquad
  \Omega_1^\kappa(r) \equiv\int_0^{2\pi} \!\! d\phi\
  \Omega_1^\kappa(r,y,\phi)  = \frac{1}{N_\kappa}\mathrm{Tr}\,
   \bra0 Y^{\bar\kappa\dagger}_{\bar n}Y^{\kappa\dagger}_n
      \,\eT(r,0)\,Y_n^\kappa Y^{\bar\kappa}_{\bar n}\ket0.
  \label{eq:Omega1_r}
\end{align}
The rapidity dependence of a single energy measurement in the dipole background is therefore fixed entirely by kinematics, as stated in the introduction. For two detectors, in contrast,
\begin{align}
  \Omega_2^\kappa(r_1,r_2,y_1,y_2,\phi_1,\phi_2)
  =\Omega_2^\kappa(r_1,r_2,\Delta y,\Delta\phi),\qquad
  \Delta y=y_1-y_2,\quad \Delta\phi=\phi_1-\phi_2,
  \label{eq:Omega2_symmetry}
\end{align}
with an even dependence on each of $\Delta y$ and $\Delta\phi$. The symmetries constrain this dependence but do not determine it. These nonperturbative energy correlations are universal matrix elements that encode how hadronization distributes energy and correlates it between different directions, in the background of the dipole defect that sources the soft radiation. The two-point function is the first member of the hierarchy that carries nontrivial angular information. 

The fully differential functions can be projected in several ways. Integrating over azimuths defines $\Omega_n(\{r_a\},\{y_a\})=\prod_a \int d\phi_a\,\Omega_n(\{r_a\},\{y_a\},\{\phi_a\})$, and a further integration with a common transverse-velocity weight $g(r)$ defines
\begin{align}
  \Omega_n^{\kappa[g]}(\{y_a\})
  = \bigg[ \prod_{a=1}^n \int_0^1 dr_a\,g(r_a) \bigg]\,
   \Omega_n^\kappa(\{r_a\},\{y_a\}).
  \label{eq:omega1ge}
\end{align}
Here the superscript $[g]$ labels the weight. 
Two weights play a special role. The unweighted integral $g(r)=1$ gives the $J$-scheme~\cite{Mateu:2012nk} functions $\Omega_n^{J,\kappa}(\{y_a\})=\prod_a \int dr_a\,\Omega_n^\kappa(\{r_a\},\{y_a\})$, which retain the rapidities and weight each hadron by $m_T$. 
For example, the one-point matrix element of Eq.~\eqref{eq:Omega1_intro} is $\OmegaR{1}=\int_0^1dr\,\Omega_1(r)$, and the matrix elements of Eq.~\eqref{eq:OmegaN} are the unweighted $r$ integrals of Eq.~\eqref{eq:OmegaN_massive} at fixed azimuths. 
In contrast, the weight $g(r)=r$ weights each hadron by $p_T$ at fixed rapidity; for a single detector it gives the $E$-scheme parameter $\Omega_1^E=\int_0^1dr\,r\,\Omega_1^\kappa(r)$.

Two distinct conventions enter any quoted value of these matrix elements. The weight $g(r)$ specifies which hadronic energies are measured and is fixed by the observable~\cite{Salam:2001bd,Mateu:2012nk}. Separately, the operator in Eq.~\eqref{eq:OmegaN_massive} must be renormalized, and its 
definition in the ${\overline{\rm MS}}$ scheme contains renormalon ambiguities, which can be removed by a scheme change that introduces additional (linear) scale dependence~\cite{Hoang:2007vb,Abbate:2010xh,Schindler:2023cww}. For fixed conventions the functions $\Omega_n$ are universal properties of QCD in the dipole defect background.

\subsection{Event shapes as projections of the dipole correlations}
\label{subsec:event-shapes}

The matrix elements above are familiar from the leading hadronization corrections to dijet $e^+e^-$ event shapes~\cite{Korchemsky:1999kt,Lee:2006nr,Abbate:2010xh,Mateu:2012nk}. For an event shape $e$ that is additive over soft hadrons, the soft contribution in the dijet limit is the eigenvalue of an operator built from the transverse energy flow~\cite{Mateu:2012nk},
\begin{align}
  Q\,\hat e_s=\int_0^1dr\int_{-\infty}^{\infty}dy\,f_e(r,y)\,\eT(r,y),
  \label{eq:massive_eshape}
\end{align}
where the measurement function $f_e(r,y)$ encodes the definition of $e$ and its treatment of hadron masses. For example, 2-jettiness and the sum of hemisphere masses, measured with full hadron four-momenta, have $f_e=e^{-|y|}$; other schemes for treating hadron masses give different functions $f_e(r,y)$ that are equal at $r=1$~\cite{Salam:2001bd,Mateu:2012nk}. In the tail region $\LQCD\ll Qe\ll Q$, the soft function factorizes from the perturbative cross section and can be expanded in moments~\cite{Korchemsky:1999kt,Lee:2006nr},
\begin{align}
  \Omega_n^e
  = \frac{1}{N_c}\mathrm{Tr}\,\bra0  Y^\dagger_{\bar n}Y^\dagger_n\,(Q\hat e_s)^n\,Y_n Y_{\bar n}\ket0
  = \int \prod_{a=1}^ndr_a\,dy_a\,f_e(r_a,y_a) \,
   \Omega_n(\{r_a\},\{y_a\}).
  \label{eq:event-shape-moments}
\end{align}
The $n$-th moment of the event-shape soft function is thus a weighted integral of the nonperturbative $n$-point dipole energy correlation, and the weight is fixed by the observable.
Here we suppress the superscripts $\kappa$, $\bar\kappa$, noting that $\kappa=q$ is the relevant choice for most $e^+e^-$ event shapes.

For $n=1$, Eq.~\eqref{eq:Omega1_r} removes the rapidity dependence of the matrix element, and the integral over $y$ acts only on $f_e$,
\begin{align}
  \Omega_1^e=c_e\,\Omega_1^{[g_e]},\qquad
  c_e=\int_{-\infty}^{\infty}dy\,f_e(1,y),\qquad
  g_e(r)=\frac{1}{c_e}\int_{-\infty}^{\infty}dy\,f_e(r,y),
  \label{eq:Om1e}
\end{align}
with $\Omega_1^{[g_e]}$ defined by Eq.~\eqref{eq:omega1ge}~\cite{Mateu:2012nk}. All of the dependence on the observable is now explicit. The nonperturbative input is the single universal function $\Omega_1(r)$, and the observable enters only through the calculable coefficient $c_e$ and the weight $g_e(r)$ with which $\Omega_1(r)$ is sampled. Since $\Omega_n\sim\LQCD^{\,n}$, the one-point function $\Omega_1$ gives the leading hadronization effect, of relative order $\LQCD/(Qe)$. This is the origin of the familiar statement that 
for a given observable
a single number $\Omega_1$ controls leading hadronization effects in $e^+e^-$ event shapes, and of its role in determinations of $\alpha_s$~\cite{Abbate:2010xh}.

For $n=2$, a boost along $\vec n$ sets one rapidity to zero but leaves the rapidity difference $\Delta y = y_1-y_2$,
\begin{align}
  \Omega_2^e=\int_0^1dr_1\,dr_2\int_{-\infty}^{\infty}d\Delta y\,
  \Big[\int_{-\infty}^{\infty}dy\,f_e(r_1,y+\Delta y)\,f_e(r_2,y)\Big]\,
  \Omega_2(r_1,r_2,\Delta y).
  \label{eq:Om2eboosted}
\end{align}
The two-point correlation enters through an observable-dependent kernel in $\Delta y$, so the second moment of an event shape measures one particular integral of 
the more general $\Omega_2$ in Eq.~\eqref{eq:OmegaN_massive}.
Such moments have been constrained by thrust cumulant data~\cite{Abbate:2012jh}. The second moment contributes to the distribution at relative order $\Omega_2^e/(Qe)^2$, one power of $\LQCD/(Qe)$ below the leading shift. At that order it is accompanied by perturbative corrections to the leading power correction, which are not of this form, causing a competition
\begin{align}
  \frac{\Omega_2^e}{(Qe)^2}
  \qquad\text{versus}\qquad
  \frac{\alpha_s\,\Omega_1'}{Qe}\,,
  \label{eq:Om1prime}
\end{align}
where $\Omega_1'$ is a proxy for a distinct nonperturbative matrix element generated at subleading power, for which no universality statement is available~\cite{Lee:2006nr,Mateu:2012nk}. The two are comparable whenever $\alpha_s\sim\LQCD/(Qe)$, which is why 
the second thrust cumulant moment
constrains a combination of $\Omega_2-\Omega_1^2$ 
and $\Omega_1'$ rather than $\Omega_2$ itself~\cite{Abbate:2012jh}. The situation is general. The higher-point functions $\Omega_n(\{r_a\},\{y_a\},\{\phi_a\})$ 
for $n>1$
are well-defined universal correlations in the dipole background, yet event shapes see them only through weak, angle-integrated projections, entangled with non-universal contributions that obstruct a clean extraction.

The above matrix elements also appear in the two-point energy correlator. Away from its endpoints, the leading hadronization correction to Eq.~\eqref{eq:EEC_def} arises when one of the two detectors registers a soft hadron while the other registers a hard particle~\cite{Schindler:2023cww,Lee:2024esz}. In the sum over ordered pairs, the soft hadron enters with weight $E_h/Q$ at fixed angle to either hard parton. The hard parton can be either the quark or the antiquark, whose contributions are related by $y\to-y$; since $\Omega_1$ is independent of $y$ the two contribute equally. Expressed in the variables of Eq.~\eqref{eq:massive-kinematics}, this measurement corresponds to $f_{\EEC}(r,y)=2\cosh y\,\delta\big(z-(1-\cos\theta(r,y))/2\big)$, and Eq.~\eqref{eq:Om1e} gives~\cite{Dokshitzer:1999sh,Korchemsky:1999kt,Belitsky:2001ij,Schindler:2023cww}
\begin{align}
  \EEC(z)=\EEC_{\rm pert}(z)
  +\frac{\sigma_0}{2\,[z(1-z)]^{3/2}}\,\frac{\Omega_1^E}{Q}+\cdots,
  \qquad
  \Omega_1^E=\int_0^1dr\,r\,\Omega_1(r),
  \label{eq:EECnonpert}
\end{align}
where $\sigma_0$ is the Born cross section. Since the energies here are measured at fixed angle, $\Omega_1$ enters with the $E$-scheme weight $g(r) = r$, as in Ref.~\cite{Mateu:2012nk}. In the next section, we will measure energies at fixed rapidities, which ultimately leads to $\Omega_1$ extracted in the $J$-scheme with $g(r) = 1$. Equation~\eqref{eq:EECnonpert} again involves only the one-point function, and one of the two detectors is spent on the soft hadron. In the observables introduced next, both anchoring detectors remain on the energetic jets, and the soft correlations are probed by additional detectors placed at specified coordinates relative to the pair. In the back-to-back factorization of Sec.~\ref{subsec:b2bfact} the 
$\Omega_1^E$ power 
correction in Eq.~\eqref{eq:EECnonpert} is carried by the jet functions 
as discussed in Sec.~\ref{subsec:np-corrections}, whereas the additional detectors probe $\Omega_n$ through the soft function.

\section{Pair-Anchored Energy Correlators}
\label{sec:NewObservable}

Our goal is to access nonperturbative matrix elements of Sec.~\ref{sec:NPmatrix} that capture energy correlations in a dipole defect background differentially in $r_a$, $\Delta y$, and $\Delta \phi$. To do so, we construct a new observable, the pair-anchored energy correlator, in Sec.~\ref{subsec:defnObs}, which is sensitive to soft nonperturbative radiation. We explore its back-to-back limit and derive its factorization theorem in Sec.~\ref{subsec:b2bfact}, and the soft function containing the additional measurements is discussed in Sec.~\ref{subsec:soft-measurements}. To illustrate the connection between pair-anchored energy correlators and the nonperturbative matrix elements, we discuss the nonperturbative power corrections to the observable in Sec.~\ref{subsec:np-corrections}.

\subsection{Definition for general anchors}
\label{subsec:defnObs}

Consider two final-state particles $i$ and $j$ with lightlike directions $n_i^\mu=(1,\vec n_i)$ and $n_j^\mu=(1,\vec n_j)$, separated by $z_{ij}=(1-\vec n_i\cdot\vec n_j)/2$, with $0\leq z_{ij}\leq 1$. We call $(i,j)$ an ordered anchor pair. Since $n_i\cdot n_j=2z_{ij}$, the rescaled anchor directions
\begin{align}
  n_{ij}^\mu=\frac{n_i^\mu}{\sqrt{z_{ij}}},\qquad
  \bar n_{ij}^\mu=\frac{n_j^\mu}{\sqrt{z_{ij}}},\qquad
  n_{ij}\cdot\bar n_{ij}=2,
  \label{eq:rescaled-anchors}
\end{align}
are normalized like the dipole directions $n$ and $\bar n$ of Sec.~\ref{sec:intro}. Every momentum then has the light-cone decomposition
\begin{align}
  p^\mu=\frac{\bar n_{ij}\cdot p}{2}\,n_{ij}^\mu
  +\frac{n_{ij}\cdot p}{2}\,\bar n_{ij}^\mu
  +\widetilde p_{\perp}^{\,\mu},
  \qquad
  n_{ij}\cdot\widetilde p_{\perp}=\bar n_{ij}\cdot\widetilde p_{\perp}=0,
  \label{eq:lightcone}
\end{align}
which defines its transverse momentum relative to the pair, $\widetilde p_{\perp}$. Here and below, a tilde marks a quantity defined relative to the anchor pair $i$ and $j$ to distinguish it from the dipole-frame quantities of Sec.~\ref{sec:intro}. For each particle $k$ we define a pair-relative rapidity $\widetilde y_k$ and a convenient associated variable $\widetilde\zeta_k$, together with a transverse mass and a transverse velocity, by replacing $(n,\bar n)\to(n_{ij},\bar n_{ij})$ in the dipole-frame definitions of Sec.~\ref{sec:intro}: 
\begin{align}
 \begin{gathered}
  \widetilde y_k=\frac12\ln\frac{\bar n_{ij}\cdot p_k}{n_{ij}\cdot p_k},
  \qquad
  \widetilde\zeta_k=\frac{n_{ij}\cdot p_k}{(n_{ij}+\bar n_{ij})\cdot p_k}
  =\frac{1-\tanh\widetilde y_k}{2},\\
  \widetilde m_{T,k}^{\,2}=(n_{ij}\cdot p_k)(\bar n_{ij}\cdot p_k),
  \qquad
  \widetilde r_k=\bigg(\frac{-\widetilde p_{\perp k}^{\,2}}{\widetilde m_{T,k}^{\,2}}\bigg)^{1/2}
  =\bigg(1-\frac{m_k^2}{\widetilde m_{T,k}^{\,2}}\bigg)^{1/2}.
 \end{gathered}
  \label{eq:pair-anchored-rapidity}
\end{align}
The rescaling by $z_{ij}=n_i\cdot n_j/2$ cancels in $\widetilde y_k$ and $\widetilde\zeta_k$, while in the transverse mass it combines to give
\begin{align}
  \widetilde m_{T,k}^{\,2}=\frac{2\,(n_i\cdot p_k)(n_j\cdot p_k)}{n_i\cdot n_j}.
  \label{eq:mT-anchors}
\end{align}
This is unchanged by independent rescalings $n_i\to\lambda_in_i$ and $n_j\to\lambda_jn_j$, as are $\widetilde p_{\perp k}$ and $\widetilde r_k$, so all three depend only on the directions of the anchors and not on their normalization $n_i^0=n_j^0=1$. The same rescaling shifts every $\widetilde y_k$ by $\tfrac12\ln(\lambda_j/\lambda_i)$, but rapidity differences are independent of it. The azimuth $\widetilde\phi_k$ is the angle of $\widetilde p_{\perp k}$ in the two-dimensional plane orthogonal to $n_{ij}$ and $\bar n_{ij}$, measured from a reference direction in that plane. However, the azimuthal differences need no reference direction:
\begin{align}
  \cos\big(\widetilde\phi_a-\widetilde\phi_b\big)
  =-\frac{\widetilde p_{\perp a}\cdot\widetilde p_{\perp b}}{\big(\widetilde p_{\perp a}^{\,2}\,\widetilde p_{\perp b}^{\,2}\big)^{1/2}}.
  \label{eq:pair-azimuth}
\end{align}

These coordinates are built from Lorentz products with the anchor directions and are therefore defined for any pair, whether or not the anchors are back to back. They are the coordinates of Eq.~\eqref{eq:massive-kinematics} with the dipole directions replaced by the rescaled anchors, so the properties derived in Sec.~\ref{subsec:massive-detectors} carry over. In particular, a boost along the anchor axis shifts $\widetilde y_k$ and leaves $\widetilde r_k$ and $\widetilde\phi_k$ unchanged. When the anchors become exactly back to back, $n_{ij}=n$ and $\bar n_{ij}=\bar n$, and $\widetilde y_k$, $\widetilde r_k$ and $\widetilde\phi_k$ reduce to the rapidity $y_k$, transverse velocity $r_k$ and azimuth $\phi_k$ of Sec.~\ref{sec:intro}.

The map from $\widetilde y_k\in(-\infty,\infty)$ to $\widetilde\zeta_k\in(0,1)$ is monotonic, with $\widetilde\zeta_k\to0$ as $\widetilde y_k\to+\infty$, $\widetilde\zeta_k=\tfrac12$ at $\widetilde y_k=0$, and $\widetilde\zeta_k\to1$ as $\widetilde y_k\to-\infty$. The variable thus compresses the entire pair-relative rapidity line onto the unit interval, which is convenient for binning, while still measuring a rapidity rather than an angle. In the dipole frame we use the same variable,
\begin{align}
  \zeta=\frac{n\cdot p}{(n+\bar n)\cdot p}=\frac{1-\tanh y}{2}\in(0,1),\qquad
  y(\zeta)=\frac12\ln\frac{1-\zeta}{\zeta},
  \label{eq:zeta-dipole}
\end{align}
which for a massless hadron coincides with $(1-\cos\theta)/2$. For a massless particle with direction $n_k$, $\widetilde y_k$ and $\widetilde\zeta_k$ depend only on angles
\begin{align}
  \widetilde y_k\big|_{m_k=0}=\frac12\ln\frac{z_{jk}}{z_{ik}},\qquad
  \widetilde\zeta_k\big|_{m_k=0}
  =\frac{n_i\cdot n_k}{(n_i+n_j)\cdot n_k}
  =\frac{z_{ik}}{z_{ik}+z_{jk}},
  \label{eq:zeta-massless}
\end{align}
so that $\widetilde\zeta_k\to0$ and $\widetilde y_k\to+\infty$ as $k$ approaches anchor $i$, and $\widetilde\zeta_k\to1$ and $\widetilde y_k\to-\infty$ as it approaches anchor $j$. For a massive particle, $\widetilde y_k$ and $\widetilde\zeta_k$ also depend on its speed. Since $E_k>|\vec p_k|$, the products $n_i\cdot p_k=E_k-\vec n_i\cdot\vec p_k$ and $n_j\cdot p_k=E_k-\vec n_j\cdot\vec p_k$ are positive, so $\widetilde y_k$ stays finite and $0<\widetilde\zeta_k<1$, even for a particle moving exactly along an anchor. Reversing the order of the anchors exchanges $n_{ij}$ and $\bar n_{ij}$. This leaves $\widetilde r_k$ unchanged and sends $\widetilde y_k\to-\widetilde y_k$, $\widetilde\zeta_k\to1-\widetilde\zeta_k$ and $\widetilde\phi_k\to-\widetilde\phi_k$. The last holds for a reference direction common to $(i,j)$ and $(j,i)$, since the sense of rotation in the transverse plane is set by the ordered pair through $\epsilon_{\mu\nu\rho\sigma}n_{ij}^\rho\bar n_{ij}^\sigma$, which changes sign under the exchange.

The pair-anchored energy correlator with $n$ additional detectors, resolved in all three coordinates, is
\begin{align}
  \EEC_n(z;\{\zeta_a,r_a,\phi_a\})
  ={}&\sum_X\int d\sigma_X\sum_{i,j\in X}\frac{E_iE_j}{Q^2}\,\delta(z-z_{ij})
  \nonumber\\
  &\times\prod_{a=1}^n\bigg[\sum_{k\in X}\frac{E_k}{Q}\,
   \delta\big(\zeta_a-\widetilde\zeta_k\big)\,
   \delta\big(r_a-\widetilde r_k\big)\,\delta\big(\phi_a-\widetilde\phi_k\big)\bigg],
  \label{eq:EECb2bn_def_full}
\end{align}
with a total of $n+2$ energy weights. For $n=0$ it is the EEC of Eq.~\eqref{eq:EEC_def}, $\EEC_0(z)=\EEC(z)$.

This observable can also be written as an operator. Writing the state as $\ket\psi=\mathcal O\ket0$, created by a source operator $\mathcal O$ that injects momentum $q$ with $q^2=Q^2$, we define for any product of detectors
\begin{align}
  \big\langle\mathcal E_1\cdots\mathcal E_N\big\rangle_q
  &\equiv\frac1\sigma\int d^4x\,e^{iq\cdot x}\,
   \bra0\mathcal O^\dagger(x)\,\mathcal E_1\cdots\mathcal E_N\,\mathcal O(0)\ket0\\
  &=\frac1\sigma\sum_X(2\pi)^4\delta^4(q-p_X)\,
   \bra0\mathcal O^\dagger(0)\ket X\bra X\mathcal E_1\cdots\mathcal E_N\,\mathcal O(0)\ket0,
  \label{eq:source-expectation}
\end{align}
where $\sigma=\int d^4x\,e^{iq\cdot x}\bra0\mathcal O^\dagger(x)\mathcal O(0)\ket0$. In this notation, the observable is an $(n+2)$-point energy correlator,
\begin{align}
  \EEC_n(z;\{\zeta_a,r_a,\phi_a\})
  =\frac{\sigma_{\rm tot}}{Q^{n+2}}\int d\Omega_i\,d\Omega_j\,
   \delta\Big(z-\frac{1-\vec n_i\cdot\vec n_j}{2}\Big)
   \Big\langle\mathcal E(\vec n_i)\,\mathcal E(\vec n_j)
   \prod_{a=1}^n\widetilde{\mathcal E}(\zeta_a,r_a,\phi_a)\Big\rangle_{q},
  \label{eq:pair-operator}
\end{align}
where $\sigma_{\rm tot}$ is the total cross section, and $n$ of the detector coordinates are measured relative to a distinguished pair. The pair-relative detector $\widetilde{\mathcal E}$ is the resolved energy flow operator of Eq.~\eqref{eq:mass-resolved-energy}, rebinned into pair-relative coordinates:
\begin{align}
  \widetilde{\mathcal E}(\zeta,r,\phi)
  =\int d\Omega'\int_0^1dr'\;
   \delta\big(\zeta-\widetilde\zeta\big)\,
   \delta\big(r-\widetilde r\big)\,
   \delta\big(\phi-\widetilde\phi\big)\;
   \mathcal E(\vec n\,',r'),
  \label{eq:pair-detector-integral}
\end{align}
where $\widetilde\zeta$, $\widetilde r$ and $\widetilde\phi$ are evaluated on a particle moving along $\vec n\,'$ with the transverse velocity $r'$ that labels the resolved detector. Like these coordinates, $\widetilde{\mathcal E}$ depends on the anchor directions $\vec n_i$ and $\vec n_j$, which the tilde leaves implicit. On a state it acts as
\begin{align}
  \widetilde{\mathcal E}(\zeta,r,\phi)\ket X
  =\sum_{k\in X}E_k\,\delta\big(\zeta-\widetilde\zeta_k\big)\,
   \delta\big(r-\widetilde r_k\big)\,\delta\big(\phi-\widetilde\phi_k\big)\ket X\,,
  \label{eq:pair-detector}
\end{align}
so that Eq.~\eqref{eq:pair-operator} reproduces Eq.~\eqref{eq:EECb2bn_def_full}.  Integrating over the transverse velocities and azimuths leaves the distribution in the pair-relative rapidities alone,
\begin{align}
  \EEC_n(z;\{\zeta_a\})
  =\sum_X\int d\sigma_X\sum_{i,j\in X}\frac{E_iE_j}{Q^2}\,\delta(z-z_{ij})
   \prod_{a=1}^n\bigg[\sum_{k\in X}\frac{E_k}{Q}\,
   \delta\big(\zeta_a-\widetilde\zeta_k\big)\bigg]\,.
  \label{eq:EECb2bn_def}
\end{align}
Each additional detector contributes an energy weight $E_k/Q$ and a bin in its pair-relative coordinates. Since every detector coordinate is defined relative to the same ordered pair, the reversed pair $(j,i)$ contributes the same event with all coordinates $\zeta_a\to1-\zeta_a$ simultaneously, and all $\phi_a\to-\phi_a$.

In practice, the observable is computed from an event record as follows. For each event, loop over ordered pairs $(i,j)$ of final-state particles and compute $z_{ij}$. For each pair, compute $\widetilde\zeta_k$, $\widetilde r_k$ and $\widetilde\phi_k$ for every particle $k$. This needs only the laboratory products $n_i\cdot p_k$ and $n_j\cdot p_k$ and the transverse projection of Eq.~\eqref{eq:lightcone}, with no boost. Then accumulate the total energy $\sum_kE_k$ in each bin, and fill the histogram in $z$ and the detector coordinates with the product of the $n$ bin energies times $E_iE_j$, divided by $Q^{n+2}$. Summing over the $r$ and $\phi$ bins gives Eq.~\eqref{eq:EECb2bn_def}.

\subsection{The back-to-back limit and its factorization}
\label{subsec:b2b-limit}\label{subsec:b2bfact}

We are interested in the region $z\to1$ with all additional coordinates held fixed away from the anchors, $0<\zeta_a<1$. In this region the anchors are two energetic particles from nearly opposite jets, and the expansion parameter is
\begin{align}
  \lambda\sim\sqrt{1-z},\qquad q_T\equiv Q\sqrt{1-z},\qquad
  Q\gg q_T\gg\LQCD.
  \label{eq:dijet-hierarchy}
\end{align}
Choosing $n=n_i$ and $\bar n=(1,-\vec n_i)$, the second anchor satisfies $n_j=\bar n+\mathcal O(\lambda)$, so the rescaled anchors of Eq.~\eqref{eq:rescaled-anchors} are $n_{ij}=n+\mathcal O(\lambda^2)$ and $\bar n_{ij}=\bar n+\mathcal O(\lambda)$. For particles at fixed rapidity, the pair-relative coordinates of Eq.~\eqref{eq:pair-anchored-rapidity} therefore reduce to the dipole-frame coordinates of Eqs.~\eqref{eq:massive-kinematics} and~\eqref{eq:zeta-dipole}, with the azimuths measured from a common reference direction,
\begin{align}
  \widetilde y_k=y_k+\mathcal O(\lambda),\qquad
  \widetilde\zeta_k=\zeta_k+\mathcal O(\lambda),\qquad
  \widetilde r_k=r_k+\mathcal O(\lambda),\qquad
  \widetilde\phi_k=\phi_k+\mathcal O(\lambda),
  \label{eq:b2b-coordinates}
\end{align}
for massive as well as massless hadrons. 

The relevant modes are those of soft-collinear effective theory (SCET)~\cite{Bauer:2000ew,Bauer:2000yr,Bauer:2001ct,Bauer:2001yt,Bauer:2002nz} with soft and collinear virtualities of the same order, usually denoted SCET$_{\rm II}$~\cite{Bauer:2002aj}.
In light-cone components $(n\cdot p,\bar n\cdot p,p_\perp)$ the collinear modes scale as $p_n\sim Q(\lambda^2,1,\lambda)$ and $p_{\bar n}\sim Q(1,\lambda^2,\lambda)$, and the soft modes as $p_s\sim Q(\lambda,\lambda,\lambda)$. The two anchors are collinear particles. An additional detector at fixed $0<\zeta_a<1$ registers particles at rapidities of order one, which are necessarily soft; collinear particles contribute only for $\zeta_a\to0$ or $1$ and are thus excluded by our restriction on the detector coordinates. The soft hadrons that carry the nonperturbative correlations of Sec.~\ref{sec:NPmatrix} have momenta of order $\LQCD$, below the perturbative soft scale $q_T$. Separating these two soft scales is the subject of Sec.~\ref{sec:OPE}.

At leading power the additional detectors therefore act only on soft radiation, and the anchors are measured as in the EEC. The hard and jet functions of the back-to-back $e^+e^-$  EEC~\cite{Collins:1981uw,Moult:2018jzp} are thus unchanged, and only the soft function is modified,
\begin{align}
  \EEC_n(z;\{\zeta_a\})\big|_{z\to1}
  &=\frac12\,H(Q,\mu)\int d^2k_\perp\int\frac{d^2b_\perp}{(2\pi)^2}\,
   e^{-ib_\perp\cdot k_\perp}\,
   \delta\Big(1-z-\frac{k_\perp^2}{Q^2}\Big)
  \nonumber\\
  &\hspace{1.5cm}\times
   J^q(b_T,\mu,\nu)\,J^{\bar q}(b_T,\mu,\nu)\,S_n(b_T,\{\zeta_a\},\mu,\nu),
  \label{eq:pair-anchored-b2b-factorization}
\end{align}
where $b_T = |b_\perp|$ and $|_{z\to1}$ denotes the contribution of dijet configurations, which governs the limit $z\to1$. For $n=0$ this is the factorization theorem of the EEC in the back-to-back limit, with a soft function $S_0(b_T,\mu,\nu)$ that measures only the total transverse momentum of the soft radiation. Here $H$ is the hard function for $e^+e^-\to q\bar q$, normalized so that $H=\sigma_0$ at tree level. The jet functions $J^{q,\bar q}$ are the energy-weighted integrals of the matching coefficients of the transverse-momentum-dependent fragmentation functions, and the soft function $S_n$ with the $n$ additional measurements is defined in Sec.~\ref{subsec:soft-measurements}.
The dependence of the functions on $\mu$ and $\nu$ enables us to sum logarithms of $Qb_T$, which after the integrations are equivalent to logarithms of $(1-z)$. 
For $n=0$ the dependence of these functions on the virtuality scale $\mu$ and the rapidity scale $\nu$ cancels in the product~\cite{Chiu:2012ir,Moult:2018jzp}, and Sec.~\ref{subsec:soft-measurements} explicitly checks that the insertions preserve this cancellation in the abelian channel at $\mathcal O(\alpha_s^2)$. Since the hard and jet functions are unchanged by the insertions, RG consistency of Eq.~\eqref{eq:pair-anchored-b2b-factorization} requires $S_n$ to have the same anomalous dimensions as $S_0$ to all orders, so the nonabelian contributions cannot change this conclusion. The variable $k_\perp$ is the total transverse momentum recoiling against the anchor pair, and $1-z=k_\perp^2/Q^2$ at leading power. For Higgs decay to gluons the same structure holds, but with gluon hard and jet functions and color adjoint Wilson lines in the soft function.

Since $S_n$ and $S_0$ have the same anomalous dimensions, the logarithms of $Qb_T$
are resummed for every $n$ by the same evolution equations as for the EEC. We evaluate each function at the scales where it contains no large logarithms: $\mu_H\sim Q$ for the hard function, $(\mu_J,\nu_J)\sim(\mu_b,Q)$ for the jet functions, and $(\mu_S,\nu_S)\sim(\mu_b,\mu_b)$ for the soft function, where $\mu_b=b_0/b_T$ and $b_0=2e^{-\gamma_E}$. Evolving them to a common scale gives~\cite{Collins:1981uw,Moult:2018jzp}
\begin{align}
  \EEC_n(z;\{\zeta_a\})\big|_{z\to1}
  &=\frac12\,H(Q,\mu_H)\int d^2k_\perp\int\frac{d^2b_\perp}{(2\pi)^2}\,
   e^{-ib_\perp\cdot k_\perp}\,
   \delta\Big(1-z-\frac{k_\perp^2}{Q^2}\Big)\,U(b_T,\{\mu_i,\nu_i\})
  \nonumber\\
  &\hspace{1.5cm}\times
   J^q(b_T,\mu_J,\nu_J)\,J^{\bar q}(b_T,\mu_J,\nu_J)\,S_n(b_T,\{\zeta_a\},\mu_S,\nu_S),
  \label{eq:pair-anchored-resummed}
\end{align}
where the last two arguments of the jet and soft functions are their virtuality and rapidity scales, and $U(b_T,\{\mu_i,\nu_i\})$ evolves the functions from these scales to a common one. It is determined by the renormalization-group equations
\begin{align}
 \begin{gathered}
  \mu\frac{d\ln H}{d\mu}=2\Gamma_{\rm cusp}\ln\frac{Q^2}{\mu^2}+\gamma_H,\qquad
  \mu\frac{d\ln J^q}{d\mu}=2\Gamma_{\rm cusp}\ln\frac{\nu}{Q}+\gamma_J,\\
  \mu\frac{d\ln S_n}{d\mu}=4\Gamma_{\rm cusp}\ln\frac{\mu}{\nu}+\gamma_S,\qquad
  \nu\frac{d\ln S_n}{d\nu}=-2\,\nu\frac{d\ln J^q}{d\nu}=\gamma_\nu,
 \end{gathered}
  \label{eq:rge}
\end{align}
with the cusp anomalous dimension $\Gamma_{\rm cusp}=\alpha_sC_F/\pi+\mathcal O(\alpha_s^2)$, non-cusp anomalous dimensions satisfying $\gamma_H+2\gamma_J+\gamma_S=0$, with $\gamma_H=-3\alpha_sC_F/\pi+\mathcal O(\alpha_s^2)$, and a rapidity anomalous dimension 
$\gamma_\nu=\gamma_\nu(b_T,\mu)$
obeying $\mu\,d\gamma_\nu/d\mu=-4\Gamma_{\rm cusp}[\alpha_s(\mu)]$. These equations are the same for all $n$. For the canonical choice, in which $\mu_H=\nu_J=Q$ and $\mu_S=\nu_S=\mu_J=\mu_b$, the jet and soft functions sit at the common virtuality $\mu_b$, and $U$ consists of the evolution of the hard function from $Q$ to $\mu_b$ and the rapidity evolution from $\mu_b$ to $Q$,
\begin{align}
  U(b_T,Q,\mu_b)=\exp\bigg[-\int_{\mu_b}^{Q}\frac{d\mu}{\mu}\Big(2\Gamma_{\rm cusp}\big[\alpha_s(\mu)\big]\ln\frac{Q^2}{\mu^2}+\gamma_H\big[\alpha_s(\mu)\big]\Big)\bigg]\Big(\frac{Q}{\mu_b}\Big)^{\gamma_\nu(b_T,\mu_b)},
  \label{eq:sudakov-exponent}
\end{align}
where $\gamma_\nu(b_T,\mu_b)$, the rapidity anomalous dimension at $\mu=\mu_b$, vanishes at one loop. 
Note that in Eq.~\eqref{eq:pair-anchored-resummed}
the $n$ dependence is carried entirely by $S_n$, which at its canonical scales contains no large $Qb_T$ logarithms.

\subsection{The soft function with energy flow insertions}
\label{subsec:soft-measurements}

The soft function of the usual EEC with $n=0$ is the dipole matrix element with a measurement of the total soft transverse momentum,
\begin{align}
  S_0(k_{\perp,s})
  &=\frac{1}{N_c}\mathrm{Tr}\,\bra0
   Y^\dagger_{\bar n}Y^\dagger_n\,
   \delta^{(2)}(k_{\perp,s}-\mathcal P_\perp)\,
   Y_n  Y_{\bar n} \ket0,
  \nonumber\\
  S_0(b_T)&=\int d^2k_{\perp,s}\,e^{ib_\perp\cdot k_{\perp,s}}\,S_0(k_{\perp,s}),
  \label{eq:S0_def}
\end{align}
where $\mathcal P_\perp$ is the transverse momentum operator acting on the soft final state,
and we suppress color representation labels $\kappa$ here for simplicity. 
At leading power, Eq.~\eqref{eq:b2b-coordinates} identifies the pair-relative coordinates with those of the dipole frame, so in the soft function a detector at fixed $\zeta$, integrated over $r$ and $\phi$, weights each soft hadron by $E_h\,\delta(\zeta-\zeta_h)$. Since $E=m_T\cosh y$ and $|d\zeta/dy|=1/(2\cosh^2y)$, this is the transverse energy flow of Eq.~\eqref{eq:transverse-energy-action} at the rapidity $y=y(\zeta)$,
\begin{align}
  \sum_{h\in X}E_h\,\delta(\zeta-\zeta_h)\ket X
  &=2\cosh^3y\int_0^1dr\,\eT(r,y)\ket X\\
  &=\frac14\,\zetaFactor{}\int_0^1dr\,\eT\big(r,y(\zeta)\big)\ket X,
  \label{eq:single-detector-jacobian}
\end{align}
where we used $\cosh^2y=1/[4\zeta(1-\zeta)]$. The energy weight at fixed rapidity thus produces the unweighted integral over $r$, which is the $J$-scheme projection. Weighting each detector by $g(r_a)$ in the $r$-resolved observable of Eq.~\eqref{eq:EECb2bn_def_full} inserts $g(r)$ into this integral and gives the other projections of Eq.~\eqref{eq:omega1ge}, such as the $E$-scheme for $g(r)=r$. The factor $[\zeta(1-\zeta)]^{-3/2}$ is a Jacobian and carries no dynamical information. For the observable of Eq.~\eqref{eq:EECb2bn_def}, the soft function with $n$ insertions is then
\begin{align}
  S_n(b_T,\{\zeta_a\})
  ={}&\frac{1}{(4Q)^n} \bigg[ \prod_{a=1}^n\zetaFactor{a} \bigg]\;
  \nonumber\\
  &\times
\frac{1}{N_c}\mathrm{Tr}\, \bra 0  Y^\dagger_{\bar n}Y^\dagger_n\,
e^{ib_\perp\cdot\mathcal P_\perp}
\frac12\Big[\prod_{a=1}^n\eT(y_a)+\prod_{a=1}^n\eT(-y_a)\Big]\,
   Y_n Y_{\bar n}\ket0,
  \label{eq:Sn_def}
\end{align}
with $y_a=y(\zeta_a)$. The two terms are the contributions of the ordered anchor pair and its reversal, which sends $\zeta_a\to1-\zeta_a$ and hence $y_a\to-y_a$.
For $n=0$, Eq.~\eqref{eq:Sn_def} reduces to $S_0(b_T)$, since each empty product equals $1$.  All detectors act on the same soft final state, which also produces the recoil encoded in $b_T$.   

We now verify that the additional measurements are compatible with the factorization theorem, which requires $S_n$ and $S_0$ to have the same anomalous dimensions, since the hard and jet functions are unchanged. Denote by $\hat S_n^{(\ell)}$ the perturbative $\mathcal O(\alpha_s^\ell)$ term of $S_n$, with the factor $\alpha_s^\ell$ included. The ordinary soft function $\hat S_0^{(1)}$ has ultraviolet and rapidity divergences, the latter arising from real emissions at large rapidity with fixed $k_\perp$, which overlap with the collinear sectors~\cite{Chiu:2012ir,Moult:2018jzp,Boussarie:2023izj}. With one detector at fixed rapidity, a single real perturbative emission instead gives a finite result. The quark dipole emits a soft gluon of momentum $k$ and rapidity $y_k$ with probability $dP(k)=\alpha_sC_F\,d^2k_\perp\,dy_k/(\pi^2k_\perp^2)$. In Eq.~\eqref{eq:Sn_def} the gluon is weighted by its transverse mass, $m_T=|k_\perp|$, because the factor $\cosh y$ of its energy is already contained in the Jacobian of Eq.~\eqref{eq:single-detector-jacobian}. Since $dP$ is independent of rapidity, both terms of Eq.~\eqref{eq:Sn_def} give the same result, and with $\int d^2k_\perp\,e^{ib_\perp\cdot k_\perp}/|k_\perp|=2\pi/b_T$ we find for $b_T>0$
\begin{align}
  \hat S_1^{(1)}(b_T,\zeta)
  &=\frac{1}{4Q}\,\zetaFactor{}\int dP(k)\,e^{ib_\perp\cdot k_\perp}\,|k_\perp|\,\delta(y-y_k)\\
  &=\frac{\alpha_s(\mu)\,C_F}{2\pi\,Q\,b_T}\,\zetaFactor{}.
  \label{eq:S11_pert}
\end{align}
The measurement at fixed rapidity removes the rapidity divergence for the measured gluon, and its energy weight removes the soft divergence, so no regulator is needed. Inserted into Eq.~\eqref{eq:pair-anchored-b2b-factorization} with tree-level hard and jet functions, this gives the leading-order (LO) perturbative prediction for the dijet contribution,
\begin{align}
  \frac{1}{\sigma_0}\,\widehat{\EEC}_1^{\rm LO}(z;\zeta)\big|_{z\to1}
  =\frac{\alpha_s(\mu)\,C_F}{8\pi}\,\frac{1}{\sqrt{1-z}}\,\zetaFactor{},
  \label{eq:tree-check}
\end{align}
which we have cross-checked by taking the soft limit of the $e^+e^-\to q\bar qg$ cross section with the measurement of Eq.~\eqref{eq:EECb2bn_def}. The $1/\sqrt{1-z}$ behavior follows because the energy weight of the additional detector supplies one power of $k_\perp\sim Q\sqrt{1-z}$: in momentum space the soft function scales as $1/k_\perp$ instead of the $1/k_\perp^2$ of the EEC at this order, so the $1/(1-z)$ of the EEC is replaced by $1/\sqrt{1-z}$.

\begin{figure}[t]
    \centering
    \includegraphics[width=0.95\linewidth]{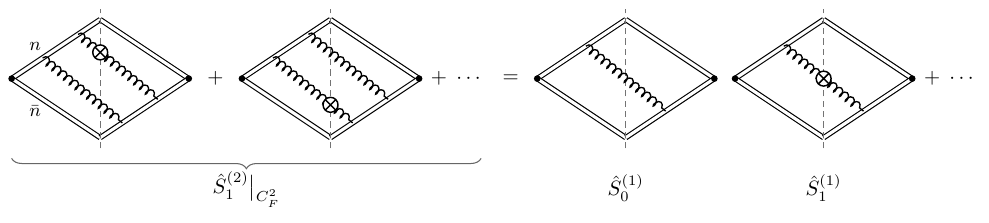}
    \caption{Independent-emission structure of the soft function with one detector insertion at $\mathcal O(\alpha_s^2)$ in the abelian channel. One gluon is registered by the detector (crossed circle) while the other contributes only to the recoil. Summing over which gluon is measured, the contribution factorizes into the one-loop soft function without a detector times the one-loop soft function with the detector, Eq.~\eqref{eq:S11_factorize}. Double lines are the Wilson lines along $n$ and $\bar n$, the dashed line is the final-state cut, and the ellipsis denotes symmetry permutations. 
}
\label{fig:abelian_soft}
\end{figure}

At $\mathcal O(\alpha_s^2)$ the soft final state contains two gluons, $k$ and $k'$. The detector at rapidity $y$ registers one of them, while the other is not seen by the detector and enters only through the total transverse momentum $\mathcal P_\perp=k_\perp+k'_\perp$ in the recoil factor $e^{ib_\perp\cdot\mathcal P_\perp}$. In the abelian color channel the two gluons are emitted independently, with probability $dP(k)\,dP(k')/2$, and the virtual corrections are scaleless. Summing over which gluon is measured,
\begin{align}
  \hat S_1^{(2)}\Big|_{C_F^2}
  &=\frac{1}{4Q}\,\zetaFactor{}\int\frac{dP(k)\,dP(k')}{2}\,e^{ib_\perp\cdot(k_\perp+k'_\perp)}\Big[|k_\perp|\,\delta(y-y_k)+|k'_\perp|\,\delta(y-y_{k'})\Big]
  \nonumber\\
  &=\frac{1}{4Q}\,\zetaFactor{}\int dP(k)\,e^{ib_\perp\cdot k_\perp}\,|k_\perp|\,\delta(y-y_k)\int dP(k')\,e^{ib_\perp\cdot k'_\perp}
  =\hat S_1^{(1)}\,\hat S_0^{(1)},
  \label{eq:S11_factorize}
\end{align}
where the second line uses the symmetry under $k\leftrightarrow k'$, and $\hat S_0^{(1)}=\int dP(k)\,e^{ib_\perp\cdot k_\perp}$ is the one-loop soft function of the EEC, with its dimensional and rapidity regulators implicit. The factorization follows because the recoil factor is the product of the factors for the two gluons, as illustrated in Fig.~\ref{fig:abelian_soft}. The rapidity and ultraviolet divergences of $\hat S_0^{(1)}$ therefore multiply the finite one-loop measured function. This is exactly the structure implied by a common multiplicative renormalization of $S_n$ and $S_0$,
\begin{align}
  S_{n,\rm bare}=Z_S(\mu,\nu)\,S_{n,\rm ren}
  \quad\Longrightarrow\quad
  \hat S^{(2)}_{1,\rm bare}\Big|_{\rm poles,\,C_F^2}=Z_S^{(1)}\,\hat S_1^{(1)},
  \label{eq:S0_pert}
\end{align}
with $Z_S^{(1)}$ the $\mathcal O(\alpha_s)$ term of $Z_S$, since the measured function starts at $\mathcal O(\alpha_s)$ and its first counterterm contribution appears at $\mathcal O(\alpha_s^2)$. This shows that the divergences requiring cancellation against the jet functions are unchanged by the insertions in the abelian channel at this order. The same structure is expected for $S_n$ with any $n$, with the measured gluons at fixed rapidities and the unmeasured emissions building up $S_0$, although we do not compute these terms explicitly here. Since the abelian terms alone supply the divergences required by Eq.~\eqref{eq:S0_pert}, the nonabelian terms of $\mathcal O(\alpha_s^2C_FC_A)$ are not expected to spoil this structure by introducing new divergences, apart from those removed by the renormalization of $\alpha_s$ in Eq.~\eqref{eq:S11_pert}. This is consistent with color coherence, by which the correlated terms vanish when either gluon is emitted at large rapidity, so they produce no rapidity divergence. Computing the finite nonabelian terms, and demonstrating this factorization explicitly for $n>1$, is left to future work.

\subsection{Nonperturbative power corrections}
\label{subsec:np-corrections}

The jet and soft functions in Eq.~\eqref{eq:pair-anchored-resummed} also depend on the hadronization scale $\LQCD$, which we 
leave implicit when writing $J^q(b_T,\mu,\nu)$ and $S_n(b_T,\{\zeta_a\},\mu,\nu)$.
Let a hat denote the perturbative part of a jet or soft function, as in $\hat J^q$ and $\hat S_n$.
At leading order in $\alpha_s$ and leading power in $\LQCD b_T$, each function is the sum of its perturbative part and a nonperturbative term. For the jet functions this decomposition was derived in Ref.~\cite{Jaarsma:2025tck}. The nonperturbative term arises when the anchor detector registers a soft hadron close to the direction of its jet, and its matrix element is the one-point function at fixed angle, the $E$-scheme parameter $\Omega_1^E$ of Eq.~\eqref{eq:EECnonpert}~\cite{Dokshitzer:1999sh,Jaarsma:2025tck},
\begin{align}
  J^q(b_T,\mu,\nu)= \hat J^q(b_T,\mu,\nu)-\Omega_1^E\,b_T\, \hat {\cal J}^q(b_T,\mu,\nu) +\dots,
  \label{eq:jet-NP}
\end{align} 
and likewise for $J^{\bar q}$, where the ellipsis denotes higher orders in $\alpha_s$ and $\LQCD b_T$. This correction is the same for every $n$. It involves the $E$-scheme parameter, $\Omega_1^E$, rather than the $J$-scheme $\Omega_1^J$ appearing for the soft function below, because the anchor detector measures energy at a fixed angle, whereas the additional detectors bin in rapidity (Sec.~\ref{subsec:event-shapes}). 

The soft function involves two soft scales: the scale $1/b_T\sim q_T$ of the perturbative radiation that recoils against the anchors, and the hadronization scale $\LQCD$. A detector at fixed rapidity registers either perturbative radiation, which contributes a factor $\alpha_s/(Qb_T)$ as in Eq.~\eqref{eq:S11_pert}, or nonperturbative hadrons, whose energies are of order $\LQCD$. Consider the term in which all $n$ detectors register nonperturbative hadrons. The factor $e^{ib_\perp\cdot\mathcal P_\perp}$ in Eq.~\eqref{eq:Sn_def} measures the total transverse momentum of the soft final state, to which these hadrons contribute only an amount of order $\LQCD\ll1/b_T$. At leading power their contribution to it can be dropped, so the recoil is supplied by the unmeasured perturbative radiation alone. When this radiation is emitted independently of the measured hadrons, as for the abelian contributions in Eq.~\eqref{eq:S11_factorize}, the term factorizes, and
\begin{align}
  S_n(b_T,\{\zeta_a\},\mu,\nu)= \hat S_n(b_T,\{\zeta_a\},\mu,\nu)+S_{n,\rm NP}(\{\zeta_a\})\, 
  \hat {\cal S}_n(b_T,\mu,\nu)
  +\dots,
  \label{eq:S-NP-factorize}
\end{align}
where $S_{n,\rm NP}$ is Eq.~\eqref{eq:Sn_def} with $e^{ib_\perp\cdot\mathcal P_\perp}\to 1$, that is, the soft function without the recoil measurement. 
At lowest order we can set the perturbative Wilson coefficient $\hat {\cal S}_n(b_T,\mu,\nu) =  \hat S_0(b_T,\mu,\nu)$, which is also a valid replacement for the $\mu$ and $\nu$ dependent terms at ${\cal O}(\alpha_s)$. 
The matrix element in $S_{n,\rm NP}$ is that of Eq.~\eqref{eq:OmegaN_massive} integrated over all $r_a$ and $\phi_a$, which is the $J$-scheme function of Eq.~\eqref{eq:omega1ge}, so
\begin{align}
  S_{n,\rm NP}(\{\zeta_a\})
  &=\frac{1}{(4Q)^n}\prod_{a=1}^n\zetaFactor{a}\;
   \frac12\big(\OmegaR{n}(\{y_a\})+\OmegaR{n}(\{-y_a\})\big)
  \nonumber\\
  &=\frac{1}{(4Q)^n}\prod_{a=1}^n\zetaFactor{a}\;\OmegaR{n}(\{y_a\}).
  \label{eq:soft-NP-normalization}
\end{align}
The second equality uses the evenness of $\Omega_n$ under a common reversal of the rapidities. Below we also write $\OmegaR{n}(\{\zeta_a\})$ as shorthand for $\OmegaR{n}(\{y(\zeta_a)\})$. The ellipsis in Eq.~\eqref{eq:S-NP-factorize} denotes, for $n\ge2$, mixed terms in which only some of the detectors $\eT$ register nonperturbative hadrons. In these the perturbative gluons act as additional color sources, so the nonperturbative matrix elements that appear are in general not those of Sec.~\ref{sec:NPmatrix}. At leading order the purely perturbative part contains no scale other than $b_T$, so $\hat S_n(b_T,\{\zeta_a\},\mu,\nu)\propto[\alpha_s/(Qb_T)]^n$, as in Eq.~\eqref{eq:S11_pert} for $n=1$, and a term with $k$ nonperturbative detectors scales as $(\LQCD/Q)^k[\alpha_s/(Qb_T)]^{n-k}$.

Inserting Eq.~\eqref{eq:jet-NP} and Eq.~\eqref{eq:S-NP-factorize} into Eq.~\eqref{eq:pair-anchored-resummed}, several terms appear of the form $b_T$ times the perturbative integrand of the EEC. We denote the corresponding integrals by
\begin{align}
  \mathcal I_p(z)
  &=\frac12 \int\!\! d^2k_\perp\int\!\!\frac{d^2b_\perp}{(2\pi)^2}\,e^{-ib_\perp\cdot k_\perp}\,\delta\Big(1-z-\frac{k_\perp^2}{Q^2}\Big)\,U(b_T,\{\mu_i,\nu_i\})
\,(Qb_T)^{-p}\nonumber\\
&= \ff{1}{8} \int_0^\infty d(b_TQ)^2 \, J_0(b_T Q \sqrt{1-z}) \,U(b_T,\{\mu_i,\nu_i\}) \,(Qb_T)^{-p}\,,
  \label{eq:Ip-def}
\end{align}
so that $\sigma_0\,\mathcal I_0(z)$ is the perturbative EEC as $z\to1$, valid at LL and NLL, where the boundary terms for the jet and soft functions are taken at tree level. At leading order the perturbative dressing of every term in $\EEC_n$ is that of Eq.~\eqref{eq:Ip-def}, with $p=-1$ for the jet-function correction. 
Since the integral is dominated by $b_T\sim1/(Q\sqrt{1-z})$, the Fourier transform gives the naive scaling
\begin{align}
  \mathcal I_p(z)\sim\frac{1}{(1-z)^{1-p/2}},
  \label{eq:Ip-scaling}
\end{align}
up to logarithms of $1-z$.  For odd $p$ the naive scaling is apparent at tree level; for example, $\mathcal I_1(z)\sim 1/(4\sqrt{1-z})$ and $\mathcal I_{-1}(z)\sim -1/[4(1-z)^{3/2}]$. 
For $p=0$ the logarithms that arise are the Sudakov logarithms of the EEC. 

For $n=0$, Eq.~\eqref{eq:jet-NP} gives $\EEC_0(z)|_{z\to1} = \sigma_0 (\mathcal I_0(z)-2(\Omega_1^E/Q)\,\mathcal I_{-1}(z))$, and the second term reproduces the limit $z\to1$ of Eq.~\eqref{eq:EECnonpert}. For $n=1$, Eqs.~\eqref{eq:S11_pert}, \eqref{eq:soft-NP-normalization} and~\eqref{eq:jet-NP} give, with each coefficient at leading order,
\begin{align}
  \EEC_1(z;\zeta)\big|_{z\to1}
  = \sigma_0 \zetaFactor{}\bigg[ \bigg(\frac{\OmegaR{1}}{4Q}
  -\frac{\alpha_sC_F}{\pi}\,\frac{\Omega_1^E}{Q} \bigg)\mathcal I_{0}(z)+\frac{\alpha_sC_F}{2\pi}\,\mathcal I_1(z)\bigg],
  \label{eq:EEC1-NP}
\end{align}
up to corrections of order $\LQCD^2$, $\alpha_s^2$, and $\alpha_s\LQCD$ from correlated emissions. The terms multiplying $\mathcal{I}_0$ are first the nonperturbative soft contribution and second the nonperturbative jet-function correction combined with a perturbative soft measurement. The latter is suppressed by $\alpha_s$, and we discard it in our analysis. The term multiplying $\mathcal{I}_1$ is the perturbative contribution of Eq.~\eqref{eq:tree-check}. The $\OmegaR{1}$ term scales as $\ff{\OmegaR{1}}{Q(1-z)}$ and the last term scales as $\ff{\alpha_s}{\sqrt{1-z}}$, so they are of equal size for $\alpha_s \sim \ff{\LQCD}{Q\sqrt{1-z}}$. 
Their different $z$ dependence allows the nonperturbative and perturbative terms to be separated, which we use in Sec.~\ref{sec:PythiaComparison}. 
For general $n$, the term with $k$ nonperturbative detectors multiplies $\mathcal I_{n-k}$, so
\begin{align}
  \EEC_n(z;\{\zeta_a\})\big|_{z\to1}
 & \sim\sigma_0\prod_{a=1}^n\zetaFactor{a}\,
  \sum_{k=0}^n\Big(\frac{\LQCD}{Q}\Big)^k\alpha_s^{n-k}\,(1-z)^{(n-k)/2-1}
  \nonumber \\
  &\qquad  + \sigma_0\,  F(\{\zeta_a\})\, \alpha_s^n \Theta(n \geq 2)   + \ldots  \,,
  \label{eq:EECn-scaling}
\end{align}
where the ellipses denote terms that are further suppressed by an additional power of $\alpha_s$, a positive power of $1-z$, or both. 
The jet-function correction to the term with $k$ nonperturbative detectors multiplies $\mathcal I_{n-k-1}$, which has the scaling of the term with $k+1$ such detectors and is suppressed relative to it by $\alpha_s$. The leading term as $z\to1$ is therefore the purely nonperturbative one, $S_{n,\rm NP}(\{\zeta_a\})\,\mathcal I_0(z)$. Equation~\eqref{eq:S-NP-factorize} neglects the transverse momentum of the measured hadrons in $e^{ib_\perp\cdot\mathcal P_\perp}$. After the average over azimuth this is a correction of relative order $\LQCD^2b_T^2$, of the same size as the intrinsic nonperturbative transverse-momentum corrections of TMD factorization, which enter as nonperturbative contributions to the functions in
Eq.~\eqref{eq:pair-anchored-resummed}~\cite{Collins:1984kg,Boussarie:2023izj}.

The first line of Eq.~\eqref{eq:EECn-scaling} accounts for the dijet configurations of Eq.~\eqref{eq:pair-anchored-b2b-factorization}, in which every additional detector registers soft radiation. Relative to $\EEC_0$, each detector then costs a factor $\alpha_s\sqrt{1-z}$ if it registers perturbative soft radiation, whose energy is set by the recoil to be of order $q_T$, and a factor $\LQCD/Q$ if it registers nonperturbative hadrons, with no suppression in $\alpha_s$ or $1-z$. For $n\geq2$, the second line of Eq.~\eqref{eq:EECn-scaling}, with a coefficient $F(\{\zeta_a\})$, accounts for the multijet configurations in which all additional detectors register hard partons whose transverse momenta relative to the anchor pair balance among themselves. Since the matrix elements and phase space are smooth when two additional hard partons are back to back, these configurations scale as $(1-z)^0$ and thus cost $\alpha_s^n(1-z)$ relative to $\EEC_0$, compared with $\alpha_s^n(1-z)^{n/2}$ when the same detectors register perturbative soft radiation. This hard region is therefore of the same order in $\alpha_s$ as the corresponding soft term, and it is of the same order in $1-z$ for $n=2$ and dominant for $n\geq3$. A similar comparison applies to the mixed terms of Eq.~\eqref{eq:EECn-scaling}, with $n$ replaced by the number $n-k$ of perturbative detectors. Since each nonperturbative detector trades a factor $\alpha_s\sqrt{1-z}$ for $\LQCD/Q$, a term becomes more singular in $1-z$ as $k$ increases, but more suppressed by $(\LQCD/Q)^k$. The terms with $k\geq n-1$ are more singular than the hard region.

For $n=1$, the hard region can be neglected. The single measured hard parton must be balanced by an unmeasured one, so the hard region starts at $\mathcal O(\alpha_s^2)$, beyond the order shown in Eq.~\eqref{eq:EECn-scaling}, and is suppressed by $\alpha_s\sqrt{1-z}$ relative to the perturbative term of Eq.~\eqref{eq:EEC1-NP}. For $n=2$ it has the same $z$ dependence as the purely perturbative soft term, up to logarithms, and therefore contributes to the coefficient $\R_2^{(2)}$ of Eq.~\eqref{eq:OPE_n2} below, which drops out of the extractions of $\OmegaR{2}$ and $\Omega_1'\R_1^{(2)}$.

The boost symmetry of the dipole acts as a shift of every $y_a$, so it is manifest in the extracted matrix elements: $\OmegaR{1}$ must be independent of $\zeta$, so that the $\zeta$ dependence of the nonperturbative contribution to $\EEC_1$ is entirely the Jacobian in Eq.~\eqref{eq:soft-NP-normalization}, and $\OmegaR{2}$ can depend only on
\begin{align}  \label{eq:delta-y}
  \Delta y=y_1-y_2
  =\frac12\ln\frac{(1-\zeta_1)\,\zeta_2}{\zeta_1\,(1-\zeta_2)} \,.
\end{align}
These predictions are tested directly in Sec.~\ref{sec:PythiaComparison}.

\subsection{Isolating hadronic matrix elements}
\label{sec:OPE}

We now discuss how to extract the universal nonperturbative correlations $\OmegaR{n}$ in the background of the back-to-back Wilson-line defect, focusing on $n=1$ and $n=2$. As argued in Sec.~\ref{subsec:b2bfact} and checked in the abelian channel at $\mathcal O(\alpha_s^2)$ in Sec.~\ref{subsec:soft-measurements}, the factorization theorem for $\EEC_n$ contains the same hard and jet functions as that for $\EEC_0$, together with a soft function $S_n$ that has the same anomalous dimensions as $S_0$. The evolution factor $U$ in Eq.~\eqref{eq:pair-anchored-resummed} is therefore the same for all $n$, and the integrands for $\EEC_n$ and $\EEC_0$ differ only through the boundary condition of the soft function at its canonical scales, $S_n$ instead of $S_0$. We therefore expect the ratio $\EEC_n/\EEC_0$ to depend much more weakly on $\ln(1-z)$ than $\EEC_n$ itself.

Up to NLL, and neglecting the running of the coupling $\alpha_s(\mu_S)$ in Eq.~\eqref{eq:S11_pert}, the boundary conditions of $S_n$ and $S_0$ differ only by powers of $b_T$ in the integrand, with a factor $1/(Qb_T)$ for each detector that registers perturbative radiation. Nontrivial boundary conditions, which can depend on $n$ in a more complicated way, first enter at NNLL in the standard counting~\cite{Moult:2018jzp}. Each term in $\EEC_n$ is therefore of the form of $\mathcal I_p$ in Eq.~\eqref{eq:Ip-def}, with a coefficient independent of $z$. From the naive scaling of Eq.~\eqref{eq:Ip-scaling}, we then expect
\begin{align}
\label{eq:naiveRatioI}
\frac{\mathcal{I}_n(z)}{\mathcal{I}_0(z)} \propto(1-z)^{n/2}\,.
\end{align}
To test this, we computed $\mathcal I_{-1}/\mathcal I_0$, $\mathcal I_1/\mathcal I_0$, and $\mathcal I_2/\mathcal I_0$ numerically from Eq.~\eqref{eq:Ip-def} with LL and NLL evolution. In the integrand of Eq.~\eqref{eq:Ip-def}, we include a nonperturbative function $e^{-2 g^2 b_T^2}$, with $g = 0.167$ GeV, to improve numerical stability by regulating the large $b_T$ part of the integral. 
We also use the $b^*$ prescription~\cite{Collins:1984kg,Ebert:2020sfi}, 
\begin{align}
    b^*_T(b_T) = \ff{b_T}{\sqrt{1 + \frac{b^2_T}{b_{\rm max}^2}}}\kla{\,,}
\end{align}
and we set $\mu_J^* = \mu_S^* = \mu_0 = \ff{b_0}{b_T^*}$ to ensure that we do not evolve to nonperturbative scales. 

\begin{figure}[t]
    \centering
    \begin{subfigure}{0.49\textwidth}
        \centering
        \includegraphics[width=\linewidth]{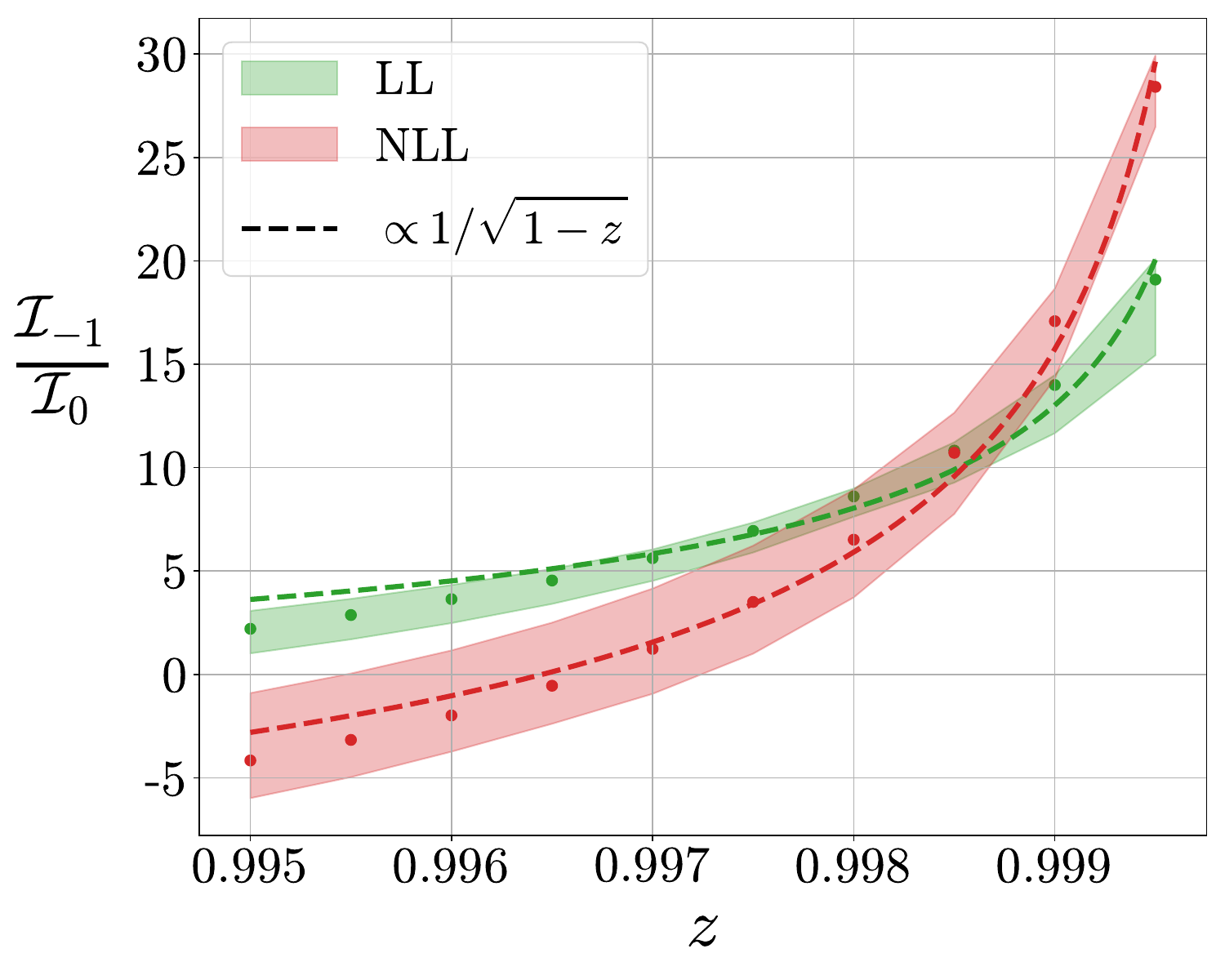}
        \caption{$\mathcal I_{-1}/\mathcal I_0$}
        \label{fig:Ratio-1}
    \end{subfigure}
    \hfill
    \begin{subfigure}{0.49\textwidth}
        \centering
        \includegraphics[width=\linewidth]{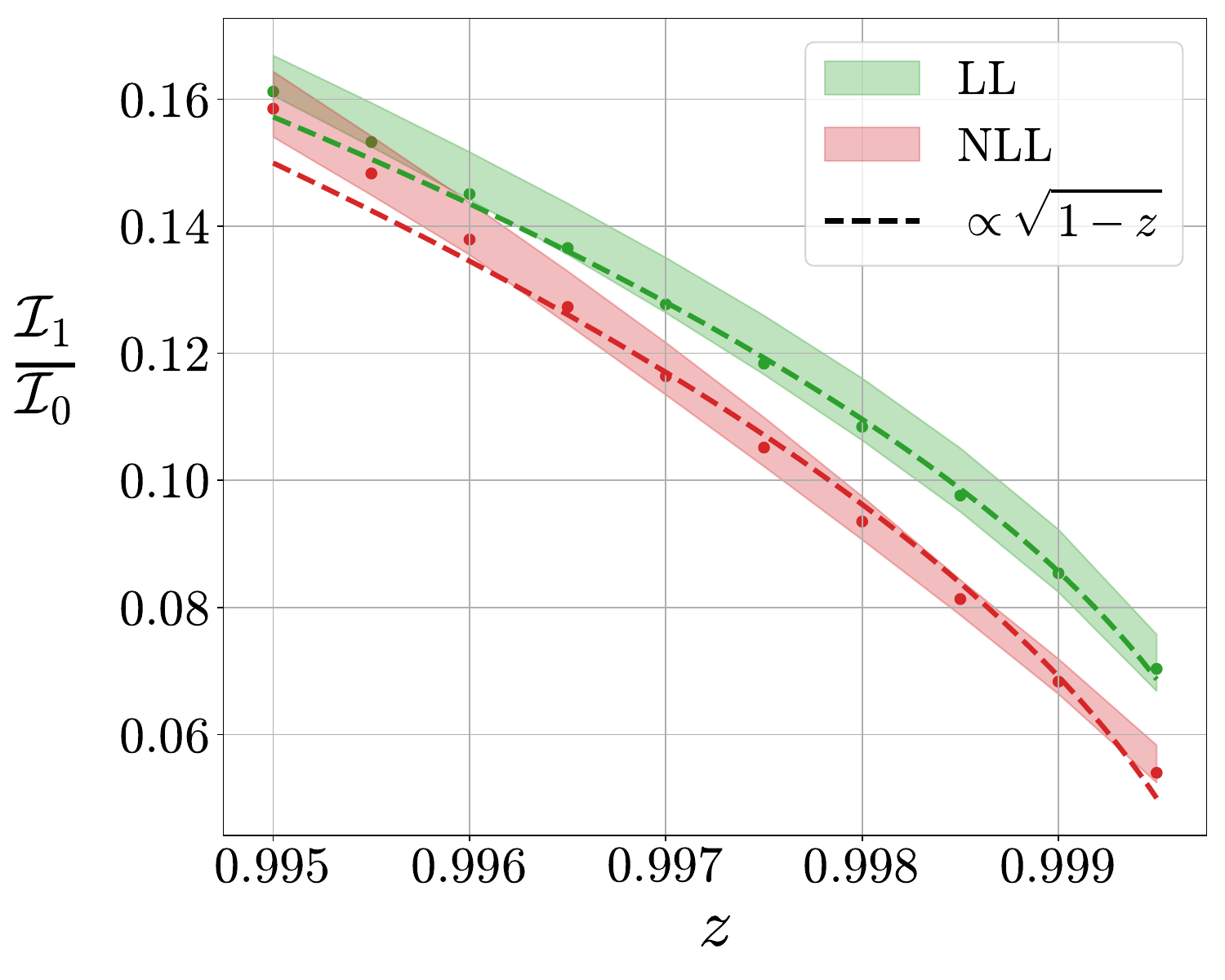}
        \caption{$\mathcal I_1/\mathcal I_0$}
        \label{fig:Ratio1}
    \end{subfigure}

    \vspace{5mm}

    \begin{subfigure}{0.49\textwidth}
        \centering
        \includegraphics[width=\linewidth]{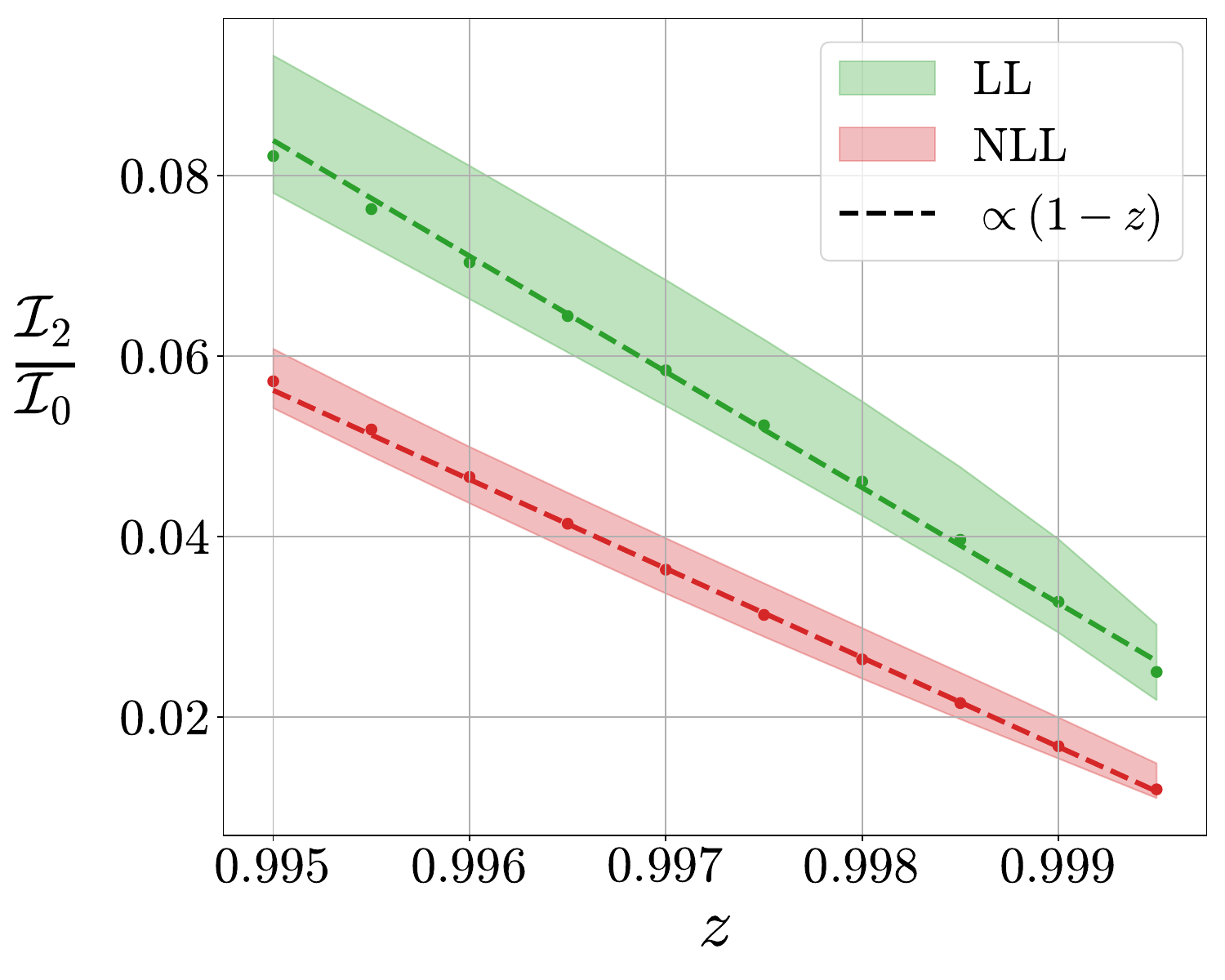}
        \caption{$\mathcal I_2/\mathcal I_0$}
        \label{fig:Ratio2}
    \end{subfigure}
    \caption{Ratios $\mathcal I_{-1}/\mathcal I_0$, $\mathcal I_1/\mathcal I_0$, and $\mathcal I_2/\mathcal I_0$ of the integrals of Eq.~\eqref{eq:Ip-def}, in arbitrary normalization, computed with LL and NLL resummation of $\ln(1-z)$ effects. The plots exhibit cancellations between the numerators and denominator, and the dashed curves are fits to $A_n\,(1-z)^{n/2}+B_n$, representing the simple scaling from Eq.~\eqref{eq:naiveRatioI}.}
    \label{fig:RatioNoLog}
\end{figure}

As shown in Fig.~\ref{fig:RatioNoLog}, the ratios of $\mathcal{I}_1$, $\mathcal{I}_2$, and $\mathcal{I}_{-1}$ with respect to $\mathcal{I}_0$ follow the anticipated $(1-z)^{n/2}$ scaling. Here we fit to the functional form 
\begin{align}
\label{eq:fitRatioI}
\frac{\mathcal{I}_n(z)}{\mathcal{I}_0(z)} = A_n \, (1-z)^{n/2} + B_n  
  \,,
\end{align}
including a constant that captures the nonperturbative physics induced by the nonperturbative function and $b^*$ prescription. Increasing $b_{\rm max}$ and decreasing $g$ cause this constant to decrease, with the evolution covering progressively more of the perturbative range $Q \sqrt{1-z} \in (2\,\mathrm{GeV}, 9\,\mathrm{GeV})$. Table~\ref{tab:parameter-fits} lists the fitted values for $b_{\textrm{max}} = 2 e^{-\gamma_E} \, \textrm{GeV}^{-1}$ and $g = 0.167$ GeV. 

\begin{table}[t]
\centering
\begin{tabular}{l c c c c}
\hline
 & \multicolumn{2}{c}{\textsc{LL}} & \multicolumn{2}{c}{\textsc{NLL}} \\
 &  $A_n$ & $B_n$ & $A_n$ & $B_n$  \\
\hline
${\mathcal{I}_{-1}}/{\mathcal{I}_0}$ & $0.5$ & $-3.6$ & $0.9$ & $-18.2$  \\
${\mathcal{I}_1}/{\mathcal{I}_0}$  & $1.8$ & $0.03$ & $2.0$ & $0.003$   \\
${\mathcal{I}_2}/{\mathcal{I}_0}$  & $12.8$ & $0.02$ & $9.8$ & $0.007$  \\
\hline
\end{tabular}
\caption{Parameters of the fits of Eq.~\eqref{eq:fitRatioI} in Fig.~\ref{fig:RatioNoLog}.}
\label{tab:parameter-fits}
\end{table}

Under this assumption, the ratios take a simple form.\footnote{This assumption only keeps the expressions simple and is not essential. One could instead keep the ratios $\mathcal I_n(z)/\mathcal I_0(z)$ in the expressions below and compute them numerically from Eq.~\eqref{eq:Ip-def}.} For $n=1$, dividing Eq.~\eqref{eq:EEC1-NP} by $\EEC_0(z) =\sigma_0 \big[ \mathcal I_0(z)-2(\Omega_1^E/Q)\,\mathcal I_{-1}(z) \big]$ gives
\begin{align}
  \frac{\EEC_1(z;\zeta)}{\EEC_0(z)}
  =\zetaFactor{}\;\frac{1}{Q}\,
  \Big[\frac14\,\OmegaR{1}+\R_1^{(1)}\sqrt{1-z}\,\Big],
  \qquad
  \R_1^{(1)}=\frac{\alpha_sC_F}{2\pi}\,A_1\,Q\,.
  \label{eq:OPE_n1}
\end{align}

The first term is the nonperturbative contribution $S_{1,\rm NP}(\zeta)$ of Eq.~\eqref{eq:soft-NP-normalization}, and the second is the perturbative contribution, with a coefficient $\R_1^{(1)}$ that is independent of $z$. Each coefficient is given at leading order. We have dropped terms of second order in $\LQCD$, as well as terms of order $\alpha_s\LQCD/Q$ from the jet-function corrections to $\EEC_1$ and $\EEC_0$. These jet-function corrections have the same $z$ dependence as the $\OmegaR{1}$ term, so they only shift the extracted value of $\OmegaR{1}$ at relative order $\alpha_s$. Similarly, the nonperturbative function and the $b^*$ prescription generate the constant $B_n$ in the fits of Fig.~\ref{fig:RatioNoLog}. In $\mathcal I_1/\mathcal I_0$, this constant enters Eq.~\eqref{eq:OPE_n1} multiplied by $\alpha_s$ and independent of $z$, so it also shifts the extracted value of $\OmegaR{1}$ only at relative order $\alpha_s$ which can be dropped.

For $n=2$, the three terms of Eq.~\eqref{eq:EECn-scaling} give
\begin{align}
  \frac{\EEC_2(z;\zeta_1,\zeta_2)}{\EEC_0(z)}
  ={}&\zetaFactor{1}\zetaFactor{2}\;\frac{1}{Q^2}
  \nonumber\\
  &\times\Big[\frac{1}{16}\,\OmegaR{2}(\Delta y)
  +\frac12\,\Omega_1'(\Delta y)\,\R_1^{(2)}(\Delta y)\,\sqrt{1-z}
  +\R_2^{(2)}(\Delta y)\,(1-z)\Big].
  \label{eq:OPE_n2}
\end{align}
The first term is the purely nonperturbative contribution $S_{2,\rm NP}(\zeta_1,\zeta_2)$ of Eq.~\eqref{eq:soft-NP-normalization}. The second, mixed term arises when one detector is placed on perturbative radiation and the other on nonperturbative hadrons. A perturbative gluon acts as an additional color source, so the nonperturbative matrix element in this term, which we denote by $\Omega_1'=\mathcal O(\LQCD)$, is in general not $\OmegaR{1}$. It enters only in the product $\Omega_1'\R_1^{(2)}$, so the factor $\frac12$ is a convention. The third term is the purely perturbative contribution. In $\R_k^{(n)}$\kla{,} the superscript gives the number of detectors and the subscript the number that register perturbative radiation, so $\R_k^{(n)}$ begins at $\mathcal O(\alpha_s^k)$. The boost invariance of the dipole implies that all three coefficients depend on $\zeta_1$ and $\zeta_2$ only through the rapidity difference $\Delta y$ of Eq.~\eqref{eq:delta-y}; this dependence is determined from Monte Carlo in Sec.~\ref{sec:PythiaComparison}. As for $n=1$, each coefficient is given at leading order. The jet-function corrections have the $z$ dependence of one of the three terms and are suppressed by $\alpha_s$ relative to it, as discussed below Eq.~\eqref{eq:EECn-scaling}, and the same holds for those from the denominator.

Since the perturbative gluon in the mixed term is itself a source of nonperturbative radiation, this term can also contain logarithms of $Q\sqrt{1-z}/\LQCD$, which are not captured by Eq.~\eqref{eq:naiveRatioI}. We do not have a theoretical description of these logarithms, and in Sec.~\ref{sec:PythiaComparison} we find that the predicted power-law dependence on $z$ describes the Monte Carlo well, so any such logarithms are small in the range considered.

The different powers of $1-z$ in Eqs.~\eqref{eq:OPE_n1} and~\eqref{eq:OPE_n2} allow the terms to be separated by combining the ratios at several values of $z$. For $n=1$, define
\begin{align}
  \mathcal O_1(z;\zeta)\equiv\frac{\EEC_1(z;\zeta)}{\sqrt{1-z}\;\EEC_0(z)}
  =\zetaFactor{}\;\frac{1}{Q}\,\bigg[\frac{\OmegaR{1}}{4\sqrt{1-z}}+\R_1^{(1)}\bigg].
  \label{eq:O11}
\end{align}
The perturbative term is now independent of $z$ and cancels in the difference
\begin{align}
  \mathcal O_1^{[1]}(\{z_i\};\zeta)\equiv\mathcal O_1(z_1;\zeta)-\mathcal O_1(z_0;\zeta)
  =\frac14\,\zetaFactor{}\,\frac{\OmegaR{1}}{Q}
  \bigg(\frac{1}{\sqrt{1-z_1}}-\frac{1}{\sqrt{1-z_0}}\bigg).
  \label{eq:O11_diff}
\end{align}
Here $\{z_i\}=\{z_1,z_0\}$ denotes the set of values of $z$ entering the combination, and we use the same notation below. Computing $\mathcal O_1^{[1]}$ from Monte Carlo or data and fitting its dependence on $z_1$ at fixed $z_0$ and $\zeta$ enables a determination of $\OmegaR{1}$.

For $n=2$, the nonperturbative term has to be separated from both the mixed and the perturbative terms. Define
\begin{align}
  \mathcal O_2(z;\zeta_1,\zeta_2)\equiv\frac{\EEC_2(z;\zeta_1,\zeta_2)}{(1-z)\,\EEC_0(z)}.
  \label{eq:O12_def}
\end{align}
The perturbative term is independent of $z$ and cancels in the difference of $\mathcal O_2$ at two values of $z$. Dividing this difference by the corresponding difference of $1/\sqrt{1-z}$ gives
\begin{align}
  \mathcal O_2^{[1]}(\{z_i\};\zeta_1,\zeta_2)
  &\equiv\Big[\mathcal O_2(z_1;\zeta_1,\zeta_2)-\mathcal O_2(z_2;\zeta_1,\zeta_2)\Big]
  \bigg(\frac{1}{\sqrt{1-z_1}}-\frac{1}{\sqrt{1-z_2}}\bigg)^{-1}
  \nonumber\\
  &=\zetaFactor{1}\zetaFactor{2}\;\frac{1}{Q^2}
  \nonumber\\
  &\quad\times\bigg[ \frac{1}{16}\,\OmegaR{2}(\Delta y)\bigg(\frac{1}{\sqrt{1-z_1}}+\frac{1}{\sqrt{1-z_2}}\bigg)
  +\frac12\,\Omega_1'(\Delta y)\,\R_1^{(2)}(\Delta y)\bigg],
  \label{eq:O22_def}
\end{align}
in which the mixed term is independent of $z$. It cancels in a second difference,
\begin{align}
  \mathcal O_2^{[2]}(\{z_i\};\zeta_1,\zeta_2)
  &\equiv\mathcal O_2^{[1]}(\{z_1,z_2\};\zeta_1,\zeta_2)-\mathcal O_2^{[1]}(\{z_3,z_4\};\zeta_1,\zeta_2)
  \nonumber\\
  &= \frac{1}{16} \,\zetaFactor{1}\zetaFactor{2}\,\frac{\OmegaR{2}(\Delta y)}{Q^2}
  \nonumber\\
  &\quad\times\bigg(\frac{1}{\sqrt{1-z_1}}+\frac{1}{\sqrt{1-z_2}}
   -\frac{1}{\sqrt{1-z_3}}-\frac{1}{\sqrt{1-z_4}}\bigg),
  \label{eq:Om2_extraction}
\end{align}
which can be used to determine $\OmegaR{2}(\Delta y)$.

Although neither the universality nor an operator definition of the mixed terms is known, they can be isolated in the same way, starting from the ratio itself, $\EEC_2/\EEC_0=(1-z)\,\mathcal O_2$. With 
\begin{align}
  \mathcal O_{1'}^{[1]}(\{z_i\};\zeta_1,\zeta_2)
  \equiv\frac{(1-z_1)\,\mathcal O_2(z_1;\zeta_1,\zeta_2)-(1-z_0)\,\mathcal O_2(z_0;\zeta_1,\zeta_2)}{z_1-z_0},
  \label{eq:O1prime_def}
\end{align}
the nonperturbative term cancels in $\mathcal O_{1'}^{[1]}$, giving
\begin{align}
  \mathcal O_{1'}^{[1]}(\{z_i\};\zeta_1,\zeta_2)
  ={}&-\zetaFactor{1}\zetaFactor{2}\;\frac{1}{Q^2}
  \nonumber\\
  &\times\bigg[\frac{\Omega_1'(\Delta y)\,\R_1^{(2)}(\Delta y)}{2\big(\sqrt{1-z_0}+\sqrt{1-z_1}\big)}+\R_2^{(2)}(\Delta y)\bigg],
  \label{eq:O1prime1}
\end{align}
in which the perturbative term is independent of $z$. A second difference removes this too,
\begin{align}
  \mathcal O_{1'}^{[2]}(\{z_i\};\zeta_1,\zeta_2)
  &\equiv\mathcal O_{1'}^{[1]}(\{z_1,z_0\};\zeta_1,\zeta_2)-\mathcal O_{1'}^{[1]}(\{z_3,z_2\};\zeta_1,\zeta_2)
  \nonumber\\
  &=\frac12\,\zetaFactor{1}\zetaFactor{2}\,\frac{\Omega_1'(\Delta y)\,\R_1^{(2)}(\Delta y)}{Q^2}
  \nonumber\\
  &\quad\times\bigg(\frac{1}{\sqrt{1-z_2}+\sqrt{1-z_3}}-\frac{1}{\sqrt{1-z_0}+\sqrt{1-z_1}}\bigg)
  \,.
  \label{eq:Omega1PrimeExtraction}
\end{align}
This observable enables us to determine the product $\Omega_1'\R_1^{(2)}$ as a function of $\Delta y$.

In summary, the differences of ratios $\mathcal O_1^{[1]}$ and $\mathcal O_2^{[2]}$ in Eqs.~\eqref{eq:O11_diff} and~\eqref{eq:Om2_extraction} determine the universal nonperturbative correlations $\OmegaR{1}$ and $\OmegaR{2}(\Delta y)$. Similarly, $\mathcal O_{1'}^{[2]}$ in Eq.~\eqref{eq:Omega1PrimeExtraction} determines the mixed term $\Omega_1'(\Delta y)\,\R_1^{(2)}(\Delta y)$, although its universality is not known.

\section{Monte Carlo Extraction of Nonperturbative Energy Correlations}
\label{sec:PythiaComparison}

We now illustrate how the universal nonperturbative energy correlations $\Omega_n$ in the dipole defect background are extracted from the pair-anchored energy correlators, using parton-shower simulations of $e^+e^-\to\mathrm{hadrons}$ at $Q=100\,\mathrm{GeV}$. We compare \textsc{Pythia\,8}~\cite{Sjostrand:2014zea} and \textsc{Herwig}~\cite{Bahr:2008pv,Bellm:2015jjp}, carrying out every extraction in both. First, we compute $\EEC_n$ from the parton shower using the algorithm described in Sec.~\ref{subsec:defnObs}. For both generators, $\EEC_2$, $\EEC_1$ and $\EEC_0$ were computed from $7 \times 10^8$, $10^8$, and $10^7$ events, respectively. Then, we construct ratios $\EEC_n / \EEC_0$ for $n = 1$, $2$ and take successive differences to form the ${\cal O}_k^{[m]}$ observables discussed in Sec.~\ref{sec:OPE}. These allow us to perform fits to extract the desired matrix elements. This procedure is used to extract $\OmegaR{1}$ and $\OmegaR{2}(\Delta y)$, along with the mixed and perturbative terms that accompany them. We are also able to extract the unweighted $\Omega_1(r)$ and the azimuthal dependence of $\OmegaR{2}(\Delta y, \Delta \phi)$.  The decays $\pi^0 \to \gamma \gamma$ and $Z \to$ leptons and neutrinos were turned off; additionally, with smaller effects, $\eta' \to \gamma \gamma$ was turned off and particles with a lifetime $\tau > 10^{-16}s$ were treated as stable.  Initial state photon radiation was also turned off, and Appendix \ref{appen:ISR} addresses the impact of such corrections. The same analysis is repeated for adjoint color sources using Higgs decays, $h\to gg$, in Appendix~\ref{appen:hgg}, and for detectors with different energy weights in Appendix~\ref{appen:higher-weight}. 
\begin{figure}[t]
    \centering
    \begin{subfigure}{0.49\textwidth}
        \centering
        \includegraphics[width=\linewidth]{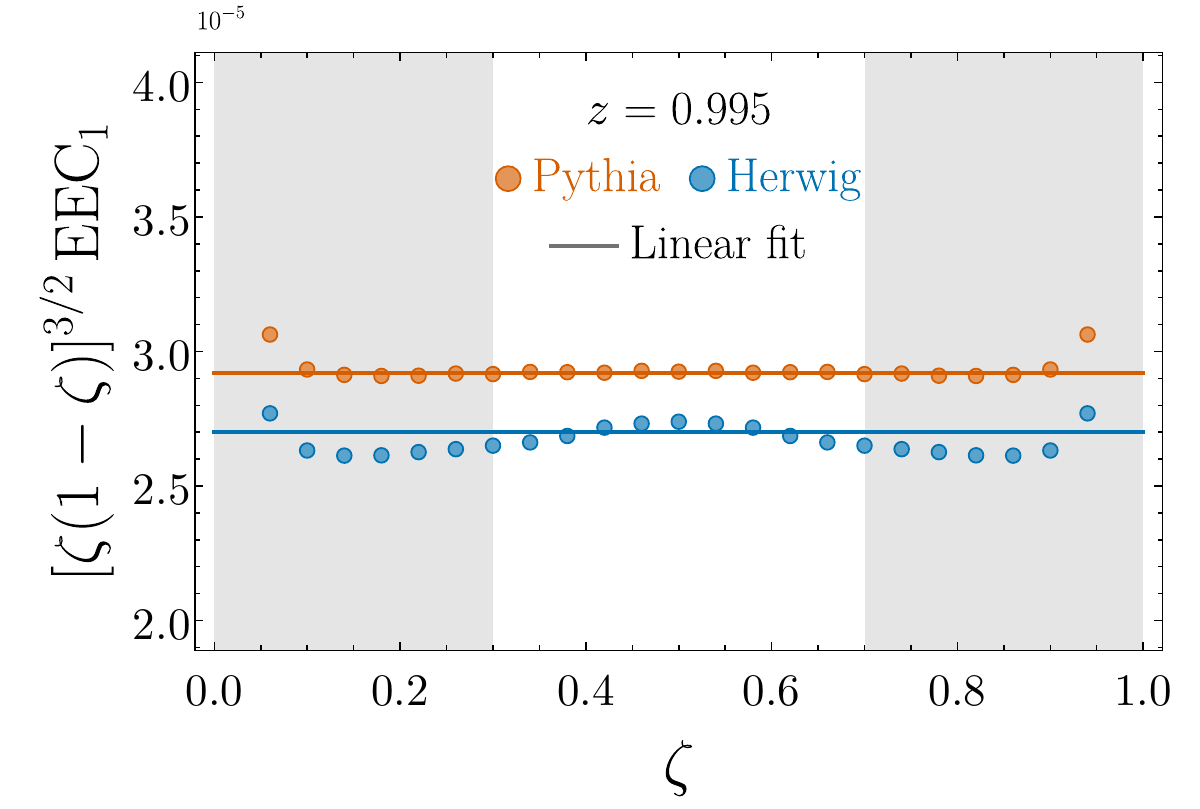}
        \caption{$\EEC_1(z;\zeta)$}
        \label{fig:EEC1}
    \end{subfigure}
    \hfill
    \begin{subfigure}{0.49\textwidth}
        \centering
        \includegraphics[width=\linewidth]{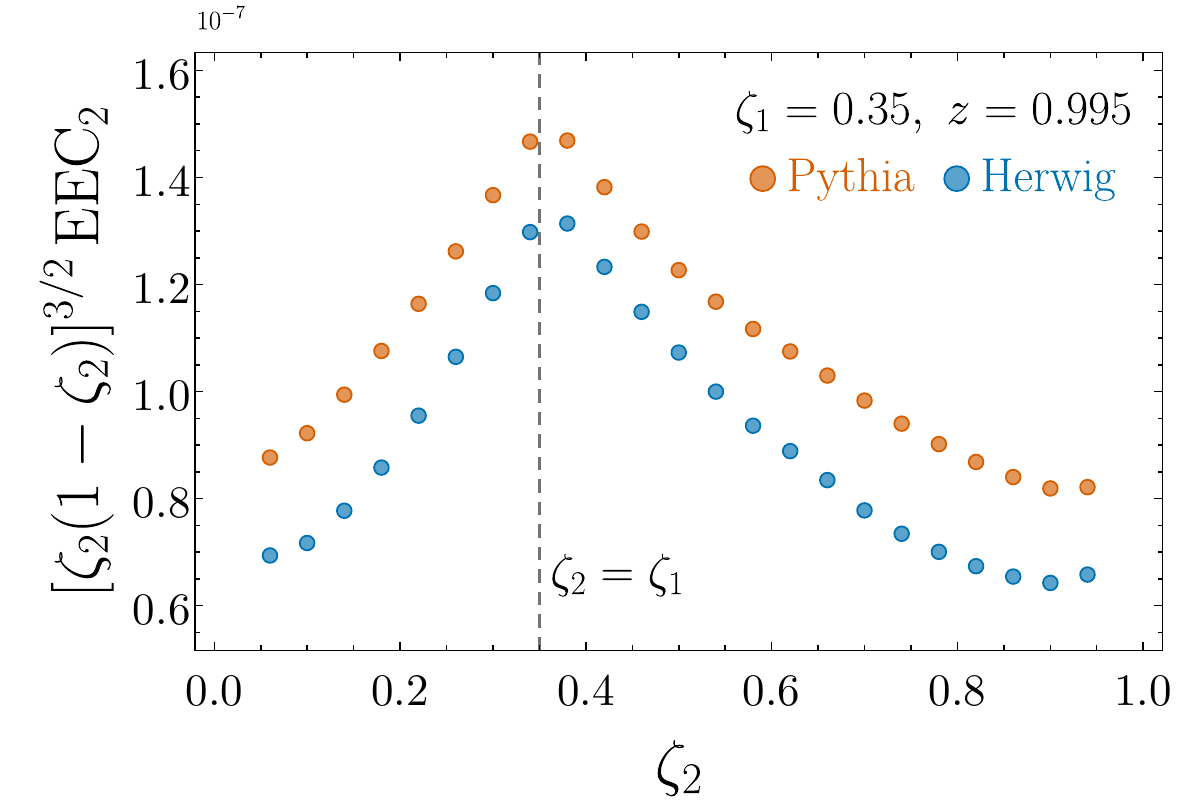}
        \caption{$\EEC_2(z;\zeta_1,\zeta_2)$}
        \label{fig:EEC2}
    \end{subfigure}
    \caption{Pair-anchored energy correlators in \textsc{Pythia} and \textsc{Herwig} for $e^+e^-$ annihilation at $z=0.995$, rescaled to remove the Jacobian of Eq.~\eqref{eq:single-detector-jacobian}. (a) $[\zeta(1-\zeta)]^{3/2}\,\EEC_1(z;\zeta)$, with a horizontal line fit. (b) $[\zeta_2(1-\zeta_2)]^{3/2}\,\EEC_2(z;\zeta_1,\zeta_2)$ at fixed $\zeta_1$.}
    \label{fig:EECs}
\end{figure}

For one additional detector, $[\zeta(1-\zeta)]^{3/2}\,\EEC_1(z;\zeta)$ is predicted to be flat in $\zeta$  as shown in Eq.~\eqref{eq:EEC1-NP}.
This prediction is only valid away from the endpoints $\zeta\to0$ and $\zeta\to1$, where the detector approaches an anchor and the factorization of Sec.~\ref{subsec:b2bfact} does not apply because the detector then overlaps with the jets and no longer measures only soft radiation.
Figure~\ref{fig:EECs}(a) shows that this prediction holds for $\EEC_1(z;\zeta)$  at $z=0.995$ in both  \Pythia and \Herwig, 
and similar results are found for other values of $z\sim 1$.
To conservatively avoid the endpoint regions we restrict to $\zeta \in [0.3, 0.7]$ in the following analysis. 

We can test for the nontrivial dependence on $\Delta y$ for  $\EEC_2$ that goes beyond the naive prefactor $[\zeta_i(1-\zeta_i)]^{-3/2}$ dependence by fixing $\zeta_1$ and looking at the $\zeta_2$ dependence. 
Here $[\zeta_2(1-\zeta_2)]^{3/2}\,\EEC_2(z;\zeta_1,\zeta_2)$ at fixed $\zeta_1$ should retain a dependence on $\zeta_2$ via $\Delta y$, see Eq.~\eqref{eq:delta-y}. 
In Fig.~\ref{fig:EECs}(b) we see that this is indeed the case, with both   \Pythia and \Herwig predicting distributions that peak at $\Delta y =0$ where $\zeta_1=\zeta_2$.  Below we will test this dependence on $\Delta y$ in more detail.

\subsection{Extracting the one-point correlation $\Omega_1$}
\label{subsec:getOm1}

\begin{figure}[t]
    \centering
    \begin{subfigure}{0.49\textwidth}
        \centering
        \includegraphics[width=\linewidth]{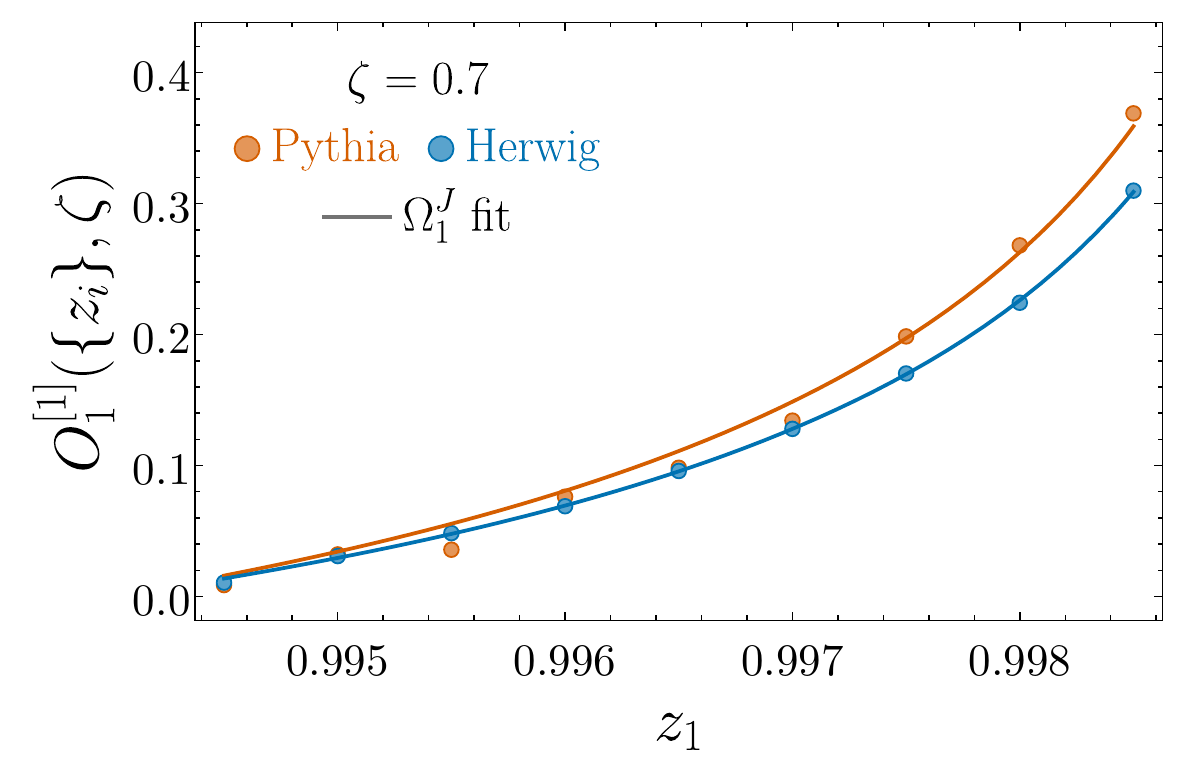}
        \caption{Fit at $\zeta=0.7$}
        \label{fig:zfitO11}
    \end{subfigure}
    \hfill
    \begin{subfigure}{0.49\textwidth}
        \centering
        \includegraphics[width=\linewidth]{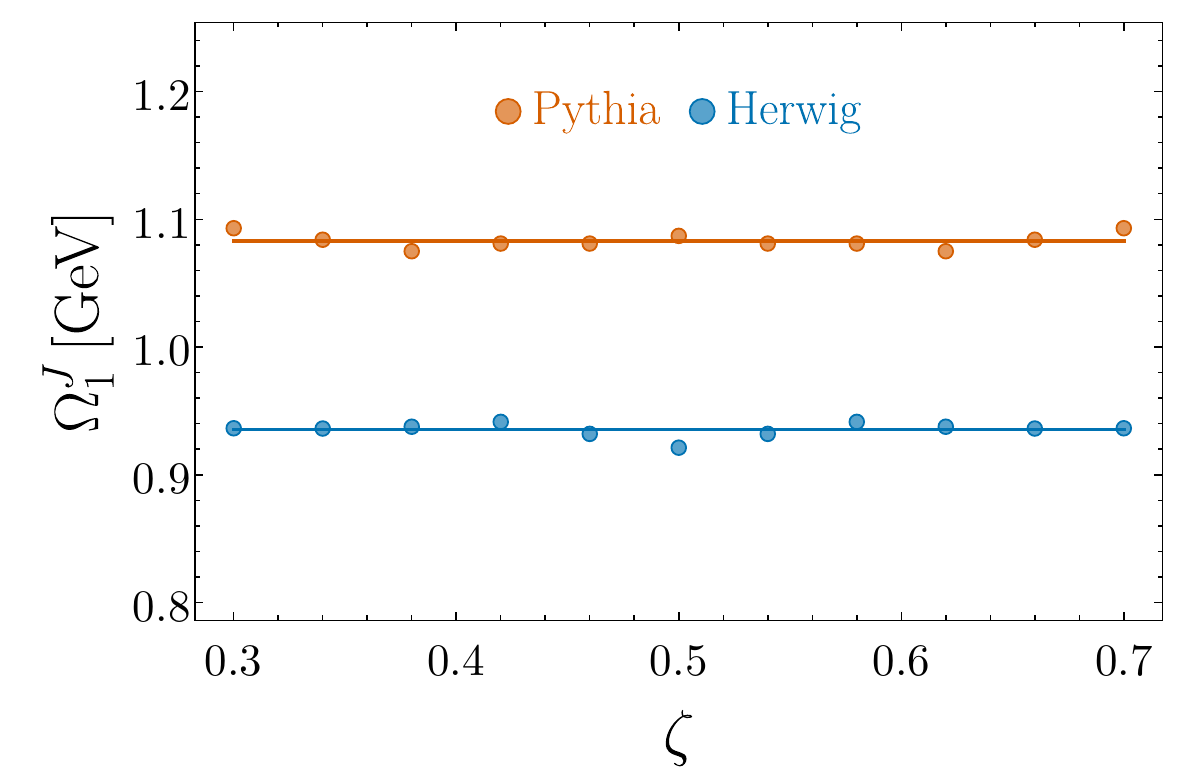}
        \caption{$\OmegaR{1}$ as a function of $\zeta$}
        \label{fig:Omega1Extraction}
    \end{subfigure}
    \caption{
(a) $\mathcal O_1^{[1]}(\{z_i\};\zeta)$ at $\zeta=0.7$ and $z_0=0.993$ as a function of $z_1$, with fits utilizing the predicted $z_1$ dependence of  Eq.~\eqref{eq:O11_diff} where the only free parameter is the norm proportional to $\OmegaR{1}$. (b) Fit results for $\OmegaR{1}$ for different input values of $\zeta$. The observed independence of the choice of $\zeta$ follows from boost invariance of the $\OmegaR{1}$ matrix element.}
    \label{fig:Omega1Plots}
\end{figure}

In this section we present the extraction of $\OmegaR{1}= \int dr \, \Omega_1(r)$ as well as $\Omega_1(r)$ and its moments. First we implement the procedure of Sec.~\ref{sec:OPE} to extract $\OmegaR{1}$. We begin by checking that $\mathcal O_1^{[1]}$ obeys the $z$ dependence predicted by Eq.~\eqref{eq:O11_diff}. In Fig.~\ref{fig:zfitO11} we compute this quantity as a function of $z_1$ at $\zeta=0.7$ while fixing $z_0=0.993$ in both \Pythia and \Herwig. As shown by the solid line fits, both results follow the predicted $z_1$ dependence in Eq.~\eqref{eq:O11_diff}, validating the expansion Eq. \eqref{eq:OPE_n1}. 
The overall coefficient in these fits gives $\Omega_1^J$.
Repeating this fit extraction of $\Omega_1^J$ for different values of $\zeta$ gives Fig.~\ref{fig:Omega1Extraction}. While the results for this matrix element differ in \Pythia and \Herwig, 
\begin{align}
  \OmegaR{1}=1.08\,\mathrm{GeV}\quad(\textsc{Pythia}),\qquad
  \OmegaR{1}=0.94\,\mathrm{GeV}\quad(\textsc{Herwig}) \,,
  \label{eq:Omega1-values}
\end{align}
both extracted values are independent of $\zeta$, as expected from the boost invariance of the associated matrix elements. Note that this analysis is not sensitive to corrections with the same dependence on $z$ and $\zeta$ as the $\OmegaR{1}$ term. Examples are the jet-function corrections to $\EEC_1$ and $\EEC_0$ noted below Eq.~\eqref{eq:OPE_n1}, which are suppressed by a factor of $\alpha_s$. The values in Eq.~\eqref{eq:Omega1-values} therefore equal $\OmegaR{1}$ only up to corrections of this order, which are perturbatively small. 

The numbers in Eq.~\eqref{eq:Omega1-values} can be compared with extractions of $\Omega_1$ from fits to $e^+e^-$ data in the literature. One must be careful that such values are observable dependent (within universality classes determined by hadron mass effects) and scheme dependent (results are most commonly quoted in the $\overline{\rm MS}$ or R-gap scheme, denoted $\bar\Omega_1$ and $\Omega_1(R_0)$ respectively, with $R_0=2\,{\rm GeV}$), so that only the rough magnitude should be compared to our Monte Carlo based results. 
From thrust fits Ref.~\cite{Abbate:2010xh} obtained (in pure QCD) $\bar\Omega_1^{\tau/2}=0.25\pm 0.07\,{\rm GeV}$ and $\Omega_1^{\tau/2}(R_0)=0.33\pm 0.05\,{\rm GeV}$, with consistent results also obtained from fits to the C-parameter~\cite{Hoang:2015hka}.  A fit to thrust focusing solely on the dijet region gave $\Omega_1^{\tau/2}(R_0)=0.31\pm 0.05\,{\rm GeV}$~\cite{Benitez:2024nav}.  A fit to the Heavy Jet Mass distribution gave $\Omega_1^{\rho}(R_0)=\Omega_1^J(R_0)=0.61\pm 0.08\,{\rm GeV}$.
In general we see that the $\Omega_1$ values extracted from Monte Carlo are larger than those determined by fits, though it should be cautioned that Monte Carlo relies on less accurate perturbative input, and corresponds to a different scheme.
  
\begin{table}[t]
\centering
\begin{tabular}{c c c c c}
\hline
 & \multicolumn{2}{c}{\textsc{Pythia}} & \multicolumn{2}{c}{\textsc{Herwig}} \\
$\ell$ & binned $\Omega_1(r)$ & weight $r^\ell$ & binned $\Omega_1(r)$ & weight $r^\ell$ \\
\hline
1 & 0.758 & 0.776 & 0.714 & 0.690 \\
2 & 0.604 & 0.622 & 0.574 & 0.556 \\
3 & 0.508 & 0.526 & 0.482 & 0.468 \\
4 & 0.440 & 0.460 & 0.416 & 0.404 \\
5 & 0.392 & 0.410 & 0.366 & 0.354 \\
\hline
\end{tabular}
\caption{Moments $\int_0^1dr\,r^\ell\,\Omega_1(r)$ in GeV from \textsc{Pythia} and \textsc{Herwig}. The columns labeled ``binned $\Omega_1(r)$'' are computed from $\Omega_1(r)$ extracted with Eq.~\eqref{eq:EECr_binning} at bin width $\delta r=0.1$. The columns labeled ``weight $r^\ell$'' are extracted directly with $g(r)=r^\ell$ in Eq.~\eqref{eq:EECr_weighting}.}
\label{tab:moments}
\end{table}

The extraction above integrates over the transverse velocity $r$ and detector azimuth $\phi$ of the hadrons. Resolving $r$ in the additional detector, as in Eq.~\eqref{eq:EECb2bn_def_full}, gives access to the full one-point function $\Omega_1(r)$. Since $\Omega_1$ does not depend on the detector azimuth, Eq.~\eqref{eq:Omega1_r}, we still integrate over it,
\begin{align}
\EEC_1(z;\zeta,r)=\int_0^{2\pi}d\phi\;\EEC_1(z;\zeta,r,\phi),
  \label{eq:EECr_binning}
\end{align}
and apply the procedure of Sec.~\ref{sec:OPE} in each bin of $r$. This replaces $\OmegaR{1}$ in Eq.~\eqref{eq:O11_diff} by $\Omega_1(r)$ averaged over the bin. Alternatively, weighting each  additional detector by a function $g(r)$,
\begin{align}
  \EEC_1^{[g]}(z;\zeta)=\int_0^1dr\,g(r)\,\EEC_1(z;\zeta,r),
  \label{eq:EECr_weighting}
\end{align}
replaces $\OmegaR{1}$ by the projection $\Omega_1^{[g]}=\int_0^1dr\,g(r)\,\Omega_1(r)$ of Eq.~\eqref{eq:omega1ge}. With $g(r)=r^\ell$ this gives the moments of $\Omega_1(r)$ directly, without binning in $r$. For $\ell=0$ this is the extraction of $\OmegaR{1}$ above, and for $\ell=1$ it gives the $E$-scheme parameter $\Omega_1^E$ of Eq.~\eqref{eq:EECnonpert}.

We can check for consistency between the weighted correlators, which yield a moment of $\Omega_1(r)$ per fit, and the differential, single-fit, extraction of $\Omega_1(r)$.  Table~\ref{tab:moments} compares the two determinations for $\ell=1,\ldots,5$. In both generators they agree to within 5\%, which validates the bin-by-bin extraction of $\Omega_1(r)$. This function is the most general nonperturbative energy one-point correlation in the dipole defect background, since the symmetries of the dipole fix its dependence on $y$ and $\phi$, Eq.~\eqref{eq:Omega1_r}. Every projection $\Omega_1^{[g]}$ follows from it, including the $\Omega_1^{[g_e]}$ that enters each event shape through Eq.~\eqref{eq:Om1e}. The first moment, $\Omega_1^E$, is smaller than $\OmegaR{1}$ in Eq.~\eqref{eq:Omega1-values} by about 
25--30\% in both generators. 
This is broadly consistent with hadron mass universality classes involving $r$ suppressed weights giving smaller values for their corresponding $\Omega_1$s.

\begin{figure}[t]
    \centering
    \includegraphics[width=0.55\linewidth]{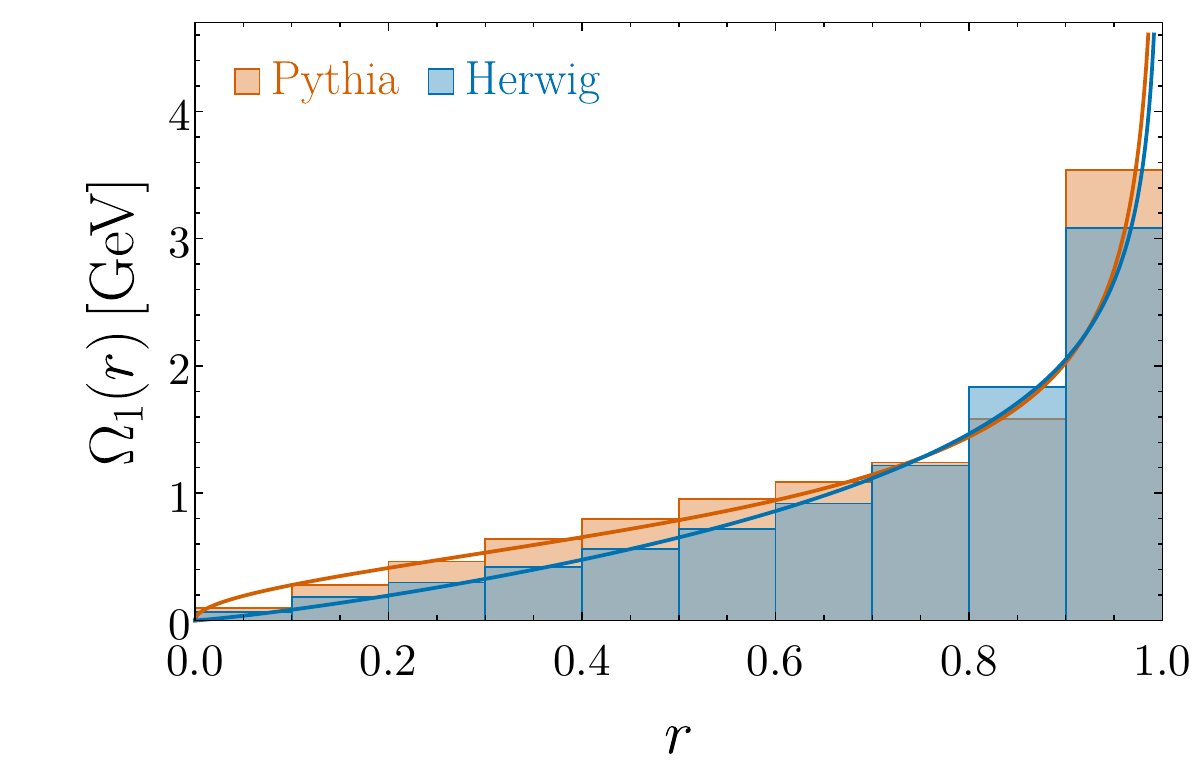}
    \caption{The function $\Omega_1(r)$ in \textsc{Pythia} and \textsc{Herwig}, extracted with Eq.~\eqref{eq:EECr_binning} for bin width $\delta r=0.1$. The curves are fits to a power law: 
$\Omega_1(r)= 0.84\, r^{0.50}\,(1-r)^{-0.41} \,{\rm GeV}$ for \textsc{Pythia} and $\Omega_1(r) = 1.20\, r^{1.17}\,(1-r)^{-0.29}\,{\rm GeV}$ for \textsc{Herwig}.}
    \label{fig:Omega1r}
\end{figure}

Figure~\ref{fig:Omega1r} shows $\Omega_1(r)$ extracted in bins of width $\delta r=0.1$. In both generators it rises steeply as $r\to1$, so hadrons with $p_T\gg m$ carry a large share of the transverse energy, and \Pythia assigns a bit more weight than \Herwig to intermediate values of $r$. The curves are power laws fitted to the bins. They summarize the shape in each generator, though the functional form has no physical motivation.

When $p_T\gg 1\,{\rm GeV}$ the associated radiation lies in the perturbative region, and such contributions arise in the $r\to 1$ region. Thus for $r$ values too close to $1$ we expect that our method of separating the perturbative and nonperturbative contributions will break down, with terms we are treating as subleading becoming important. This can be tested in our analysis through dependence on the bin size $\delta r$. For $\delta r\sim 0.1$, including values as low as $\delta r=0.05$, we find that our analysis is stable and the results are similar to what is shown. However, for $\delta r < 0.03$ we find that the extracted form for $\Omega_1(r)$ becomes unstable in the $r\to 1$ region, exhibiting oscillating positive and negative behavior as the bin size is decreased.

\subsection{Extracting the two-point correlation $\Omega_2$}
\label{subsec:getOm2}

\begin{figure}[t]
    \centering
    \begin{subfigure}{0.49\textwidth}
        \centering
        \includegraphics[width=\linewidth]{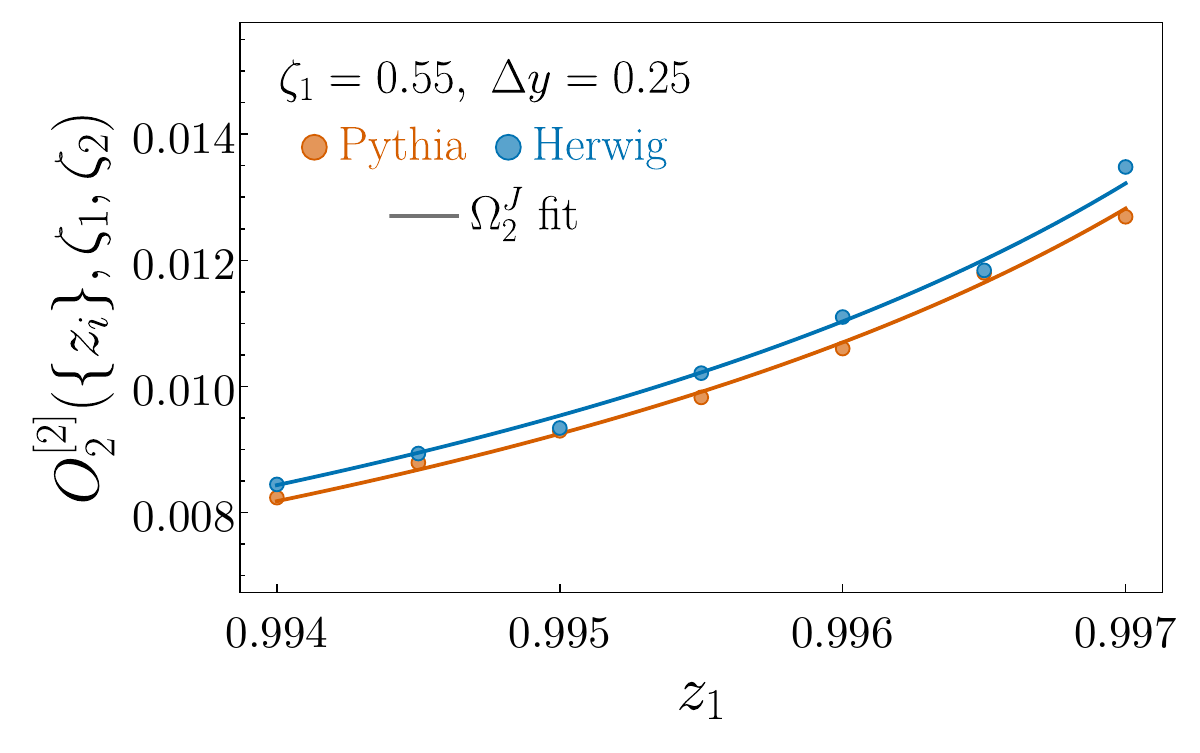}
        \caption{Fit of $\mathcal O_2^{[2]}$}
        \label{fig:zFitO21}
    \end{subfigure}
    \hfill
    \begin{subfigure}{0.49\textwidth}
        \centering
        \includegraphics[width=\linewidth]{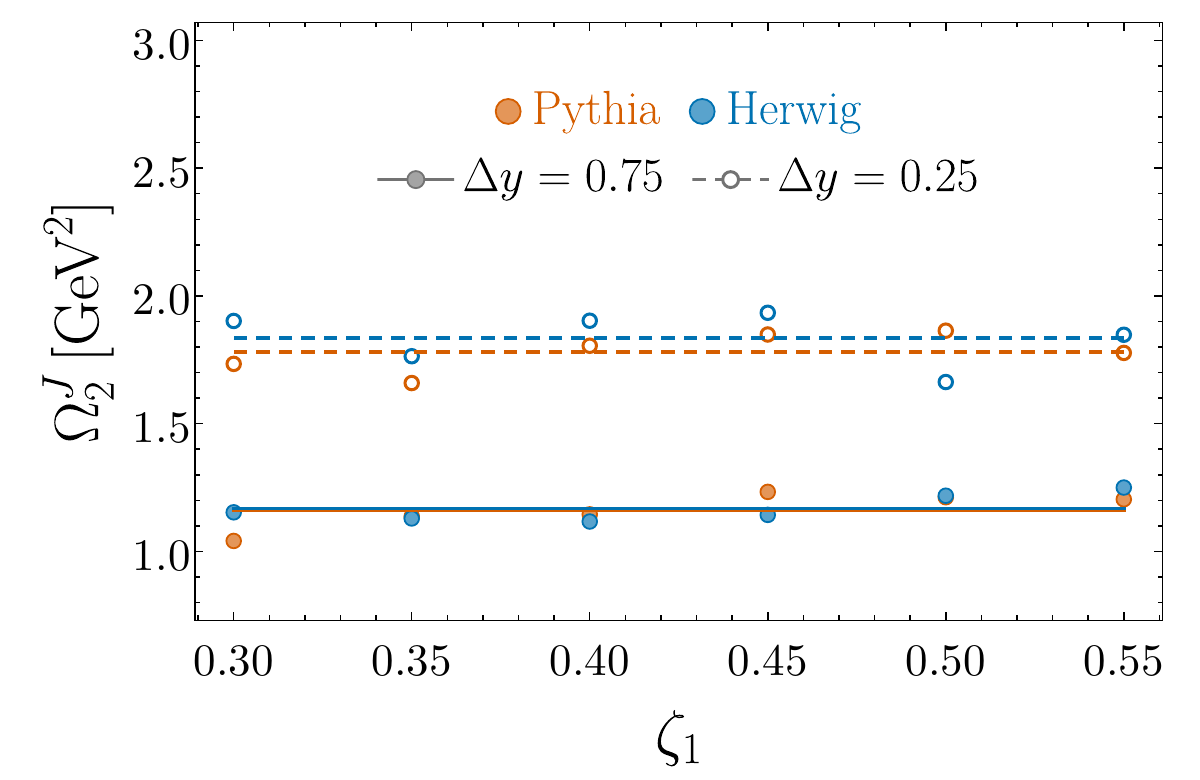}
        \caption{$\OmegaR{2}$ at fixed $\Delta y$}
        \label{fig:Omega2Extraction}
    \end{subfigure}
    \caption{Extraction of $\OmegaR{2}$ in \textsc{Pythia} and \textsc{Herwig}. (a) $\mathcal O_2^{[2]}(\{z_i\};\zeta_1,\zeta_2)$ as a function of $z_1$ at $\zeta_1=0.55$ and $\Delta y=0.25$, for $z_2=0.9985$, $z_3=0.9935$ and $z_4=0.9965$, with the fit to the $z_1$ dependence predicted by Eq.~\eqref{eq:Om2_extraction}, where $\OmegaR{2}(\Delta y)$ fixes the normalization. (b) Fit results for $\OmegaR{2}(\Delta y)$ as a function of $\zeta_1$ at fixed $\Delta y=0.25$ and $\Delta y=0.75$. 
    For fixed $\Delta y$, the lack of dependence on $\zeta_1$  is predicted by boost invariance. }
    \label{fig:Omega2Figs}
\end{figure}

\begin{figure}[t]
    \centering
    \begin{subfigure}{0.49\textwidth}
        \centering
        \includegraphics[width=\linewidth]{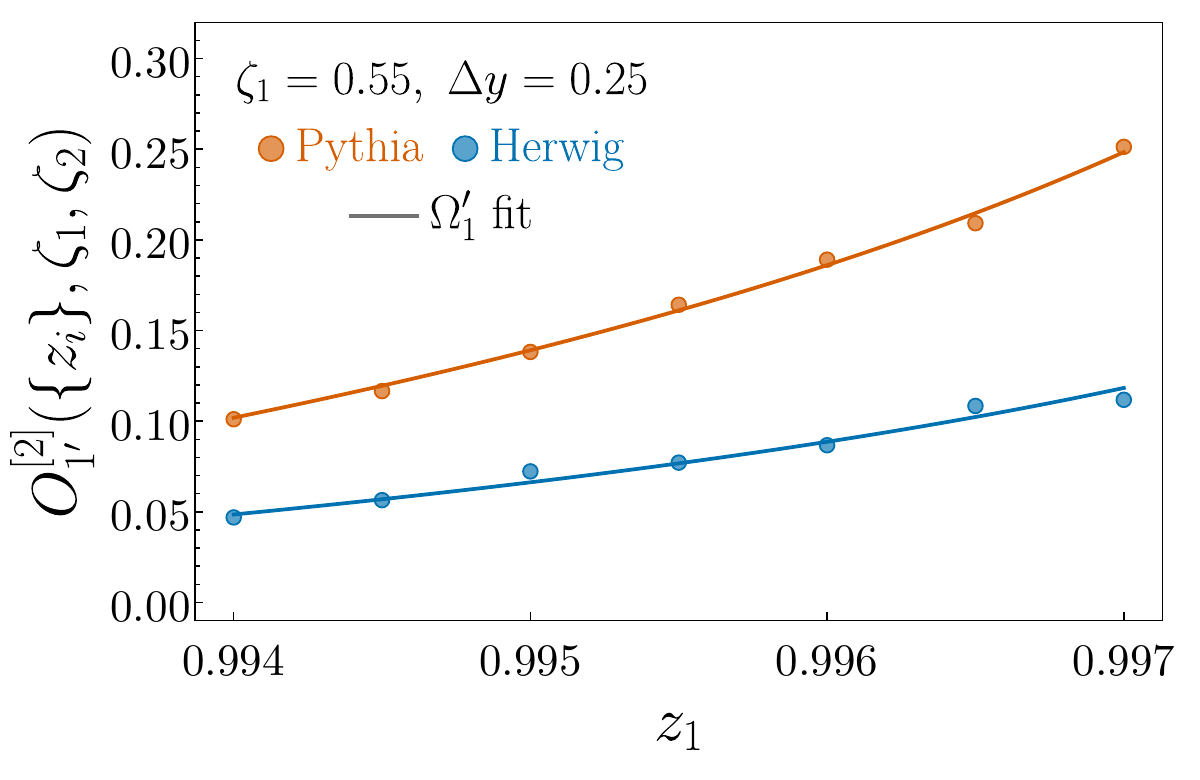}
        \caption{Fit of $\mathcal O_{1'}^{[2]}$}
        \label{fig:Omega1PrimeScan}
    \end{subfigure}
    \hfill
    \begin{subfigure}{0.49\textwidth}
        \centering
        \includegraphics[width=\linewidth]{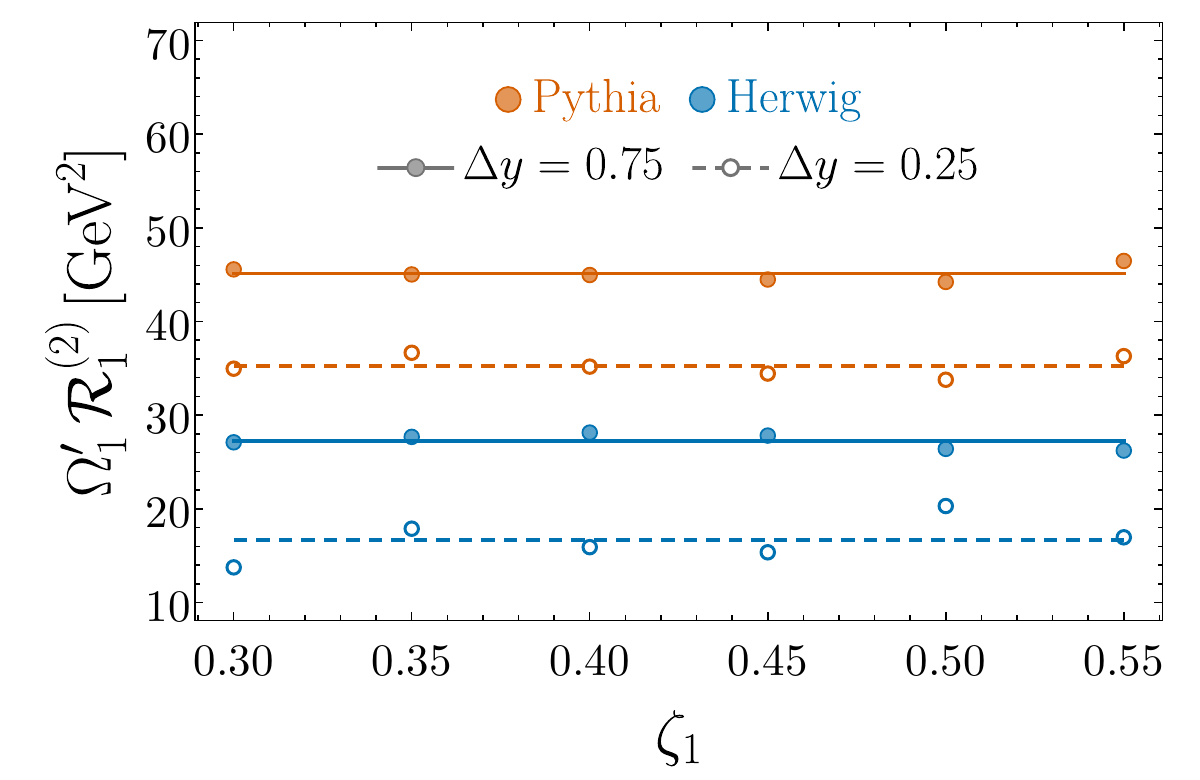}
        \caption{$\Omega_1'\,\R_1^{(2)}$ at fixed $\Delta y$}
        \label{fig:Omega1PrimeExtraction}
    \end{subfigure}
    \caption{Extraction of the mixed term $\Omega_1'\,\R_1^{(2)}$ in \textsc{Pythia} and \textsc{Herwig}. (a) $\mathcal O_{1'}^{[2]}(\{z_i\};\zeta_1,\zeta_2)$ as a function of $z_1$ at $\zeta_1=0.55$ and $\Delta y=0.25$, with the fit to the $z_1$ dependence predicted by Eq.~\eqref{eq:Omega1PrimeExtraction}. (b) The fitted $\Omega_1'\,\R_1^{(2)}$ as a function of $\zeta_1$ at fixed $\Delta y=0.25$ and $\Delta y=0.75$, which demonstrates the boost invariance of this term.
    }
    \label{fig:Omega1PrimeFigs}
\end{figure}

With two additional detectors, the procedure of Sec.~\ref{sec:OPE} can be used to separate the two-point correlation $\OmegaR{2}(\Delta y)$ from the mixed term $\Omega_1'\R_1^{(2)}$ and the perturbative term $\R_2^{(2)}$ of Eq.~\eqref{eq:OPE_n2}. We extract each as a function of $\Delta y$ and then resolve the azimuthal dependence of the two-point correlation, $\OmegaR{2}(\Delta y,\Delta\phi)$. 
We start by considering events integrated over $\Delta \phi$.
Figure~\ref{fig:zFitO21} shows $\mathcal O_2^{[2]}(\{z_i\};\zeta_1,\zeta_2)$ of Eq.~\eqref{eq:Om2_extraction} as a function of $z_1$, with the other three values in $\{z_i\}=\{z_1,z_2,z_3,z_4\}$ fixed at $z_2=0.9985$, $z_3=0.9935$ and $z_4=0.9965$. Both generators follow the $z_1$ dependence predicted by Eq.~\eqref{eq:Om2_extraction}, and the normalization of the fit determines $\OmegaR{2}(\Delta y)$. Repeating the fit for different $\zeta_1$ at fixed $\Delta y$ gives Fig.~\ref{fig:Omega2Extraction}, for $\Delta y=0.25$ and $\Delta y=0.75$. In both generators the fitted $\OmegaR{2}(\Delta y)$ is independent of $\zeta_1$, as expected from the boost invariance of the two-point correlation, Eq.~\eqref{eq:Omega2_symmetry}. We also observe that the value is larger at the smaller $\Delta y$. 
We have confirmed that the same agreement with the anticipated functional dependencies holds at other values of $\Delta y$.

Figure~\ref{fig:Omega1PrimeFigs} shows the same two steps for the mixed term, using $\mathcal O_{1'}^{[2]}(\{z_i\};\zeta_1,\zeta_2)$ of Eq.~\eqref{eq:Omega1PrimeExtraction}, again as a function of $z_1$ with the other three values of $z$ fixed. Both generators follow the predicted dependence on $z_1$, and in both the fitted $\Omega_1'\R_1^{(2)}$ is independent of $\zeta_1$ at fixed $\Delta y$, as expected. The mixed term therefore also depends on the detector rapidities only through $\Delta y$, as boost invariance requires for all three terms of Eq.~\eqref{eq:OPE_n2}.

\begin{figure}[t]
    \centering
    \begin{subfigure}{0.49\textwidth}
        \centering
        \includegraphics[width=\linewidth]{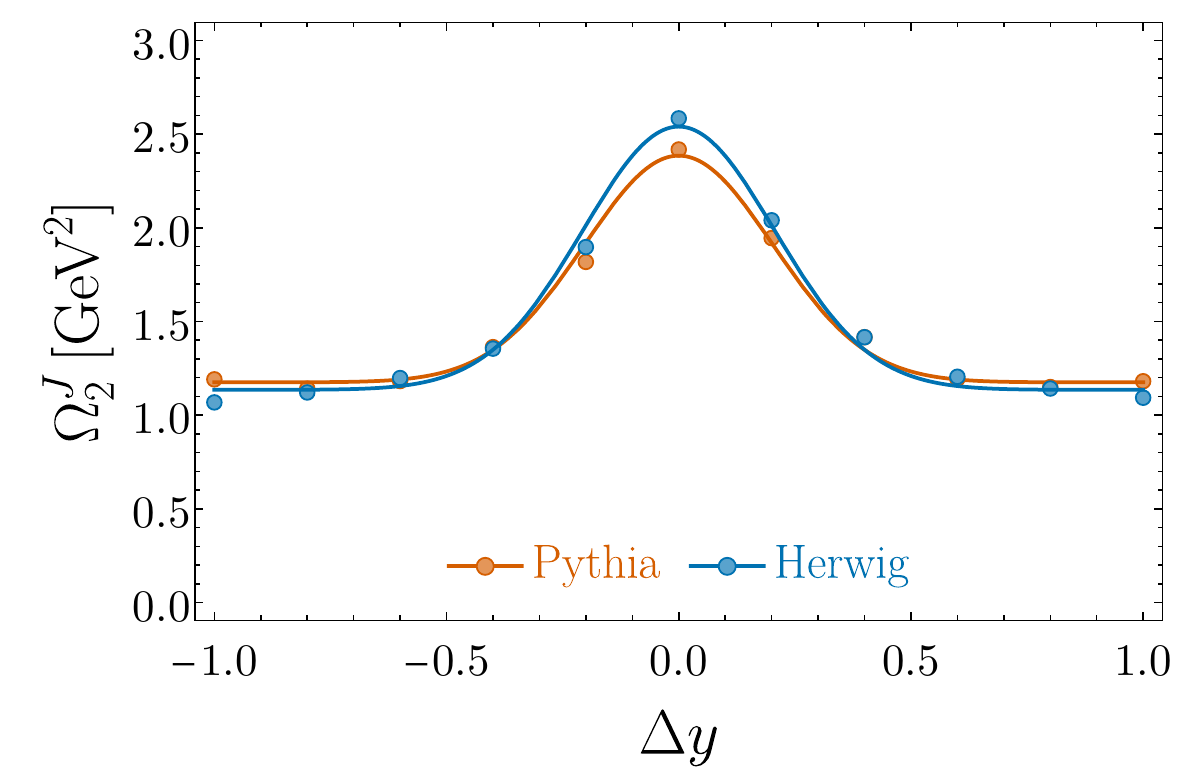}
        \caption{$\OmegaR{2}(\Delta y)$}
        \label{fig:Omega2OverDeltaY}
    \end{subfigure}
    \hfill
    \begin{subfigure}{0.49\textwidth}
        \centering
        \includegraphics[width=\linewidth]{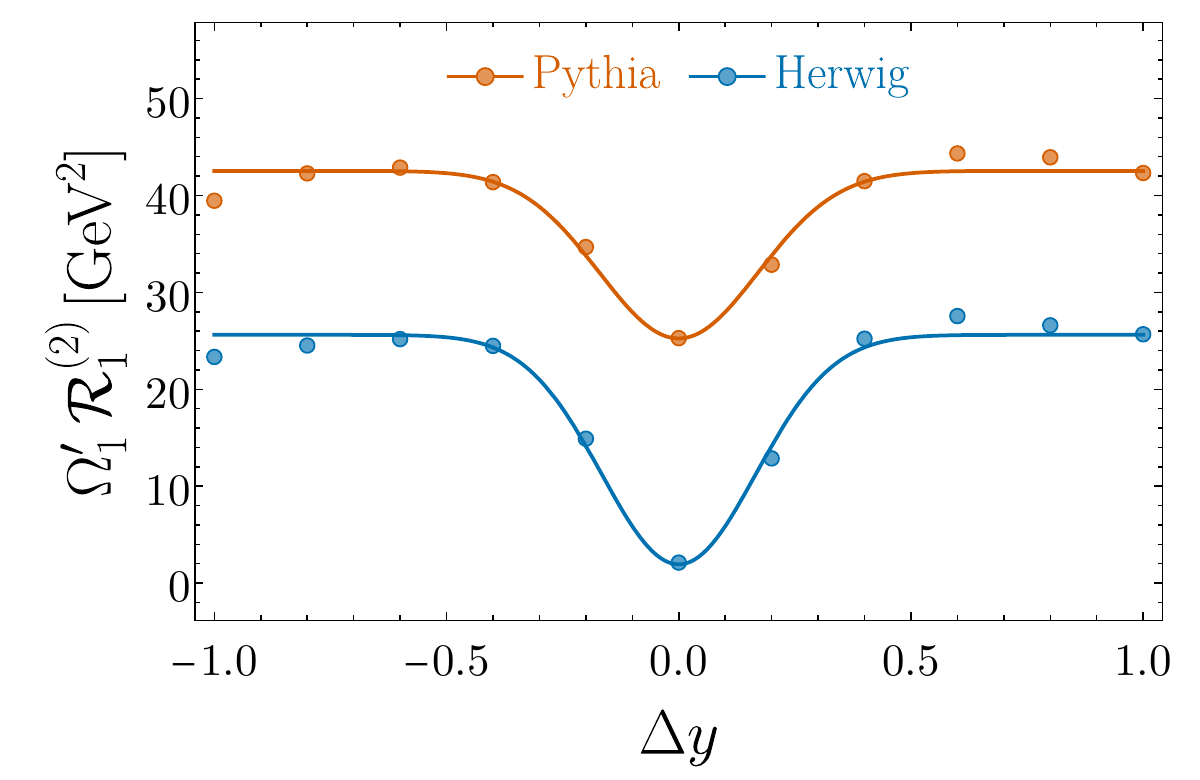}
        \caption{$\Omega_1'\,\R_1^{(2)}(\Delta y)$}
        \label{fig:Omega1PrimeDeltaY}
    \end{subfigure}

    \vspace{5mm}

    \begin{subfigure}{0.49\textwidth}
        \centering
        \includegraphics[width=\linewidth]{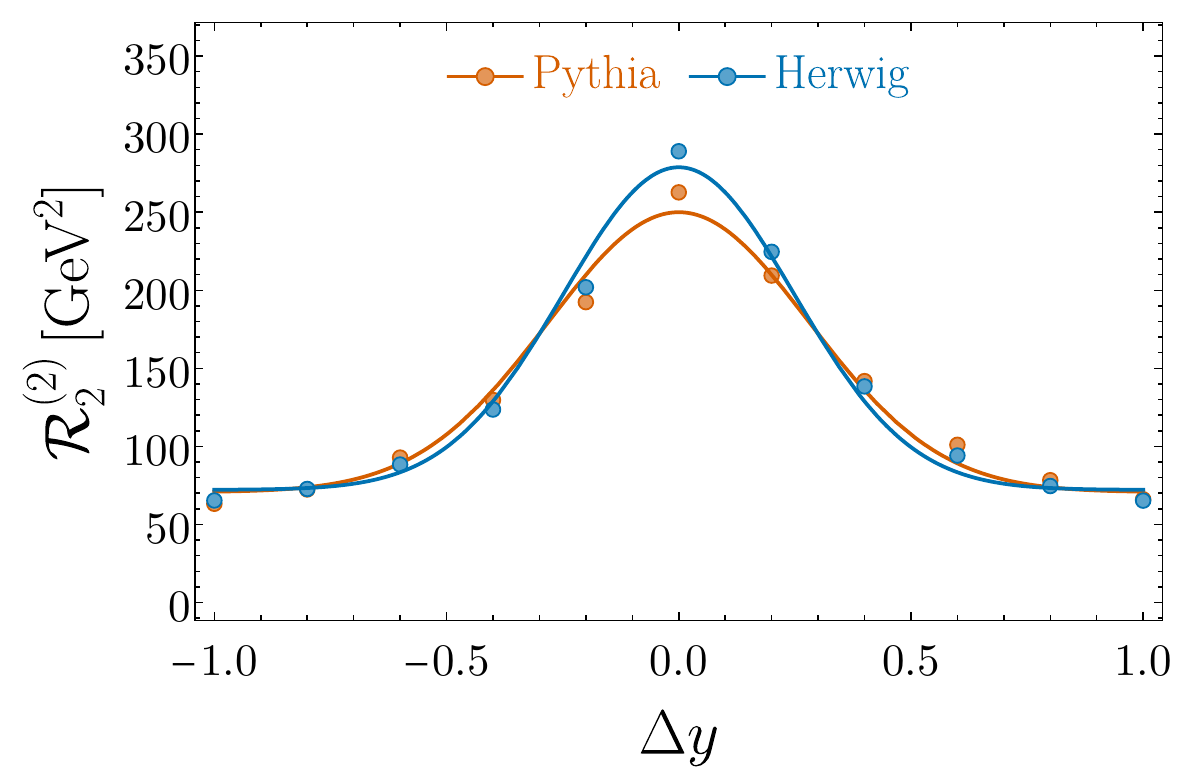}
        \caption{$\R_2^{(2)}(\Delta y)$}
        \label{fig:PertSecondMeas}
    \end{subfigure}
    \caption{Dependence on $\Delta y$ of the three terms of Eq.~\eqref{eq:OPE_n2} in \textsc{Pythia} and \textsc{Herwig}: (a) the two-point correlation $\OmegaR{2}(\Delta y)$, (b) the mixed term $\Omega_1'\,\R_1^{(2)}$, and (c) the perturbative term $\R_2^{(2)}$. The curves are fits to a Gaussian as in Eq.~\eqref{eq:gaussian-fit}, giving the parameters in Table~\ref{tab:gaussian-fits}.}
    \label{fig:allfitToGaussians}
\end{figure}

\begin{table}[t]
\centering
\begin{tabular}{l c c c c c c}
\hline
 & \multicolumn{3}{c}{\textsc{Pythia}} & \multicolumn{3}{c}{\textsc{Herwig}} \\
 & $N  \, [\textrm{GeV}^2]$  & $\sigma$ & $K \,  [\textrm{GeV}^2]$ & $N \, [\textrm{GeV}^2]$ & $\sigma$ & $K \, [\textrm{GeV}^2]$ \\
\hline
$\OmegaR{2}$ & $1.21$ & $0.19$ & $1.18$ & $1.44$ & $0.20$ & $1.14$ \\
$\Omega_1'\,\R_1^{(2)}$ & $-17.30$ & $0.17$ & $42.54$ & $-23.69$ & $0.17$ & $25.61$ \\
$\R_2^{(2)}$ & $179.38$ & $0.28$ & $70.7$ & $206.60$ & $0.25$ & $72.15$ \\
\hline
\end{tabular}
\caption{Parameters of the fits of Eq.~\eqref{eq:gaussian-fit} in Fig.~\ref{fig:allfitToGaussians}, yielding results for the three terms of Eq.~\eqref{eq:OPE_n2}. The amplitude $N$ and the constant $K$ are in $\mathrm{GeV}^2$, and the width $\sigma$ is in units of rapidity.}
\label{tab:gaussian-fits}
\end{table}

Repeating these extractions for $-1\le\Delta y\le1$ gives the three terms of Eq.~\eqref{eq:OPE_n2} as functions of $\Delta y$, shown in Fig.~\ref{fig:allfitToGaussians}. Each is well described by a Gaussian plus a constant,
\begin{align}
  \Omega_2^J(\Delta y) = N\,e^{-(\Delta y)^2/(2\sigma^2)}+ K,
  \label{eq:gaussian-fit}
\end{align}
with the parameters given in Table~\ref{tab:gaussian-fits}. The most interesting, of course, is the two-point correlation $\Omega_2^J(\Delta y)$, which has a peak of width $\sigma\approx0.2$ at $\Delta y=0$ on top of a constant of about $1.2\,\mathrm{GeV}^2$. Although \Pythia and \Herwig use different hadronization models, the string-fragmentation and cluster models respectively, their fitted widths for $\OmegaR{2}$ agree, and their amplitudes and constants differ by less than 20\%. A measurement of $\OmegaR{2}(\Delta y)$ in data would probe these nonperturbative correlations in rapidity, and comparing such results with Monte Carlo would provide a very interesting test of hadronization models. An intuitive check on the results can be obtained through the notion that for large $|\Delta y|$ one would expect a decorrelation of the radiation probed by the two detectors in $\Omega_2(\Delta y)$, giving the expectation that $\Omega_2(\Delta y\to\pm\infty)\to (\Omega_1^J)^2$. This estimate is roughly borne out by the fit results, in particular for \textsc{Pythia} where $(\Omega_1^J)^2 = 1.17\,{\rm GeV}^2$ is comparable to $K=1.18\,{\rm GeV}^2$. 

\begin{figure}[t]
    \centering
    \begin{subfigure}{0.49\textwidth}
        \centering
        \includegraphics[width=\linewidth]{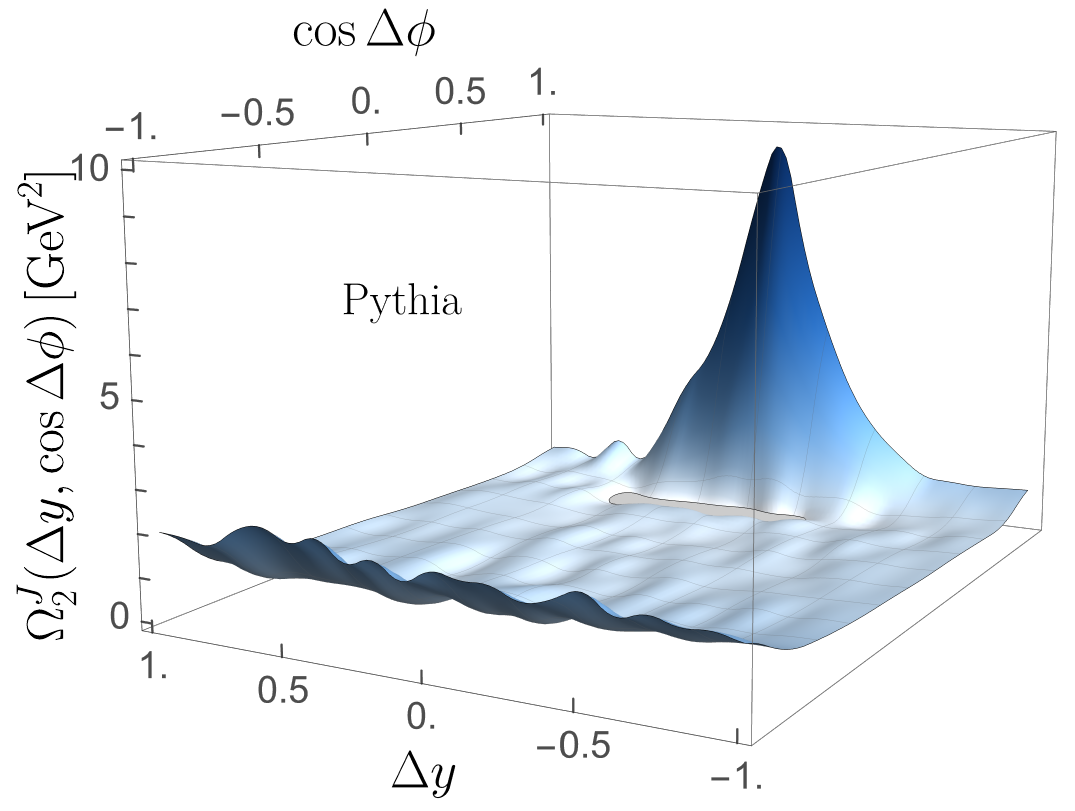}
        \caption{\textsc{Pythia}}
        \label{fig:Omega2YandPhiPythia}
    \end{subfigure}
    \hfill
    \begin{subfigure}{0.49\textwidth}
        \centering
        \includegraphics[width=\linewidth]{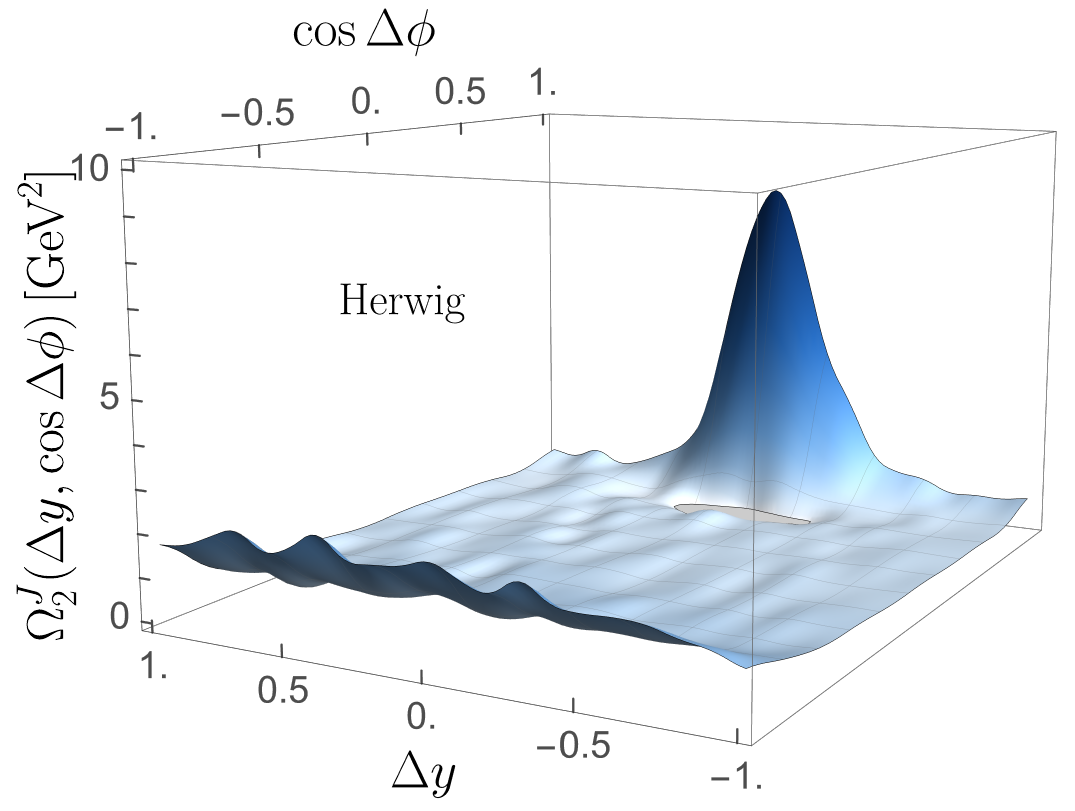}
        \caption{\textsc{Herwig}}
        \label{fig:Omega2YandPhiHerwig}
    \end{subfigure}
    \caption{The two-point function $\OmegaR{2}(\Delta y,\cos\Delta\phi)$ in (a) \textsc{Pythia} and (b) \textsc{Herwig}. For both generators, the dominant contribution is for detectors close together at $\Delta y\simeq 0$ and $\Delta\phi\simeq0$.}
    \label{fig:Omega2YandPhi}
\end{figure}

Finally, we resolve the azimuthal $\Delta \phi$ dependence of the two-point correlation. We bin Eq.~\eqref{eq:EECb2bn_def_full} for $n=2$ in $\cos\Delta\phi$ as well as in $\Delta y$, integrate over $r_1$ and $r_2$, and apply Eq.~\eqref{eq:Om2_extraction} in each bin. Figure~\ref{fig:Omega2YandPhi} shows the resulting $\OmegaR{2}(\Delta y,\Delta\phi)$. In both generators it has a sharp peak where the two detectors are close in both rapidity and azimuth, $\Delta y\simeq0$ and $\Delta\phi\simeq0$, and it is nearly flat elsewhere. The peak of $\OmegaR{2}(\Delta y)$ at $\Delta y=0$ in Fig.~\ref{fig:Omega2OverDeltaY} therefore comes from detectors that are also close in azimuth.

\section{Conclusions}
\label{sec:conclusions}

A field-theoretic understanding of the nonperturbative dynamics of QCD, and of how to access it directly from data, is an important goal of collider physics. Much of this effort concerns operator-defined functions that describe the structure of hadrons and the formation of hadrons from energetic partons, such as parton distribution and fragmentation functions~\cite{Collins:1981uw}, their transverse-momentum-dependent extensions~\cite{Collins:1984kg,Boussarie:2023izj}, multi-hadron fragmentation functions~\cite{Jaffe:1997hf,Bianconi:1999cd,Pitonyak:2023gjx,Rogers:2024nhb}, and track functions~\cite{Chang:2013rca,Chang:2013iba,Li:2021zcf,Lee:2023tkr}. These are increasingly extracted from data in multi-dimensional form, but they are all tied to an energetic hadron or parton, whose momentum they resolve. The soft hadrons emitted at wide angles from energetic color sources, with momenta of order $\LQCD$, involve no hard scale at all and probe the nonperturbative dynamics in a different way. Since the energetic sources act as Wilson-line defects, these soft hadrons are produced in a fixed background, and the correlations of their energy pattern encode how QCD hadronizes in the presence of color charges. Accessing nonperturbative dynamics in this sector has proved much more difficult.

Event shapes have given access to a single universal nonperturbative number in this sector, $\Omega_1$, defined as a matrix element of one transverse energy flow operator in the background of back-to-back Wilson lines that represent the energetic jets. Hadronization, however, also correlates the energy of soft hadrons across different directions, and accessing these correlations may hold the key to unlocking the rich dynamics of nonperturbative QCD. For a back-to-back dipole of Wilson lines, these correlations are the universal nonperturbative matrix elements $\Omega_n(\{r_a\},\{y_a\},\{\phi_a\})$, the $n$-point correlators of transverse energy flow operators in the dipole defect background. In this paper we have shown for the first time how to access them directly.

To extract the $\Omega_n$, we defined a new observable, the pair-anchored energy correlator $\EEC_n$, in which two detectors anchor the energetic jets, and $n$ additional central detectors measure soft radiation at coordinates defined relative to the anchor pair.
In the back-to-back pair-anchored limit this observable has a \SCETII factorization theorem, and we derived an operator-based expansion for the ratio $\EEC_n/\EEC_0$ that allows the nonperturbative matrix elements to be isolated from the perturbative and mixed contributions. 

Applying this procedure to \Pythia and \Herwig, we extracted not only the familiar one-point correlation $\OmegaR{1}$ and its generalization $\Omega_1(r)$ resolved in transverse velocity, but also the two-point correlation $\OmegaR{2}(\Delta y)$ and its full angular structure, including the azimuthal dependence $\OmegaR{2}(\Delta y,\Delta\phi)$. In both generators the extracted matrix elements obey the constraints of the boost symmetry of the dipole, which gives confidence in the extraction. Measuring these observables in $e^+e^-$ data, for example through a reanalysis of LEP data or at future $e^+e^-$ colliders, could provide a new and independent determination of $\OmegaR{1}$ as well as first measurements of the higher-point nonperturbative correlations $\OmegaR{2}(\Delta y,\Delta \phi)$. Their angular dependence would offer a first glimpse of nonperturbative correlations with a field-theoretic definition, as well as new tests of hadronization models and constraints on their tuning.

More broadly, the dipole is only the simplest Wilson-line background in which we could have measured these nonperturbative correlations. More general anchor constructions and changing the number, geometry, or color representation of the energetic sources give new backgrounds, such as multi-jet configurations, in which to measure the same nonperturbative correlations. Together, these measurements would describe hadronization not only through tuned model parameters but through universal field-theoretic correlation functions that can be measured, compared across processes, and confronted directly with models.

\begin{acknowledgments}
We used generative AI tools (Claude Opus 5.5) to proofread the manuscript, to cross-check the internal consistency of typeset equations, and to aid in the running of Monte Carlo simulations and the generation of plots.

We thank Simon Pl\"atzer for helpful conversations. 
We also thank the
Erwin-Schrödinger International Institute for Mathematics and Physics at the University of
Vienna for partial support during the Program “New Paradigms for Harnessing Quantum
Field Theory at Colliders”, July 27 – August 28, 2026. B.J. and I.S. are supported by the
U.S. Department of Energy, Office of Science, Office of Nuclear Physics from DE-SC0011090. B.J.~is also supported by the ``High Energy Physics Computing Traineeship for Lattice Gauge
Theory'' (DE-SC0024053). K.L. is supported by the U.S. Department of Energy under contract DE-AC02-06CH11357.
\end{acknowledgments}

\appendix
\section{Initial state photon radiation}
\label{appen:ISR}

In Fig.~\ref{fig:EECs}, we showed $\EEC_1$ and $\EEC_2$ computed from $e^+e^-$ Monte Carlo, which we used to extract $\OmegaR{1}$ and $\OmegaR{2}$. For $\EEC_2$ at fixed $\zeta_1$, the distribution has a single peak at $\zeta_2 = \zeta_1$, that is, at $\Delta y=0$. In both \Pythia and \Herwig, these simulations were run with initial state photon radiation (ISR) turned off.

\begin{figure}[t]
    \centering
   \begin{subfigure}{0.49\textwidth}
    \centering
    \includegraphics[width=\linewidth]{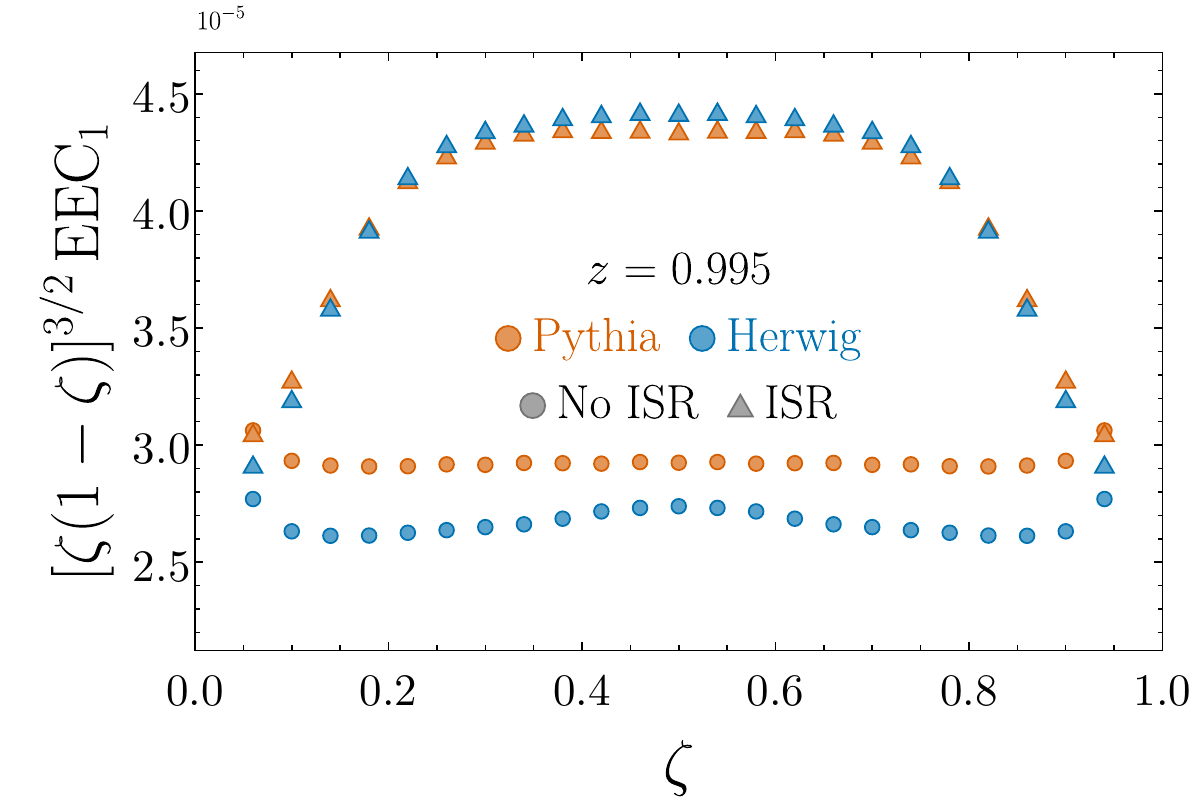}
    \caption{ISR on $\EEC_1$}
    \end{subfigure}
    \hfill
     \begin{subfigure}{0.49\textwidth}
        \centering
        \includegraphics[width=\linewidth]{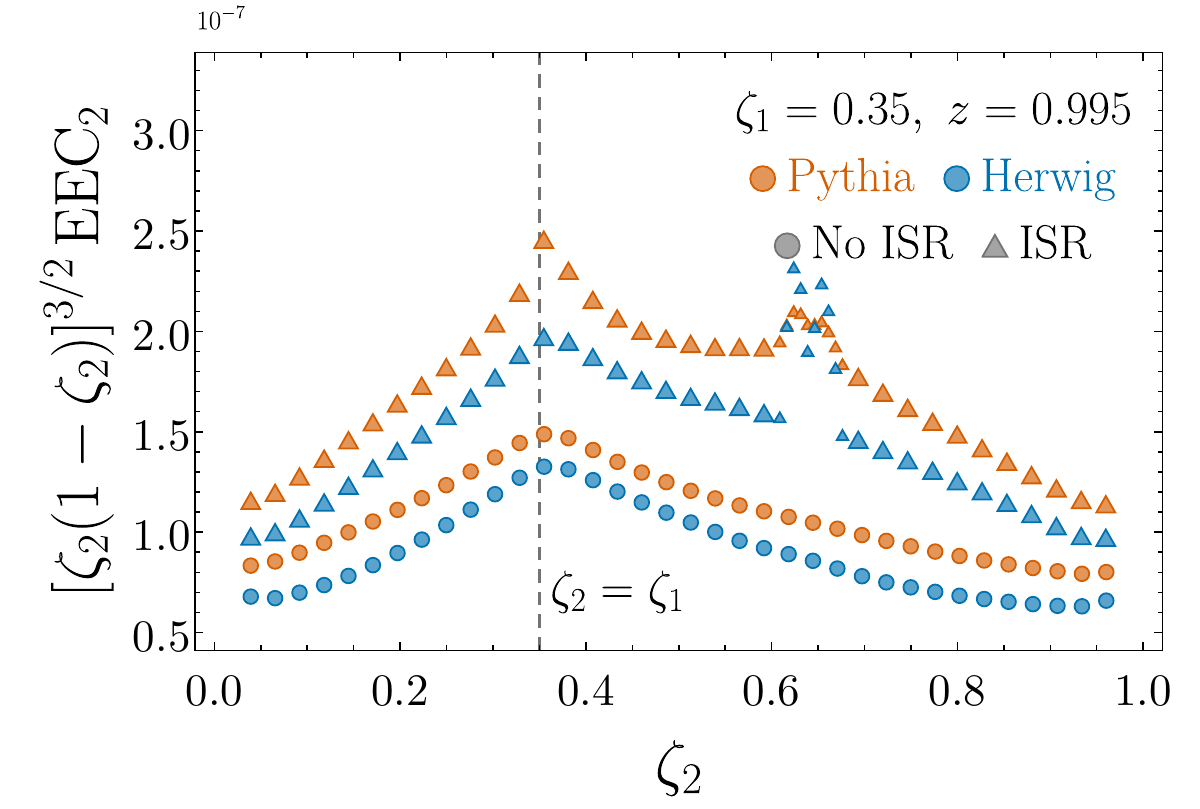}
        \caption{ISR on $\EEC_2$}
        \label{fig:ISR_EEC2}
    \end{subfigure}
    \caption{Impact of initial state photon radiation on the pair-anchored energy correlators $\EEC_1$ and $\EEC_2$ in \Pythia and \Herwig at $z=0.995$, with ISR turned off (circles) and on (triangles), rescaled as in Fig.~\ref{fig:EECs}. (a) $[\zeta(1-\zeta)]^{3/2}\,\EEC_1(z;\zeta)$. (b) $[\zeta_2(1-\zeta_2)]^{3/2}\,\EEC_2(z;\zeta_1,\zeta_2)$ at $\zeta_1=0.35$.}
    \label{fig:ISREffect}
\end{figure}

When ISR is turned on, the situation changes for both generators, as shown in Fig.~\ref{fig:ISREffect}. First, $\EEC_1$ is greatly enhanced by ISR; additionally, the region where $[\zeta(1-\zeta)]^{3/2}\,\EEC_1$ is  flat in $\zeta$, as predicted by Eq.~\eqref{eq:EEC1-NP}, is smaller.
The enhancement can perhaps be understood from events in which the photon carries off considerable energy.
Second, $\EEC_2$ develops a secondary peak around $\zeta_2 = 1-\zeta_1$ (or $y_1 = -y_2$), which we have confirmed for different values of $\zeta_1$. As found in Eq.~\eqref{eq:OPE_n2}, boost symmetry predicts that, once the Jacobian factors are removed, $\EEC_2$ ought to be a function of $\Delta y$ only. This secondary peak lies at $y_1+y_2=0$ rather than at fixed $\Delta y$, so it violates this prediction, and overall the effects of ISR change the curves by a significant amount. If we were to proceed and analyze such data that includes ISR, but rely on our factorization and scaling results formulated for the situation without ISR, then we immediately see a violation of the expected dependencies from both generators, which shows up as an unexpected frame-dependence. 
This suggests that ISR effects either must be handled experimentally by suitable cuts or processing to remove this contamination, or the general factorization based structure used here must be extended to be able to handle ISR effects. A treatment of ISR effects is beyond the scope of this work.

\section{Higgs decay to gluons}
\label{appen:hgg}

\begin{figure}[t]
    \centering
   \begin{subfigure}{0.49\textwidth}
    \centering
    \includegraphics[width=\linewidth]{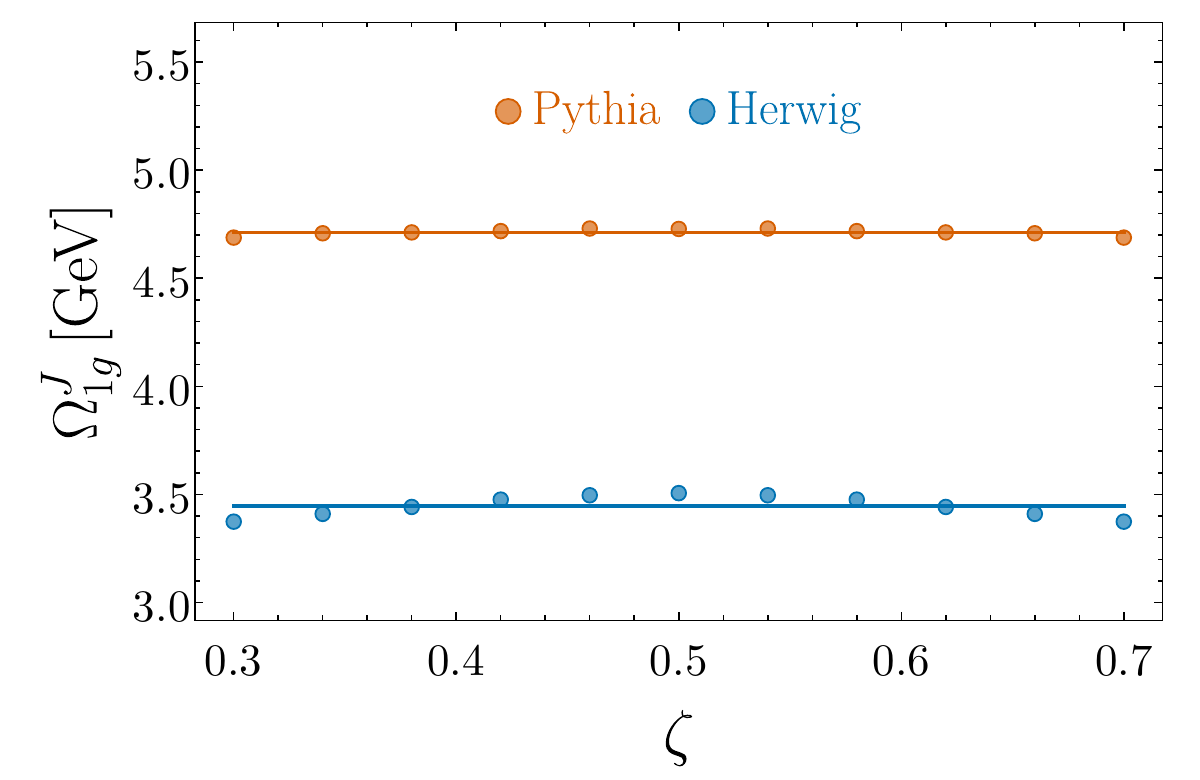}
    \caption{$\OmegaR{1g}$ extraction}
    \end{subfigure}
    \hfill
     \begin{subfigure}{0.49\textwidth}
        \centering
        \includegraphics[width=\linewidth]{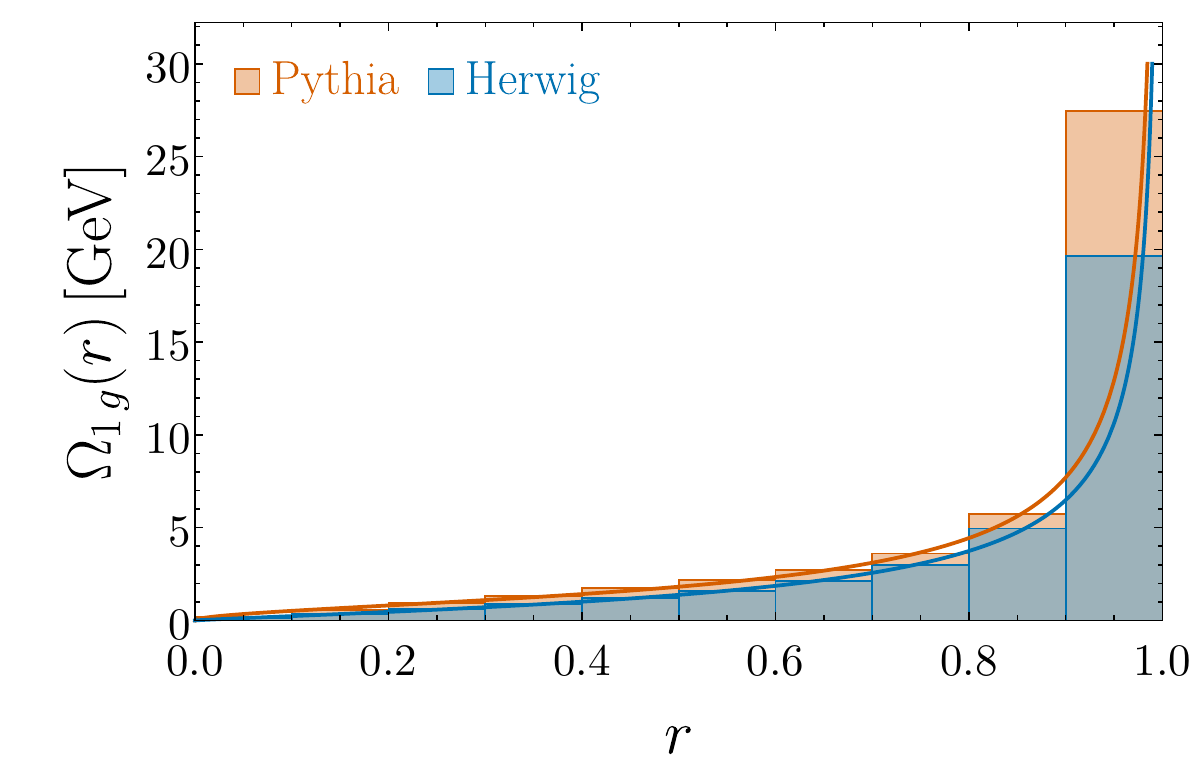}
        \caption{$\Omega_{1g}(r)$ extraction.}
        \label{fig:Omega1gr}
    \end{subfigure}
    \caption{Extraction of the gluon one-point correlation from $h\to gg$ in \Pythia and \Herwig. (a) $\OmegaR{1g}$ as a function of $\zeta$, with horizontal line fits. (b) $\Omega_{1g}(r)$ in bins of width $\delta r=0.1$, with power-law fits. The \Pythia fit is $\Omega_{1g}(r)= 1.60\, r^{0.52}\,(1-r)^{-0.71}\, \,{\rm GeV}$ and the \Herwig fit is $1.60\, r^{0.87}\,(1-r)^{-0.65}\, \,{\rm GeV}$.}
    \label{fig:Omega1g}
\end{figure}

The analysis carried out in the body of the paper involves a dipole of Wilson lines in the fundamental color representation. The analysis of Sec.~\ref{sec:PythiaComparison}  can be repeated with 
Wilson lines in the adjoint representation, by considering Higgs decay, $h \to gg$. This decay could be measured at a future Higgs factory, for example in $e^+e^-\to ZH$, where the Higgs rest frame is fixed by the recoiling $Z$ boson, and it allows us to study how the color representation of the sources affects the nonperturbative matrix elements.
We find that the dependence on the detector coordinates predicted by boost symmetry holds as in the quark case.
The extraction from $\EEC_1$, shown in Fig.~\ref{fig:Omega1g}(a), yields $\OmegaR{1g}=4.72\,\mathrm{GeV}$ for \Pythia and $\OmegaR{1g}=3.44\,\mathrm{GeV}$ for \Herwig.
These are considerably larger than the quark values in Eq.~\eqref{eq:Omega1-values}. Their ratios to the quark values are well above the
naive Casimir scaling prediction $\ff{\OmegaR{1g}}{\OmegaR{1q}} = \ff{C_A}{C_F} = \ff{9}{4}$.

We have also extracted $\Omega_{1g}(r)$, shown in Fig.~\ref{fig:Omega1gr} together with a qualitative fit. In both generators the last bin, $0.9<r<1$, accounts for nearly $60\%$ of $\OmegaR{1g}$, compared with about a third of $\OmegaR{1}$ for the quark dipole in Fig.~\ref{fig:Omega1r}. This bin is the main source of the larger than expected values of $\OmegaR{1g}$: restricted to $r<0.9$, the ratios to the quark values are about $2.7$ in \Pythia and $2.4$ in \Herwig, much closer to $C_A/C_F$. The region $r\to1$ is also where, as discussed in Sec.~\ref{subsec:getOm1}, perturbative radiation contributes and the separation of perturbative and nonperturbative contributions is most delicate.

Studies of nonperturbative hadronization effects involving adjoint Wilson lines are limited~\cite{Ferdinand:2023vaf,Lee:2026hub,Lee:2026zyl}. In these studies, the nonperturbative parameters for gluons obtained from Monte Carlo were often found to break the universality across different processes that is expected from field theory, in line with the general trend of hadronization models describing gluon jets less well than quark jets. This is likely because hadronization models are tuned mainly to quark-dominated data, such as $e^+e^-$ annihilation at the $Z$ pole, which constrain hadronization in gluon jets only weakly.

\section{Energy flow operators with different energy weights}
\label{appen:higher-weight}

Also of interest are nonperturbative matrix elements in which each detected hadron is weighted by a power $\ell\neq1$ of its transverse mass. We define the weighted transverse energy flow operator $\eT^\ell$ by its action on final states,
\begin{align}
  \eT^\ell(r,y,\phi)\ket X=\sum_{h\in X} m_{T,h}^\ell \,
    \delta(r-r_h)\,\delta(y-y_h)\,\delta(\phi-\phi_h)\ket X,
  \label{eq:weighted-transverse-action}
\end{align}
so that $\eT^1=\eT$ of Eq.~\eqref{eq:transverse-energy-action}. We also define the azimuth-integrated $\eT^\ell(r,y)=\int_0^{2\pi}d\phi\,\eT^\ell(r,y,\phi)$. It is important to note that $\eT^\ell$ is not the $\ell$-th power of $\eT$, which would also raise the delta functions to the $\ell$-th power. Universal nonperturbative matrix elements of these weighted operators can be accessed with a simple modification of the pair-anchored energy correlator, in which the additional detectors are $\mathcal{E}^\ell$, weighting each particle by $E^\ell$, rather than $\mathcal{E}$.\footnote{Such detectors with modified energy weights also have an operator definition, which we do not need here. For a detailed discussion, see Refs.~\cite{Caron-Huot:2022eqs,Gonzalez:2026aha}.} Since $E^\ell=m_T^\ell\cosh^\ell y$, at fixed rapidity $\mathcal{E}^\ell=\cosh^\ell y\,\eT^\ell$. The corresponding matrix elements for one and two additional detectors are given by~\cite{Gonzalez:2026aha}
\begin{align}
    \Omega_{1\kappa}^{(\ell)}(r, y) 
    = \frac{1}{N_\kappa}\mathrm{Tr}\,\bra{0} {Y}^{\bar{\kappa}\dagger}_{\bar{n}} Y^{\kappa\dagger}_n\,  
   \eT^{\ell}(r, y) 
    \, Y_n^\kappa {Y}^{\bar \kappa}_{\bar{n}} \ket{0}
    \label{eq:omega1Weight}
\end{align}
and
\begin{align}
    \Omega_{2\kappa}^{(\ell)}(r_1, r_2, y_1, y_2) 
    = \frac{1}{N_\kappa}\mathrm{Tr}\,\bra{0} {Y}^{\bar{\kappa}\dagger}_{\bar{n}} Y^{\kappa\dagger}_n\,
   \eT^{\ell}(r_1, y_1) \eT^{\ell}(r_2, y_2)
    \, Y_n^\kappa {Y}^{\bar \kappa}_{\bar{n}} \ket{0}\,.
    \label{eq:omega2Weight}
\end{align}
Since $m_T$ is unchanged by boosts along $\vec n$ and rotations about it, $\eT^\ell$ obeys the same transformation laws as $\eT$ in Eq.~\eqref{eq:detector-symmetries}. Hence $\Omega_1^{(\ell)}$ is independent of $y$, and $\Omega_2^{(\ell)}$ depends on the rapidities only through $\Delta y=y_1-y_2$, exactly as for $\ell=1$. Also, if we generalize these formulas to include azimuthal dependence in the obvious fashion, then $\Omega_1^{(\ell)}$ is independent of $\phi$ and $\Omega_2^{(\ell)}$ depends only on the difference $\Delta\phi = \phi_1-\phi_2$. For $\ell>1$, nonperturbative power corrections involving matrix elements of the form given in Eq.~\eqref{eq:omega1Weight} were studied in Ref.~\cite{Gonzalez:2026aha}. A related nonperturbative matrix element was introduced in Ref.~\cite{Budhraja:2026pyi} for projected $N$-point energy correlators of fractional order $0<N<1$. There, the operator insertion is formally expressed as the $N$-th power of the transverse energy flow operator, $(\mathcal{E}_T)^N$, which is distinct from the weighted energy flow operator $\eT^\ell$ defined in Eq.~\eqref{eq:weighted-transverse-action}.

The pair-anchored energy correlator with these modified energy weights is
\begin{align}
  \EEC_n^{\ell}(z;\{\zeta_a\})
  =\sum_X\int d\sigma_X\sum_{i,j\in X}\frac{E_iE_j}{Q^2}\,\delta(z-z_{ij})
   \prod_{a=1}^n\bigg[\sum_{k\in X}\frac{E_k^{\ell}}{Q^{\ell}}\,
   \delta\big(\zeta_a-\widetilde\zeta_k\big)\bigg]\,.
  \label{eq:EECb2bn_def_weighted}
\end{align}

\begin{figure}[t]
    \centering
   \begin{subfigure}{0.49\textwidth}
    \centering
    \includegraphics[width=\linewidth]{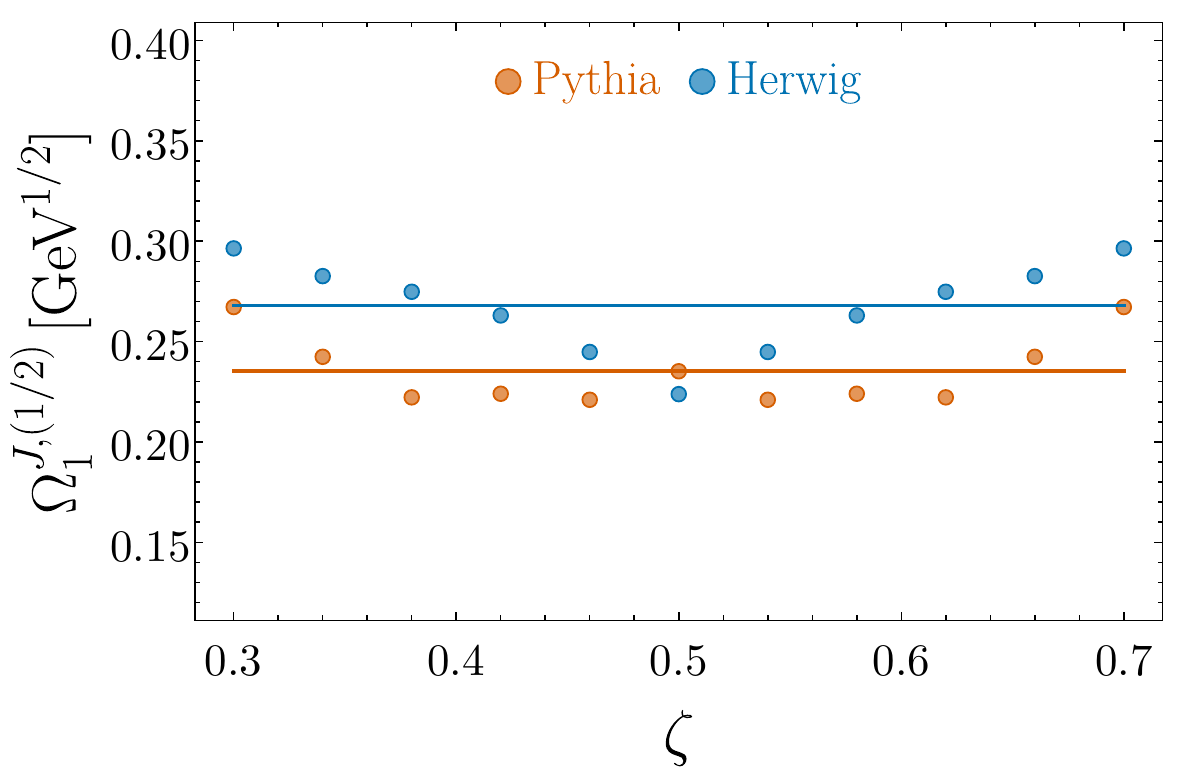}
    \caption{$\Omega_1^{J,(1/2)}$}
    \end{subfigure}
    \hfill
     \begin{subfigure}{0.49\textwidth}
        \centering
        \includegraphics[width=\linewidth]{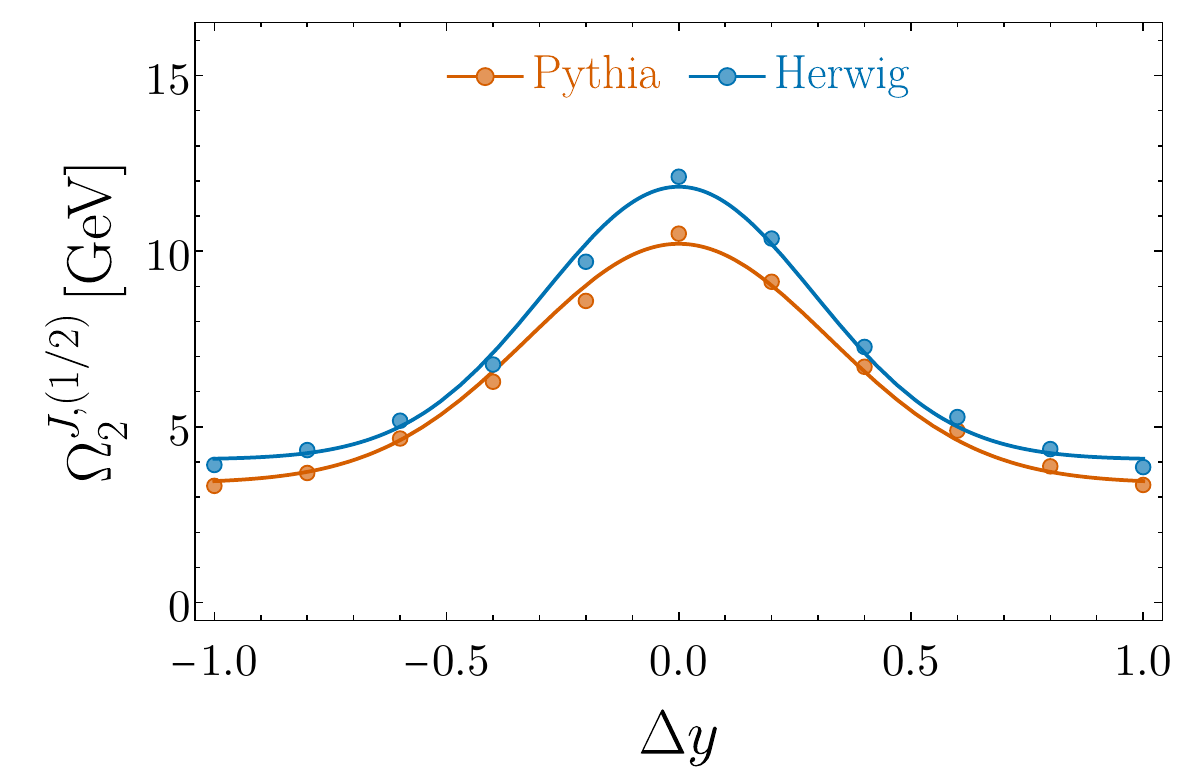}
        \caption{$\Omega_2^{J,(1/2)}(\Delta y)$}
    \end{subfigure}
    \caption{Extraction of the one- and two-point correlations with energy weight $\ell=1/2$ for the quark dipole in \Pythia and \Herwig, labeled $\Omega_n^{1/2}$ on the axes. (a) $\Omega_1^{J,(1/2)}$ as a function of $\zeta$, with horizontal line fits. (b) $\Omega_2^{J,(1/2)}(\Delta y)$, with fits to a Gaussian plus a constant as in Eq.~\eqref{eq:gaussian-fit}.}
    \label{fig:Omega_lower}
\end{figure}

We illustrate the extraction using these generalized correlators for $\ell = 1/2$ and the quark channel, $\kappa=q$. We take $\ell<1$ because for $\ell>1$ the larger energy weight of the additional detectors enhances configurations in which they register energetic particles rather than soft radiation, such as the multijet region discussed below Eq.~\eqref{eq:EECn-scaling}. Each additional detector now carries the factor $2\cosh^{2+\ell}y$ in place of $2\cosh^3y$ in Eq.~\eqref{eq:single-detector-jacobian}, and the nonperturbative terms involve the $J$-scheme matrix elements $\Omega_n^{J,(\ell)}$, obtained by integrating Eqs.~\eqref{eq:omega1Weight} and~\eqref{eq:omega2Weight} over all $r_a$. Each detector that registers nonperturbative hadrons contributes a factor $Q^{-\ell}$, and each detector that registers perturbative radiation contributes $(1-z)^{\ell/2}$ in place of $\sqrt{1-z}$. Due to the modified energy weight, the expansions in Eqs.~\eqref{eq:OPE_n1} and~\eqref{eq:OPE_n2} are modified to
\begin{align}
  \frac{\EEC_1^{1/2}(z;\zeta)}{\EEC_0(z)}
  =\frac{1}{[(1-\zeta)(\zeta)]^{5/4}}\;\frac{1}{Q^{1/2}}\,
  \Big[\frac{1}{2\sqrt{2}}\,\Omega_1^{J,(1/2)}+\R_1^{(1)}(1-z)^{1/4}\,\Big],
  \qquad
  \R_1^{(1)}\sim A_1 \alpha_s Q^{1/2}\,,
  \label{eq:OPE_n1_half}
\end{align}
 for one central detector, and for two central detectors to
\begin{align}
  \frac{\EEC_2^{1/2}(z;\zeta_1,\zeta_2)}{\EEC_0(z)}
  & = {} \frac{1}{[(1-\zeta_1)(\zeta_1)]^{5/4}} \frac{1}{[(1-\zeta_2)(\zeta_2)]^{5/4}}\;\frac{1}{Q}
  \nonumber\\
  &\times\Big[\frac18\,\Omega_{2}^{J,(1/2)}(\Delta y)
  +\frac{1}{\sqrt{2}}\,\Omega_1'^{(1/2)}(\Delta y)\,\R_1^{(2)}(\Delta y)\,(1-z)^{1/4}
  +\R_2^{(2)}(\Delta y)\,\sqrt{1-z}\Big].
  \label{eq:OPE_n2_half}
\end{align}
The subtractions of Sec.~\ref{sec:OPE} carry over with $\sqrt{1-z}$ replaced by $(1-z)^{1/4}$ throughout, so that $1-z$ is replaced by $\sqrt{1-z}$, and they directly determine the nonperturbative parameters $\Omega_1^{J,(1/2)}$ and $\Omega_2^{J,(1/2)}(\Delta y)$.

Figure~\ref{fig:Omega_lower}(a) shows $\Omega_1^{J,(1/2)}$ extracted at different $\zeta$. Constant fits give $\Omega_1^{J,(1/2)}\approx0.24\,\mathrm{GeV}^{1/2}$ in \Pythia and $0.26\,\mathrm{GeV}^{1/2}$ in \Herwig. The residual dependence on $\zeta$ is larger than for $\ell=1$, presumably from higher-order terms. These are harder to separate here, since the nonperturbative and perturbative terms in Eq.~\eqref{eq:OPE_n1_half} differ in their $z$ dependence only by $(1-z)^{1/4}$. Figure~\ref{fig:Omega_lower}(b) shows $\Omega_2^{J,(1/2)}(\Delta y)$, which is again well described by a Gaussian plus a constant, Eq.~\eqref{eq:gaussian-fit}.

\bibliographystyle{JHEP}
\bibliography{main}
\end{document}